# Boundary Conditions as Architectural Priors for Data-Efficient Neural Surrogate Modeling of Metasurface Near Fields

Giulio Mastrototaro*, Annabella la Grasta, Massimo de Vittorio, Mohammadrahim Kazemzadeh[⊥], Ferruccio Pisanello*[,⊥]

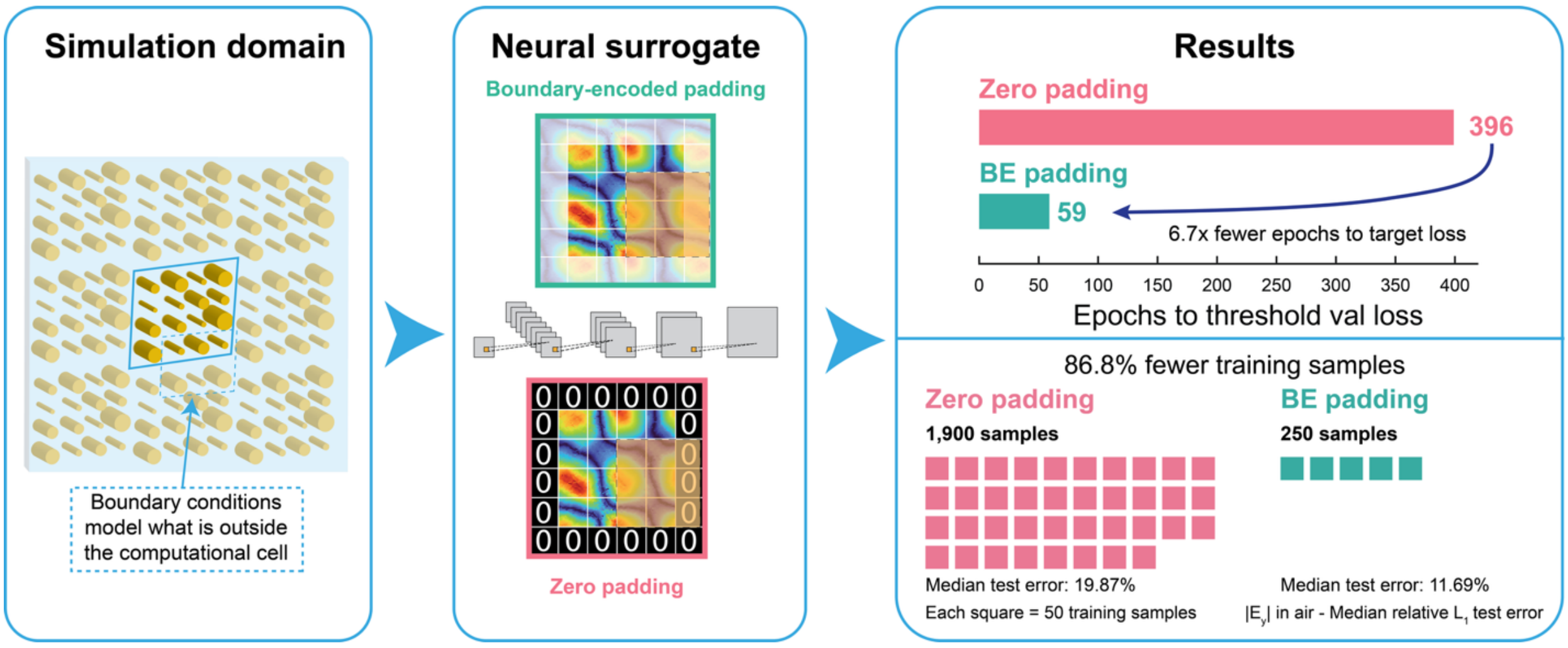

## Abstract

Metasurface design requires accurate electromagnetic near-field predictions, but performing full-wave simulations is costly across large parameter spaces. Convolutional neural networks (CNNs) offer fast surrogates, yet conventional zero padding extends intermediate feature maps in ways that may conflict with electromagnetic boundary conditions. We introduce a boundary-aware CNN (BA-CNN) that selects the feature-map padding operator according to the lateral boundary topology of the reference electromagnetic simulation. Periodic padding is used for gold nanohole metasurfaces with lateral periodic boundary conditions, and mirror padding is used for $TiO_2$ nanopillars modeled with electric and magnetic symmetry planes.

Trained on finite-element simulations, BA-CNN predicts the magnitudes of the three Cartesian electric-field components at selected observation planes. We compare otherwise identical, approximately 200,000-parameter architectures to isolate the effect of padding without additional physics-based loss terms. On an independent 200-sample test set, boundary-compatible padding reduces the mean absolute error up to 51.3%, depending on the structure, the selected electric-field component and observation plane. Deliberately mismatched nonzero padding performs worse, demonstrating that the improvement depends on boundary compatibility rather than nonzero extension alone. Across independent training runs, BA-CNN also reaches a reference validation loss in fewer epochs in representative cases. In the air-plane benchmark, periodic padding trained on 250 geometries outperforms the zero-padding baseline trained on 1,900 geometries, using 86.8% fewer training configurations. These results establish physically compatible padding as a simple architectural prior for accurate, data-efficient metasurface near-field prediction.

# 1. Introduction

Metasurfaces are planar photonic structures composed of subwavelength elements, commonly referred to as meta-atoms, whose geometry and spatial arrangement enable precise control over the amplitude, phase, polarization, and wavefront of light. Originally developed for applications such as flat lenses, holography, and compact optical systems, metasurfaces have evolved into versatile platforms for investigating and engineering complex light–matter interactions. Recent advances include high-quality-factor resonances based on bound states in the continuum (BICs) for enhanced light confinement and spectroscopic sensing[1,2], nonlocal metasurfaces exploiting collective electromagnetic coupling between neighboring resonators[3], enhanced nonlinear frequency conversion[4], and dynamically reconfigurable optical responses[5]. These developments highlight the increasing importance of accurately describing electromagnetic interactions beyond the response of isolated meta-atoms. In particular, resonant field confinement, inter-element coupling, and the symmetries of the underlying photonic lattice strongly influence the optical response.

Accurately resolving these electromagnetic interactions requires numerical methods capable of accounting for material interfaces, near-field coupling, and the boundary conditions associated with the simulated photonic structure. Full-wave approaches, including the finite-element method (FEM) and finite-difference time-domain method (FDTD), remain the reference tools for this purpose, as they numerically solve Maxwell's equations within the device geometry. For periodically repeated metasurfaces, these calculations are typically performed on a representative unit cell using periodic boundary conditions (PBCs); symmetry-reduced simulations may instead employ perfect electric conductor (PEC) and perfect magnetic conductor (PMC) boundary conditions when the geometry and electromagnetic excitation satisfy the required symmetry conditions. Along open radiation directions, the domain is generally truncated using absorbing treatments such as perfectly matched layers (PMLs)[6]. These boundary treatments are integral to the electromagnetic model, as they prescribe the relationships between field values at the computational boundaries or control the propagation of outgoing radiation.

Although unit-cell and symmetry-reduced simulations substantially decrease the computational domain, the repeated full-wave calculations required for metasurface design remain computationally demanding. Exploring a high-dimensional design space may require thousands of simulations, particularly when the desired output is a spatially resolved near-field distribution rather than a spectrum or a single scalar figure of merit. This computational cost limits large-scale parameter sweeps, uncertainty analysis, and iterative inverse-design procedures.[7,8]

Deep-learning surrogate models have consequently emerged as efficient alternatives for accelerating forward electromagnetic modeling and data-driven inverse design[9]. Fully connected neural networks (FCNNs) [8,10], tandem neural networks (TNNs) [11–13], convolutional neural networks (CNNs)[14–17], U-Nets [18,19], variational autoencoders (VAEs)[20–22], generative adversarial networks (GANs)[23–26], and Fourier Neural Operators[27–30] have all been applied to photonic and metasurface-design problems. Despite their computational efficiency compared with conventional full-wave solvers, these data-driven models typically require large training datasets, which must themselves be generated through computationally expensive FEM or FDTD simulations. Moreover, geometry-to-field prediction is frequently formulated as a generic image-to-image regression problem, even though electromagnetic responses are constrained by the governing equations, material distributions, symmetries, and boundary conditions of the simulated photonic domain.

Physics-informed machine learning provides a route to incorporate such prior knowledge into the learning process. Physical information can be introduced through soft constraints, such as loss regularization based on Maxwell-equation residuals, or through architectural constraints that embed selected physical properties directly into the model[31–37]. Soft constraints offer a flexible framework for incorporating governing equations but generally require balancing data-fidelity and physics-based contributions during optimization. Architectural priors provide a complementary strategy: when a physical property is known in advance, it can be incorporated into the network without introducing additional loss terms or optimization hyperparameters.

Among deep-learning architectures, convolutional neural networks (CNNs) are particularly attractive for spatially resolved electromagnetic-field prediction because their local receptive fields and shared convolutional kernels enable efficient learning of spatial relationships between geometrical features and field distributions.[38] A fundamental property of convolution is translation equivariance, whereby a spatial translation of the input produces a corresponding translation of the output. However, this property depends on how convolutional neighborhoods are defined, particularly near the boundaries of finite feature maps. In these regions, the convolutional kernel requires values outside the sampled domain, which are supplied by the padding operator. Consequently, padding determines the implicit extension of the intermediate feature maps and can preserve or disrupt the spatial symmetries associated with a particular computational domain.

Standard CNN implementations commonly employ zero padding, which assigns zero values outside the feature-map boundaries. Although convenient, this extension does not generally reproduce the spatial connectivity of periodic or symmetry-reduced electromagnetic simulations. Under periodic boundary conditions (PBCs), opposite boundaries of the computational unit cell are connected through the periodic lattice. Zero padding instead treats these boundaries as separate edges adjacent to an artificial zero-valued region. As a result, shared convolutional kernels encounter different neighborhoods near the computational boundaries than in the interior, potentially introducing systematic boundary artifacts and increasing the complexity of the mapping that must be learned.

A boundary-compatible extension offers a natural architectural approach to address this mismatch. Periodic padding connects opposite feature-map boundaries, preserving the topology of a periodic computational domain and the translation equivariance of individual stride-one convolutions under cyclic shifts. Similarly, mirror padding provides a reflection-based extension compatible with the symmetry of the electric-field magnitude targets considered here for simulations employing Perfect Electric Conductor (PEC) and Perfect Magnetic Conductor (PMC) symmetry planes. These padding operators do not explicitly enforce Maxwell's equations or the complete vector boundary conditions of the electromagnetic problem. Rather, they introduce a boundary-condition-compatible inductive bias, allowing the local neighborhoods processed by convolutional kernels to reflect selected symmetries of the underlying physical domain.

Periodic padding has previously been employed in electromagnetic surrogate models. Chen et al. introduced periodic padding in a metagrating model alongside Maxwell-residual regularization and direct substitution of reference boundary-field values[39], whereas Augenstein et al. used zero padding in a neural-operator framework for isolated scatterers in PML-truncated domains[27]. Studies in computer vision and scientific machine learning have additionally demonstrated that padding can affect learned spatial representations, introduce boundary-dependent features, and influence the accuracy and stability of models for partial differential equations[36,37,40–43]. More recently, Xiong and Zhao developed a physics-driven convolutional operator combining finite-difference convolutional kernels with physically constrained boundary extensions, demonstrating the potential of architecture design for learning solution operators without labeled simulation data.[44]

These findings motivate a broader question for metasurface near-field prediction: whether compatibility between convolutional neighborhoods and electromagnetic boundary topology can itself improve predictive accuracy and reduce training-data requirements. When these spatial representations are incompatible, the network may need to learn boundary-dependent corrections in addition to the physical geometry-to-field mapping, potentially increasing the amount of simulation-generated data required for accurate prediction. Establishing how boundary compatibility affects this learning task would provide a physically grounded basis for incorporating known domain connectivity and symmetries into electromagnetic surrogates, without increasing network capacity or introducing additional equation-based loss terms.

Here, we demonstrate that electromagnetic boundary topology provides an effective architectural prior for accurate and data-efficient metasurface near-field prediction. We implement this prior in a Boundary-Aware Convolutional Neural Network (BA-CNN), selecting the padding operator according to the boundary topology of the reference electromagnetic simulation. We investigate a plasmonic gold nanohole metasurface simulated with lateral PBCs, for which periodic padding provides a compatible extension, and a dielectric $TiO_2$ nanopillar metasurface simulated using PEC and PMC symmetry planes, for which mirror padding is employed. The network predicts the magnitudes of the three Cartesian electric-field components at selected observation planes. To isolate the contribution of padding, the BA-CNN is compared with otherwise identical convolutional networks, maintaining the same architecture of approximately 200,000 trainable parameters, training data, and optimization procedure. Boundary-incompatible padding operators are additionally investigated as negative controls to distinguish the effect of physical compatibility from the generic replacement of zero padding with a nonzero extension.

Across the periodic and reflection-symmetric benchmarks, we demonstrate that matching the padding topology to the electromagnetic boundary conditions improves predictive accuracy across previously unseen geometrical configurations, as evaluated on independent test sets. Beyond reducing spatial boundary artifacts, boundary-compatible padding improves the accuracy attained across independent training realizations and reaches a specified validation-loss threshold earlier. Furthermore, in a controlled periodic benchmark involving the electric field above the gold metasurface, the proposed architectural prior substantially improves data efficiency, achieving lower median test errors with only 250 training samples than a conventional zero-padded CNN trained on 1,900 samples, corresponding to 86.8% fewer training configurations. Together, these findings support boundary compatibility as a practical design principle for electromagnetic surrogate modeling, enabling gains in predictive accuracy and data efficiency through a physically motivated choice of convolutional neighborhoods, without increasing network capacity or requiring additional physics-based loss terms.

# 2. Results

## Boundary-aware CNN architecture and periodic metasurface benchmark

To quantify the effect of boundary compatibility on near-field prediction, we compared our compact Boundary-Aware Convolutional Neural Network (BA-CNN) with an otherwise identical zero-padded CNN. In the BA-CNN the padding operator is selected according to the boundary topology of the reference electromagnetic simulation. The padding operator is the only architectural difference between the models; the number of trainable parameters, training data, and optimization procedure are held fixed.

The architecture, illustrated in **Figure 1a**, maps a $4 \times 4$ representation of the metasurface geometry onto a $32 \times 32$ spatial distribution of the magnitude of a selected electric-field component. The network performs this transformation through four convolutional operation blocks, progressively increasing the spatial resolution while extracting features from the input geometry. Each block consists of two consecutive $5 \times 5$ convolutional layers, each followed by batch normalization and a rectified linear unit (ReLU) activation. A four-pixel padding frame is introduced to extend the feature maps during convolution, with the choice of extension operator representing the only architectural difference between the two models. Upsampling layers increase the spatial resolution by a factor of two between successive blocks, while a final convolutional layer produces the predicted field distribution. The resulting architecture contains approximately 200,000 trainable parameters, providing a relatively lightweight framework for evaluating the effect of boundary-aware padding.

To account for variability arising from random weight initialization, we adopted a Monte Carlo approach, treating the training procedure as a stochastic process. As illustrated in **Figure 1b**, the training procedure was repeated 25 times for each network configuration. Each realization was initialized independently using the Glorot uniform distribution and trained under identical optimization settings. During training, the model checkpoint achieving the lowest validation loss was retained for subsequent evaluation. This repeated-training protocol enables the comparison of: (i) the predictive accuracy of the two architectures, (ii) the variability of their performance across independent training realizations.

We first investigated the effect of boundary-aware padding on a plasmonic gold nanohole metasurface simulated with periodic boundary conditions (PBCs) along both lateral directions. The computational unit cell consists of a $280 \times 280$ $nm^2$ gold layer, 35 nm thick, patterned with a $4 \times 4$ array of nanoholes on a glass substrate ($n = 1.5$), as illustrated in **Figure 1c**. The nanohole diameters were randomly varied between 20 and 50 nm to generate different geometrical configurations. For each configuration, the magnitudes of the three Cartesian electric-field components were extracted at two observation planes. Taking the substrate–gold interface as $z=0$, the field-component magnitudes were sampled at $z=17.5$ nm, corresponding to the gold mid-plane, and at $z=52.5$ nm, located 17.5 nm above the upper gold surface. the mid-plane of the gold layer, located 17.5 nm above the substrate, and a plane in air, located 17.5 nm above the upper gold surface. These two sampling regions provide complementary prediction tasks, encompassing strongly structured electromagnetic fields within the metallic layer and comparatively smoother field distributions above the metasurface.

A total of 2,200 geometrical configurations were simulated, of which 1,900 were assigned to training, 100 to validation, and the remaining 200 to an independent test set. The simulated field distributions were downsampled to $32 \times 32$ matrices and normalized by the mean electric-field magnitude of the training set. Separate models were trained for each field component and observation plane, allowing the performance of the padding strategies to be evaluated across different electromagnetic responses.

**Figure 1c** compares representative field reconstructions obtained with zero and periodic padding for $|E_x|$ in air and $|E_y|$ in the gold mid-plane. Both networks reproduce the main spatial features of the reference fields, while periodic padding yields lower reconstruction errors for the examples shown. We next quantify the consistency and magnitude of this improvement across all three field components and both observation planes using the independent test set.

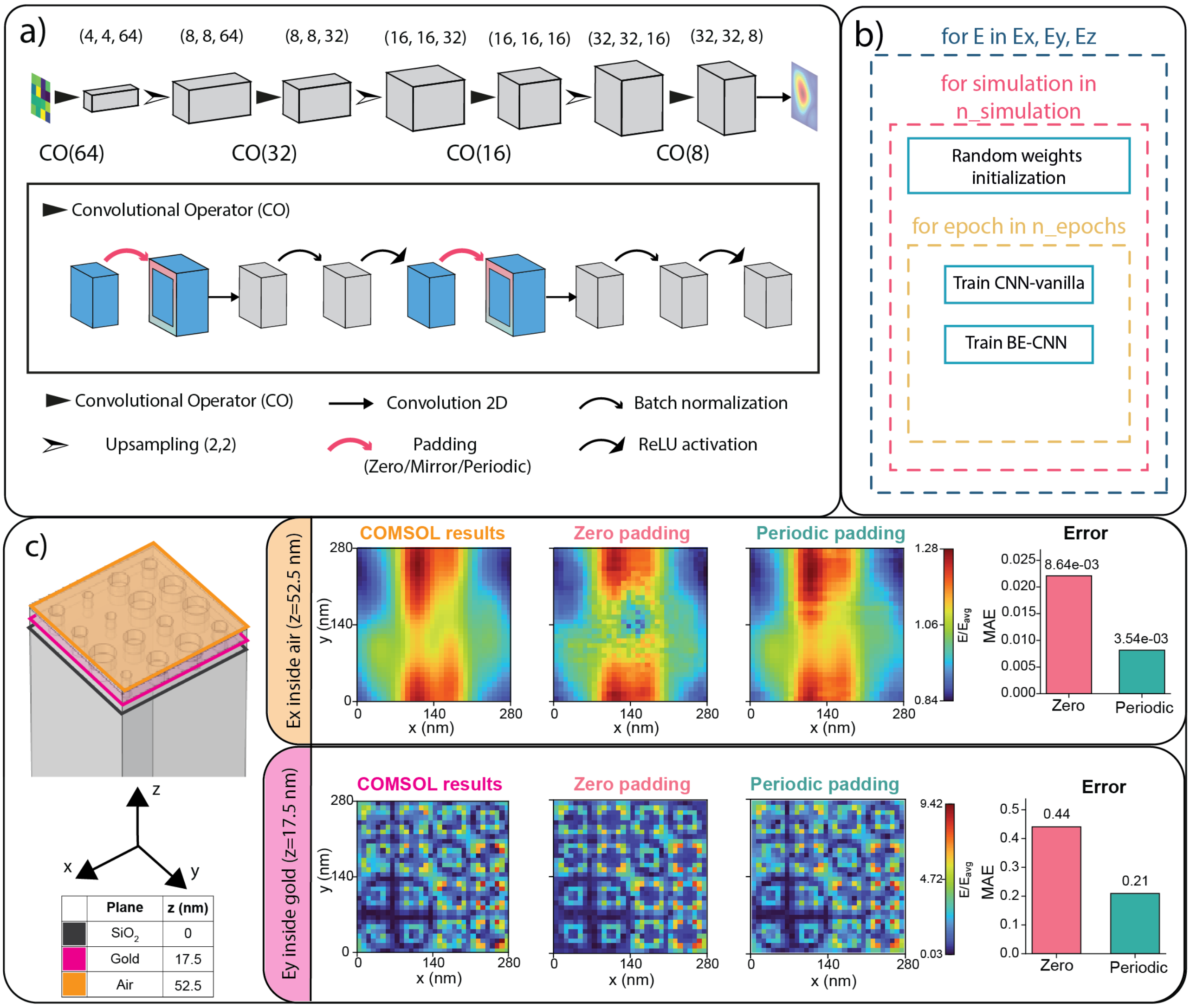

***Figure 1:*** **Boundary-aware CNN architecture, training protocol, and periodic gold metasurface benchmark.** (a) Schematic of the convolutional architecture, mapping a $4 \times 4$ geometrical input onto a $32 \times 32$ electric-field distribution. The inset details the convolutional operation block, consisting of two convolution–batch normalization–ReLU sequences. BA-CNN differs from the zero-padded CNN only in the feature-map padding operator (b) Repeated-training protocol employed to assess the variability associated with random weight initialization. For each field component and observation plane, the networks are independently initialized and trained on 25 runs, retaining the checkpoint with the lowest validation loss. (c) Three-dimensional representation of the periodic gold nanohole metasurface and the two observation planes. Considering the substrate-gold interface as z=0 nm, the mid-plane of the gold layer (magenta) is set at z=17.5 nm, and a plane above the structure (orange) at z=52.5 nm. Representative comparisons between COMSOL reference simulations and predictions obtained using zero and periodic padding are shown for $|E_x|$ in air (top) and $|E_y|$ inside the gold layer (bottom), together with their corresponding prediction errors.

## Boundary matching improves generalization on an independent test set

To assess whether the improvements observed in the representative field reconstructions presented in **Figure 1c** extend to previously unseen geometrical configurations, we evaluated the networks on an independent test set comprising 200 samples excluded from both training and validation. For each field component and observation plane, the model achieving the lowest validation loss across the 25 independent training realizations was selected for evaluation. The predictive accuracy was quantified using three complementary metrics: mean absolute error (MAE), root mean square error (RMSE), and relative L1 error. The latter provides a normalized measure of the reconstruction error without the numerical instability associated with pointwise percentage errors near vanishing reference-field values. **Figure 2a,b** summarizes the results for the air and gold observation planes, respectively, while the complete numerical values and corresponding 95% confidence intervals are reported in **Table S1** and **Table S2** of the Supporting Information.

Periodic padding yields lower mean prediction errors than conventional zero padding for all three electric-field components in both observation planes. The improvement is particularly pronounced in air, where periodic padding reduces the MAE by 28.1%, 48.4%, and 51.3% for $|E_x|$, $|E_y|$, and $|E_z|$, respectively. A similar trend is observed for the gold layer, although with a stronger dependence on the field component. The MAE decreases by 37.7% for $|E_x|$ and 29.8% for $|E_y|$; for $|E_z|$ inside gold, the measured MAEs are similar, corresponding to a nominal 1.9% reduction. Consistent trends are observed for RMSE and relative L1, indicating that the advantages of periodic padding are not restricted to a particular error metric.

The varying magnitudes of improvement across field components and observation planes indicate that the influence of padding depends on the electromagnetic response being reconstructed. In particular, the comparatively modest improvement for $|E_z|$ inside gold suggests that boundary compatibility is not necessarily the dominant factor limiting prediction accuracy in every configuration. The spatial origins of these differences, including the influence of material interfaces and the distribution of reconstruction errors within the computational domain, are examined in a subsequent section.

Importantly, the observed improvement cannot be attributed simply to replacing zero padding with a nonzero extension. To investigate this distinction, mirror padding was introduced as a deliberately mismatched control for the periodic datasets. Unlike periodic padding, mirror padding substantially increases prediction errors in both air and gold. The strongest deterioration occurs for $E_z$ in air, where the MAE increases by approximately 11.5 times relative to periodic padding and 5.6 times relative to zero padding. These results support the interpretation that the relevant architectural choice is not the padding operator alone, but its compatibility with the boundary topology of the underlying electromagnetic problem. The complementary case, in which mirror padding provides a symmetry-compatible extension, is investigated later using a dielectric metasurface simulated with PEC/PMC boundary conditions.

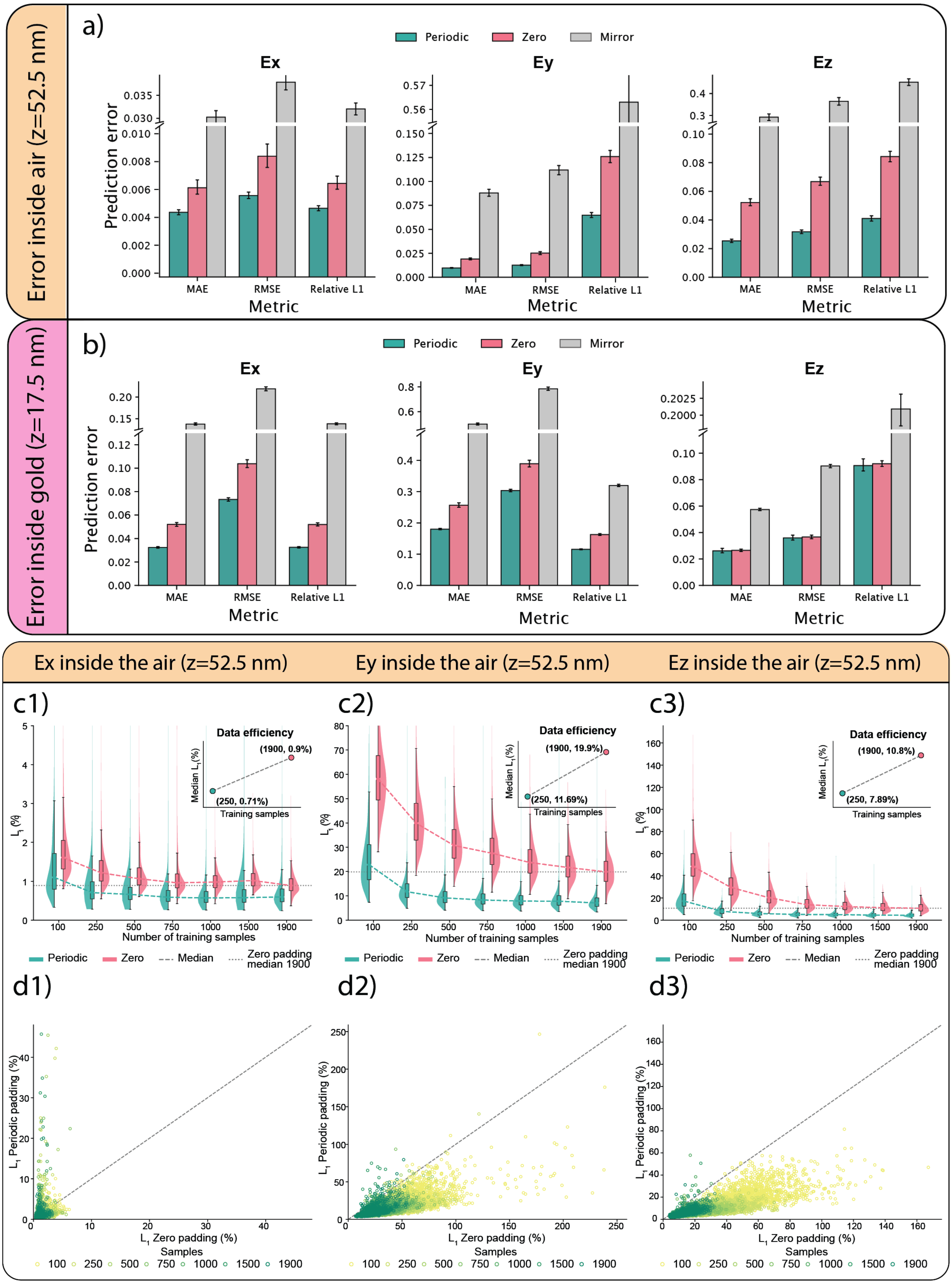

***Figure 2: Generalization performance on independent test configurations and Data efficiency of boundary-compatible padding in the air-plane dataset.*** *Comparison of mean absolute error (MAE), root mean square error (RMSE), and relative L1 error for predictions of the* $|E_x|$, $|E_y|$, *and* $|E_z|$ *field-component magnitudes in (a) air and (b) gold. For each prediction task and padding strategy, the model achieving the lowest validation loss across 25 independent training*

*realizations was evaluated on an independent test set of 200 geometrical configurations. Error bars indicate 95% confidence intervals. Mirror padding is included as a boundary-incompatible control for the periodically repeated structures. (c) Violin plots showing the distributions of test-set relative L1 errors (%) for* $|E_x|$*,* $|E_y|$*, and* $|E_z|$*, obtained with periodic and zero padding at different training-set sizes. Insets show the corresponding median errors as a function of training-set size. Horizontal gray dotted lines indicate the lowest median errors achieved with zero padding, obtained using 1,900 training samples. The insets highlight the different dependence of prediction accuracy on training-set size for the two padding strategies. (d) Scatter plots comparing the relative L1 errors obtained with periodic and zero padding for individual test samples across all training-set sizes and independent training runs. Colors distinguish training-set sizes, and the dashed diagonal indicates equal errors for both architectures.*

## Physics-Compatible Padding Improves Data Efficiency

We next investigated whether incorporating a boundary-compatible architectural prior can reduce the amount of training data required to achieve a given predictive accuracy. To isolate this effect from reconstruction errors associated with sharp material interfaces, we performed this analysis on the air-plane dataset, where the smoother field distributions allow the influence of the padding strategy to be examined more directly.

The original training dataset of 1,900 samples was progressively reduced to subsets ranging from 100 to 1,900 samples, while keeping the validation set unchanged. To ensure a comparable optimization budget, the total number of training steps was fixed at 12,000 for all dataset sizes, with the number of epochs adjusted accordingly (**Table S4**). For each configuration, training was repeated ten times with independent weight initializations, retaining the model achieving the lowest validation loss in each run. Performance was then evaluated on the same independent test set of 200 previously unseen samples.

**Figure 2c** presents the distributions of the relative L1 error, expressed as a percentage, for the three electric-field components. Periodic padding consistently achieves lower median errors than zero padding across all investigated training-set sizes. The gray horizontal dotted lines indicate the lowest median errors obtained with zero padding, which occur at the maximum training-set size of 1,900 samples for all three components. Remarkably, periodic padding surpasses these reference accuracies using only 250 training samples, corresponding to 86.8% fewer training samples. At this dataset size, the median test errors are 0.71%, 11.69%, and 7.89% for $|E_x|$, $|E_y|$, and $|E_z|$, respectively, representing reductions of 20.2%, 41.2%, and 26.9% compared with the corresponding zero-padded models trained on all 1,900 samples. The insets in **Figure 2**c further highlight the different dependence of prediction accuracy on training-set size for the two padding strategies. Representative field reconstructions and spatial prediction residuals for the different training-set sizes are provided in **Figures S1-S3** of the Supporting Information.

To examine whether these improvements extend beyond the median performance, **Figure 2d** compares the relative L1 errors obtained with periodic and zero padding for individual test samples across all training-set sizes and training realizations. The dashed diagonal represents equal prediction errors for the two models. Most observations fall below this line, indicating lower errors with periodic padding. Across all evaluated comparisons, zero padding outperforms periodic padding in only 15.53%, 0.71%, and 0.26% of cases for $|E_x|$, $|E_y|$, and $|E_z|$, respectively. The corresponding percentages for each training-set size are reported **Table S5**.

Although increasing the training-set size generally improves the accuracy of both architectures, periodic padding maintains its advantage throughout the investigated range. These findings demonstrate that aligning the convolutional padding with the periodic topology of the electromagnetic problem can substantially improve data efficiency. In this controlled benchmark, the resulting architectural prior enables the network to attain the accuracy of the full-data zero-padded baseline using only a fraction of the training samples, without increasing the number of trainable parameters or optimization steps.

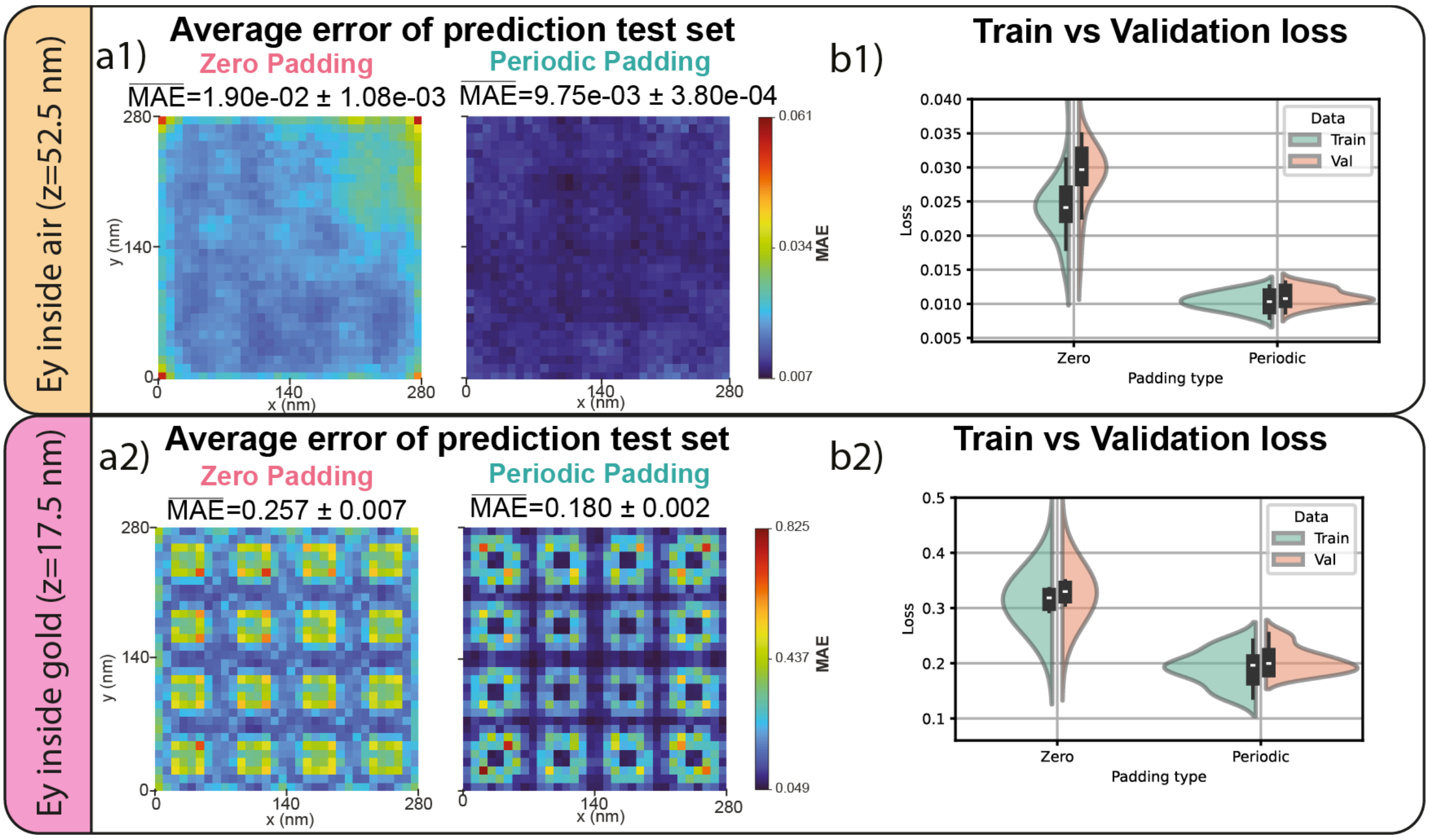

***Figure 3: Spatial error distributions and training reproducibility for periodic boundary conditions.*** *(a) Spatial distribution of the mean absolute error (MAE) averaged over the independent 200-sample test set for the $E_y$ field component in (a1) air and (a2) gold, comparing zero and periodic padding from the best model. The values indicate the mean MAE and corresponding 95% confidence intervals. (b) Violin plots of the training and validation loss distributions obtained across 25 independently initialized training runs for the two padding strategies.*

Having established that boundary-compatible padding improves both test-set accuracy and data efficiency, we next investigate the spatial distribution of prediction errors and the reproducibility of the training results. We focus on the $|E_y|$ field component in the air and gold planes, where the influence of the padding strategy is particularly evident. The corresponding results for $|E_x|$ and $|E_z|$ are provided in **Figure S5** and **Figure S6** of the Supporting Information.

**Figure 3a** shows the spatial distribution of the mean absolute error (MAE), computed by the best validation model, averaged over the 200 samples of the independent test set. In the air plane (**Figure 3a1**), zero padding produces systematic boundary-related artifacts extending toward the interior of the computational domain. Periodic padding substantially suppresses these artifacts, reducing the average MAE from $1.90 \times 10^{-2}$ to $9.75 \times 10^{-3}$, corresponding to a reduction of approximately 49%.

A different spatial error distribution is observed inside the gold layer (**Figure 3a2**). Here, the errors are predominantly concentrated around the nanohole interfaces, where sharp variations of the electric field make accurate reconstruction more challenging, particularly at the downsampled spatial resolution. Consequently, the average prediction errors are considerably higher than those obtained in air. Nevertheless, periodic padding reduces the average MAE from 0.257 to 0.180, demonstrating that the improvement persists even when material-interface errors become dominant.

Notably, both the magnitude and spatial distribution of the prediction errors closely resemble those obtained on the validation set (**Figure S4**), indicating that the observed improvements extend to previously unseen samples.

To evaluate the consistency of these improvements across independent training realizations, **Figure 3b** presents violin plots of the training and validation losses obtained over 25 runs with different random weight initializations. In both spatial planes, periodic padding achieves systematically lower validation losses than zero padding. The improvement is particularly pronounced in air, where the median validation loss decreases from 0.030 to 0.011, while the interquartile range decreases from 0.004 to 0.002. Inside gold, periodic padding also yields substantially lower validation losses, although the dispersion of the results is not uniformly reduced.

Together, these findings show that boundary-compatible padding suppresses systematic spatial artifacts, particularly in the air plane, while consistently improving the predictive performance across independent training realizations.

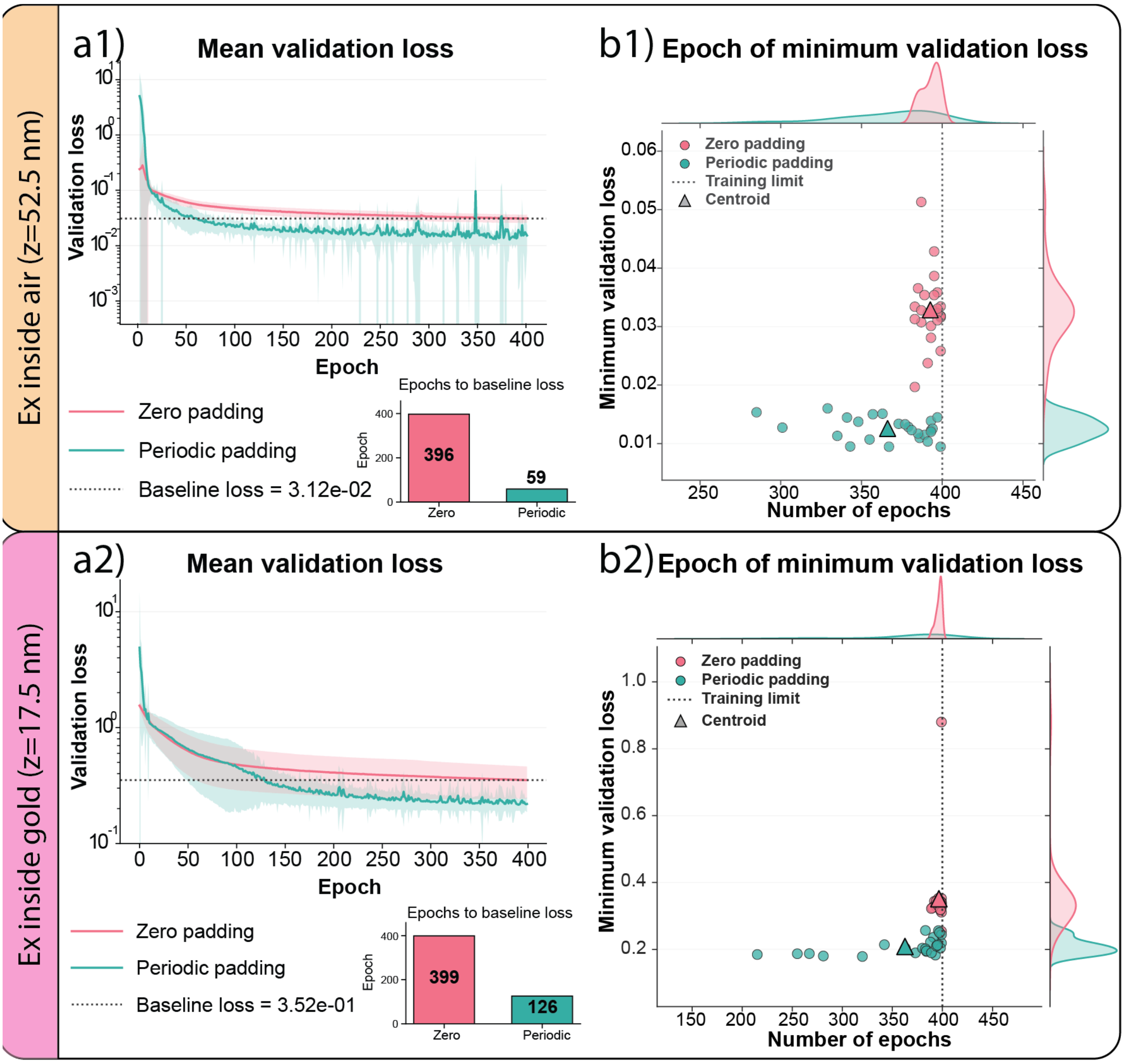

***Figure 4: Optimization dynamics and minimum validation loss for the electric-field component $|E_y|$ in the air and gold planes.*** *(a) Mean validation loss (solid lines) and standard deviation (shaded regions) over 25 independent training*

*runs, comparing zero and periodic padding across 400 epochs. The horizontal dotted line indicates the reference loss used to evaluate epochs-to-baseline performance. Inset barplots report the epoch at which each model first reaches this reference loss. (b) Scatter plots showing the minimum validation loss attained during each training run as a function of the corresponding epoch. Marginal kernel density estimates illustrate the distributions of both quantities. Triangular markers indicate the centroids of the distributions, and vertical dotted lines mark the final training epoch.*

## Optimization dynamics and training robustness

To investigate how boundary-compatible padding affects the optimization process, we analyzed the training dynamics across 25 independent realizations with different weight initializations. **Figure 4a** compares the mean validation loss and its standard deviation over 400 epochs for the zero-padded CNN and the BA-CNN in the air and gold planes. In both cases, periodic padding achieves lower validation losses and reaches a common reference accuracy substantially earlier than the zero-padded baseline.

To quantify this effect, we defined a reference loss as the minimum of the mean validation-loss trajectory of the zero-padded CNN over the 400 training epochs. The epochs-to-baseline metric was then evaluated as the first epoch at which each model's mean validation loss reached this reference value. In the air plane, periodic padding reached the reference loss after 59 epochs, compared with 396 epochs for zero padding, corresponding to a 6.7-fold reduction in the required number of epochs. A similar improvement was observed in gold, where the BA-CNN reached the reference after 126 epochs, compared with 399 epochs for the baseline, corresponding to a 3.2-fold reduction (**Figure 4a**, inset barplots). These results demonstrate that boundary-compatible padding accelerates the attainment of a prescribed validation accuracy under otherwise identical training conditions.

Beyond the average optimization trajectories, we investigated the dependence of the attained accuracy on weight initialization. **Figure 4b** presents the minimum validation loss recorded in each independent training realization as a function of the corresponding epoch, together with marginal kernel density estimates (KDEs) of both quantities. In the air plane, periodic padding reduces the median minimum validation loss by 62.4%, from 0.03082 to 0.01158, while shifting the median epoch of the minimum from 393 to 374. The improvement in the minimum-loss distribution is accompanied by a reduction in its interquartile range, indicating more consistent validation accuracy across independent realizations.

A comparable reduction in the attained loss is observed in the gold plane, where periodic padding decreases the median minimum validation loss by 39.0%, from 0.3340 to 0.2036. However, the distributions of the epochs at which these minima occur exhibit different characteristics. The zero-padded CNN displays a narrow distribution concentrated near the end of training (median: 398; IQR: 4), whereas the BA-CNN exhibits a broader distribution extending toward earlier epochs (median: 384; IQR: 32). This behavior indicates a greater occurrence of early minimum-loss realizations with periodic padding, without implying a more predictable optimal stopping epoch. Moreover, although the BA-CNN reduces the standard deviation of minimum validation losses in gold, its larger interquartile range indicates that the effect on run-to-run dispersion depends on the statistic considered.

A statistical comparison of the minimum-loss and minimum-epoch distributions for all electric-field components is provided in **Figures S10-12**, using two-sided Mann–Whitney U tests. The results reveal pronounced differences in the attained validation losses, whereas changes in the distributions of minimum-loss epochs are less systematic and, for some field components, not statistically significant. Importantly, because these epochs correspond to the lowest losses observed within a fixed training budget, they should not be interpreted as asymptotic convergence times.

Taken together, these observations identify two complementary benefits of boundary-compatible padding: faster attainment of a common reference accuracy and lower minimum validation losses across independent training realizations. The results further indicate that the padding strategy can modify the optimization trajectories, although its effects on the timing and variability of the attained minima depend on the field component and the spatial region considered.

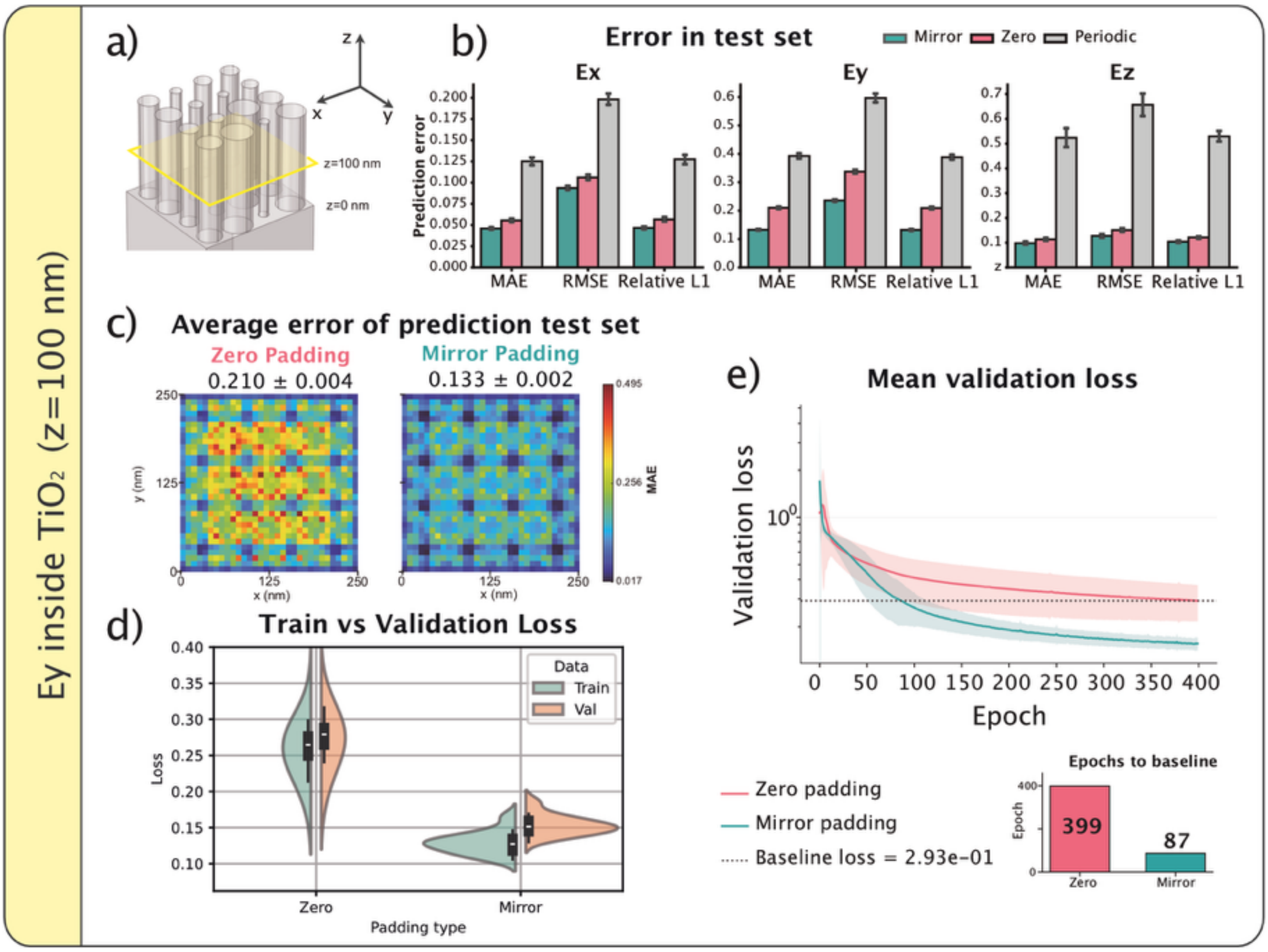

***Figure 5: Performance of boundary-aware convolutional neural networks for the $TiO_2$ nanopillar metasurface with PEC/PMC boundary conditions.*** *(a) Three-dimensional schematic of the 4 × 4 $TiO_2$ nanopillar array, highlighting the plane used to sample the electric-field distribution at z=100 nm above the substrate-$TiO_2$ interface. (b) Comparison of the test-set mean absolute error (MAE), root mean square error (RMSE), and relative L1 error for predictions of the $|E_x|$, $|E_y|$, and $|E_z|$ field-component magnitudes using mirror, zero, and periodic padding. Error bars represent 95% confidence intervals. (c) Spatial distribution of the MAE averaged over 200 independent test samples for zero and mirror padding, with the corresponding average MAE and 95% confidence intervals. (d) Violin plots showing the distributions of the minimum training and validation losses across 25 independent realizations. (e) Mean validation loss and standard deviation across 25 independent training realizations for the $|E_y|$ component. The dotted horizontal line indicates the minimum mean validation loss achieved by zero padding, used as a reference threshold. The inset reports the number of epochs required to reach this threshold. Mirror padding achieves lower prediction errors and requires approximately 4.6-fold fewer epochs to reach the zero-padding reference loss.*

To further assess the generality of the proposed BA-CNN across different electromagnetic boundary conditions and nanostructure geometries, we extended the analysis to a dielectric metasurface composed of $TiO_2$ nanopillars. The structure, illustrated in **Figure 5a**, consists of a $4 \times 4$ array of $TiO_2$ nanopillars with a height of 200 nm, arranged within a square unit cell of side length 250 nm on a glass substrate (n = 1.5). The pillar radii are randomly sampled between 10 and 30 nm. Perfect electric conductor (PEC) and perfect magnetic conductor (PMC) boundary conditions are imposed along the x and y directions, respectively, to exploit the reflection symmetries of the electromagnetic problem. Accordingly, the BA-CNN employs mirror padding, providing a symmetry-compatible extension of the intermediate feature maps. The dataset size, network architecture, and training procedure are kept identical to those adopted for the gold metasurface.

**Figure 5b** compares the prediction accuracy of mirror, zero, and periodic padding on the independent test set. Mirror padding consistently achieves the lowest mean absolute error (MAE) across all three electric-field components, followed by zero padding, whereas periodic padding produces the largest errors. Relative to zero padding, mirror padding reduces the MAE by 17.2%, 36.7%, and 13.5% for $E_x$, $E_y$ and $E_z$, respectively. Consistent improvements are observed for the root mean square error (RMSE) and relative L1 error, demonstrating that the performance advantage is not specific to the chosen evaluation metric. The complete numerical results, including the mean errors and corresponding 95% confidence intervals, are summarized in **Table S3**.

To distinguish the effect of physical boundary compatibility from the more general benefit of using nonzero padding, periodic padding was additionally introduced as a deliberately mismatched control. Despite preserving spatial continuity across opposite feature-map edges, periodic padding is incompatible with the reflection symmetries imposed by the PEC/PMC simulation boundaries. This mismatch substantially degrades predictive accuracy, particularly for $E_z$, for which the MAE increases by approximately 5.3-fold relative to mirror padding and 4.6-fold relative to zero padding. These findings indicate that the performance improvement cannot be attributed simply to replacing zero padding with a nonzero extension. Rather, it depends on the compatibility between the padding topology and the boundary conditions of the underlying electromagnetic problem.

The spatial distribution of the prediction error is examined in **Figure 5c**, where the MAE is averaged over 200 independent test samples using the model selected according to its minimum validation loss. The errors are predominantly concentrated around the nanopillar interfaces, where sharp variations in the electromagnetic field make accurate reconstruction more challenging, particularly after spatial downsampling. Nevertheless, mirror padding reduces the average MAE for $E_y$ from 0.210 to 0.133, demonstrating that the benefit of boundary-aware padding persists even when material-interface errors become a dominant source of prediction inaccuracy.

**Figure 5d** compares the distributions of the minimum training and validation losses across the 25 independent realizations. Mirror padding achieves systematically lower validation losses and a narrower distribution than zero padding, indicating reduced sensitivity of the attained predictive accuracy to random weight initialization. Together, these results demonstrate that boundary-compatible padding improves both prediction accuracy and the consistency of the training outcomes in a dielectric metasurface governed by reflection-symmetry boundary conditions.

The improved prediction accuracy is accompanied by more favorable training dynamics. **Figure 5e** presents the mean validation loss and its standard deviation across 25 independent training realizations with different weight initializations. Mirror padding exhibits a faster decrease in validation loss and converges toward a lower error than the zero-padded baseline. To quantify this difference, we define a reference loss as the minimum mean validation loss attained by zero padding over the 400 training epochs. Mirror padding reaches this threshold after 87 epochs, compared with 399 epochs for zero padding, corresponding to a 4.6-fold reduction in the number of epochs required to achieve the baseline performance.

# 3. Discussion and conclusion

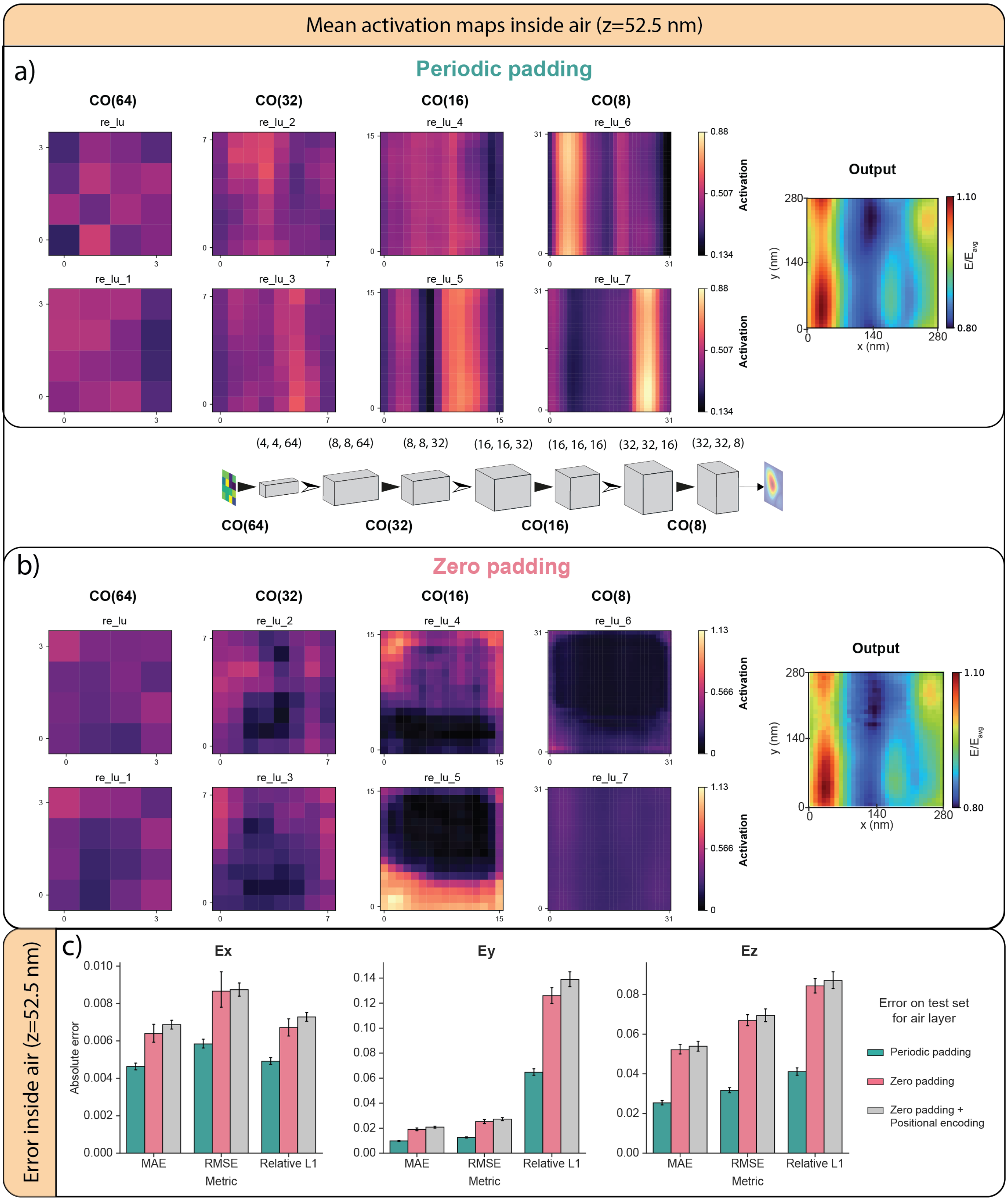

***Figure 6: Influence of convolutional padding on intermediate representations and comparison with coordinate-based positional encoding.*** *Mean activation maps for (a) periodic padding and (b) zero padding, obtained from the CNNs trained to predict the* $|E_x|$ *electric-field component in the air plane (z = 52.5 nm). For each ReLU layer, the activation maps are averaged across all convolutional filters, providing a spatial representation of the overall layer response without selecting individual filters. Each column corresponds to one of the four convolutional operation blocks, CO(64), CO(32), CO(16), and CO(8), while the upper and lower rows represent the activations after the first and second convolutional*

*sequences within each block, respectively. The central schematic illustrates the network architecture and the progressive increase in spatial resolution. The predicted electric-field distributions for the same representative test sample are shown alongside the activation maps. (c) Comparison of mean absolute error (MAE), root mean square error (RMSE), and relative L1 error for the* $|E_x|$, $|E_y|$, *and* $|E_z|$ *f ield-component magnitudes in the air plane, obtained using periodic padding, conventional zero padding, and zero padding augmented with coordinate-based positional encoding. Errors are evaluated on an independent test set of 200 geometrical configurations using the models selected according to their lowest validation loss. Error bars represent 95% confidence intervals.*

The results presented in this study demonstrate that the convolutional padding strategy is a physically relevant architectural choice for neural surrogates of electromagnetic near-field distributions. By modifying only the padding operator while keeping the network architecture, number of trainable parameters, training data, and optimization procedure unchanged, the proposed boundary-aware CNN (BA-CNN) achieves lower prediction errors than the conventional zero-padded CNN across all the investigated field components and sampling regions. On an independent test set of 200 previously unseen geometrical configurations, periodic padding reduces the mean absolute error (MAE) by 1.9–51.3% for the periodic gold metasurface, depending on the field component and observation plane. Similarly, mirror padding reduces the MAE by 13.5–36.7% for the $TiO_2$ metasurface simulated using PEC/PMC symmetry boundaries. The improvement is therefore systematic in the measured mean errors, although its magnitude depends strongly on the electromagnetic response being reconstructed.

Importantly, these improvements cannot be attributed simply to replacing zero padding with a nonzero extension. Introducing mirror padding in the periodic gold and air datasets substantially increases the prediction error, while periodic padding produces similarly detrimental effects when applied to the reflection-symmetric $TiO_2$ dataset. This complementary behavior provides evidence that the performance gain depends on the compatibility between the feature-map extension and the boundary topology of the underlying electromagnetic problem, rather than on the padding operator alone. Accordingly, the relevant architectural prior is not the introduction of additional information into the network, but the selection of an extension rule consistent with the spatial relationships prescribed by the reference simulation.

The spatial error distributions provide further insight into the different magnitudes of improvement. In the air plane above the gold metasurface, zero padding produces systematic boundary-related artifacts that extend toward the interior of the computational domain, whereas periodic padding substantially suppresses these distortions. Within the gold and $TiO_2$ layers, however, prediction errors are predominantly concentrated near material interfaces, where sharp electromagnetic-field variations and spatial downsampling make accurate reconstruction more challenging. Although boundary-aware padding improves the prediction accuracy in these regions, it cannot eliminate inaccuracies associated with the representation of strongly varying fields. This distinction is particularly evident for the Ez component inside gold, where the improvement is limited to approximately 1.9%. These observations suggest that the benefit of boundary-compatible padding is greatest when the artificial extension of the feature maps constitutes a major source of reconstruction error, whereas other limitations may dominate in the presence of sharp material interfaces.

Beyond predictive accuracy, the results reveal an important advantage in terms of data efficiency. In the air-plane benchmark, periodic padding achieves lower median test errors using only 250 training samples than the zero-padded CNN trained on the complete dataset of 1,900 samples. This corresponds to an 86.8% reduction in the number of training samples, while still improving the relative L1 error by 20.2%, 41.2%, and 26.9% for $|E_x|$, $|E_y|$, and $|E_z|$, respectively. Notably, this comparison was performed using the same number of optimization steps, thereby separating the effect of dataset size from differences in the training budget. Since the generation of electromagnetic training data requires computationally expensive full-wave simulations, reducing the number of reference simulations needed to achieve a target accuracy represents a potentially significant advantage for surrogate-assisted photonic design. Nevertheless, this experiment was deliberately conducted in the air plane, where the smoother field distributions allow the influence of boundary compatibility to be investigated with reduced interference from material-interface reconstruction errors. The same reduction in data requirements should therefore not be assumed for more complex field distributions without further investigation.

Boundary-aware padding also affects the optimization dynamics. For the $|E_y|$ component, the number of training epochs required to reach the minimum mean validation loss of the corresponding zero-padded baseline decreases by factors of approximately 6.7, 3.2, and 4.6 for air, gold, and $TiO_2$, respectively. These results indicate that the boundary-compatible architecture can attain a prescribed predictive accuracy with substantially fewer optimization epochs. Across 25 independent training realizations, the BA-CNN also achieves lower median minimum validation losses, indicating improved consistency in the attained predictive performance. However, the reduction in run-to-run variability is not uniform across all statistical measures. In particular, the distributions of the epochs at which the minimum validation loss is reached can become broader with boundary-aware padding, and the interquartile range of the attained loss is not always reduced. Therefore, improved predictive accuracy and faster attainment of a reference loss should be distinguished from the predictability of the optimal stopping epoch. Taken together, these observations suggest that boundary-compatible padding provides a more favorable inductive bias for optimization, without necessarily producing identical convergence behavior across different electromagnetic configurations.

The observed improvements can be interpreted in terms of the relationship between the local structure of convolutional operations and the differential operators governing electromagnetic fields. As discussed in Section 4.1, both convolutional kernels and discretized differential operators act on local spatial neighborhoods, although the former employ learned coefficients while the latter are determined by the governing equations and the discretization scheme. In this context, the padding operator plays a fundamental role by determining how these neighborhoods are extended beyond the finite computational domain. Matching this extension to the boundary topology of the electromagnetic problem allows convolutional filters to process neighborhoods consistent with the spatial connectivity of the reference simulation, without explicitly enforcing Maxwell's equations.

This interpretation is closely related to the translation equivariance of convolutional operations. In periodic domains, periodic padding preserves the equivariance of individual convolutions under cyclic translations, allowing shared kernels to operate consistently across opposite feature-map boundaries. Conversely, zero padding introduces artificial neighborhoods near the computational edges, where the same kernels encounter spatial configurations that differ from those in the interior. As a result, the network may need to develop additional representations to compensate for these boundary-induced discrepancies. This provides a plausible explanation for the systematic boundary-localized errors observed with zero padding and their suppression when periodic padding is employed. Furthermore, the reduced prediction errors, improved data efficiency, and faster attainment of a common validation accuracy are consistent with the interpretation that boundary-compatible padding reduces the burden of learning corrections associated with an artificial domain extension.

Further insight into the influence of convolutional padding on the learned spatial representations is provided by the intermediate activation maps shown in **Figure 6a,b**. To examine the collective response of the convolutional filters without relying on the selection of individual activation channels, we computed the mean activation map across all filters at each ReLU layer. Each column corresponds to one convolutional operation block, allowing the evolution of the spatial representations to be followed as the feature-map resolution progressively increases. Although both architectures exhibit comparable activation patterns in the initial layers, their representations become increasingly different in the deeper convolutional blocks. Periodic padding produces spatially distributed activations, with structured patterns extending across the computational domain. In contrast, zero padding progressively develops more pronounced boundary-selective responses, with the mean activations becoming concentrated near the feature-map edges. This behavior is consistent with the interpretation that the artificial extension introduced by zero padding influences the spatial representations learned by the convolutional filters, whereas periodic padding maintains neighborhoods compatible with the periodic topology of the simulated domain. To assess whether this behavior persists beyond the representative sample, we quantified the Pearson correlation between the activation maps and a binary boundary mask across all 200 independent test samples (**Figure S13**). The zero-padded network exhibits substantially higher positive boundary correlations in the deeper layers, while the periodic-padding network maintains correlations close to zero. The complete sets of individual filter activations are reported **Figure S14** and **Figure S15**.

An alternative approach to addressing position-dependent effects in CNNs is to provide explicit spatial-coordinate information. To investigate whether this strategy could compensate for the artificial boundary extension introduced by zero padding, we implemented a coordinate-based positional encoding inspired by the CoordConv approach[45]. Two normalized coordinate channels, representing the x and y positions, were concatenated with the intermediate feature maps before the convolutional operations in the decoder. This modification increases the number of trainable parameters by approximately 1.36%, while retaining the original zero-padding strategy (the network architecture is shown in **Figure S16**). These improvements do not translate into better predictive accuracy on the independent test set. As shown in **Figure 6c**, the coordinate-augmented CNN exhibits slightly higher mean absolute errors than the conventional zero-padded model for all three field components, with increases of 7.3%, 9.4%, and 3.3%, respectively. Similar trends are observed for RMSE and relative L1 error, whereas periodic padding consistently achieves substantially lower errors across all metrics (**Table S10**). These findings indicate that, within the investigated architecture, explicitly providing spatial coordinates does not reproduce the benefits of boundary-compatible padding. Indeed, coordinate encoding enables the network to learn position-dependent representations, but does not correct the artificial extension of convolutional neighborhoods or restore cyclic translation equivariance. The two approaches therefore introduce distinct architectural biases, supporting the interpretation that compatibility between the convolutional neighborhoods and the physical domain topology plays a more important role than explicit positional information alone in the present prediction task.

The proposed interpretation must nevertheless be considered within the limitations of the present framework. Because padding is applied to intermediate feature maps rather than directly to the predicted electromagnetic fields, the BA-CNN does not impose the complete vector boundary conditions of Maxwell's equations at every network layer. Periodic padding establishes a feature-map extension consistent with the topology of a periodically repeated unit cell, whereas mirror padding introduces a reflection-symmetric extension compatible with the field-magnitude targets investigated for the PEC/PMC-reduced domain. In particular, mirror padding does not explicitly encode the component-dependent field parities associated with electric and magnetic symmetry planes. Therefore, the proposed method should be regarded as a boundary-condition-compatible inductive bias rather than an exact electromagnetic boundary solver. Its effectiveness also depends on the relevance of the prescribed boundary topology to the prediction task and does not guarantee the satisfaction of Maxwell's equations throughout the computational domain.

Accordingly, the prediction errors reported here quantify the fidelity of the neural surrogate to the reference FEM solutions rather than its direct agreement with experimental measurements. The contribution of boundary-compatible padding is thus to reduce the additional reconstruction error introduced by the neural surrogate for a given electromagnetic reference model.

From an architectural perspective, boundary-aware padding is complementary to physics-informed neural networks and other approaches that incorporate governing-equation residuals into the training objective. Unlike equation-based regularization, the proposed method does not require the evaluation of Maxwell-equation residuals, the introduction of additional loss terms, or the optimization of their relative weights. Instead, it incorporates a known property of the electromagnetic simulation directly into the convolutional architecture, without increasing the number of trainable parameters. The resulting surrogate also offers substantial computational advantages: while a single COMSOL simulation requires approximately 17 min 46 s, including mesh generation and electromagnetic field calculation, inference with the trained BA-CNN requires only 157.30 ms to predict one electric-field component at a single observation plane. Although these timings refer to different computational workloads, they highlight the potential of the proposed approach for applications requiring repeated electromagnetic predictions, such as iterative metasurface optimization and inverse design. Boundary-aware padding is therefore particularly attractive when the boundary topology is fixed across the dataset, while remaining compatible with equation-based regularization when stronger physical constraints are required.

The proposed boundary-aware convolutional framework may be extended beyond periodic and reflection-symmetric domains to more general electromagnetic boundary treatments. For oblique illumination of periodic structures, Bloch–Floquet conditions provide a natural extension through phase-shifted periodic padding when complex-valued fields are represented. A more challenging direction concerns open electromagnetic domains terminated by perfectly matched layers (PMLs). Unlike periodic or mirror boundary conditions, PMLs cannot be represented by a simple spatial extension of the feature maps, as they rely on complex coordinate stretching to attenuate outgoing waves while preserving impedance matching at the interface. Through the transformation-optics formulation, this operation can equivalently be described by spatially varying, complex-valued anisotropic permittivity and permeability tensors. This equivalence suggests the possibility of developing PML-aware neural operators that explicitly incorporate absorbing regions or approximate the outgoing-wave continuation through a physically constrained extension mechanism. Such an approach would require the representation of complex electromagnetic fields and their propagation along the absorbing direction. Although not investigated in the present work, this generalization could extend boundary-aware convolutional architectures to open-domain electromagnetic problems, including isolated nanostructures and three-dimensional photonic devices.

Beyond the extension to more general electromagnetic boundary conditions, an important direction concerns the range of physical observables predicted by the neural surrogate. Spatially resolved electromagnetic-field distributions are fundamental to understanding light confinement, resonant coupling, and light–matter interactions in nanophotonic structures. Their experimental characterization, however, remains challenging, particularly within metallic and dielectric nanostructures, where access to the local field requires sophisticated characterization techniques that generally probe indirect observables[46,47]. The ability to rapidly reconstruct these field distributions is therefore particularly valuable for the physical interpretation and optimization of photonic devices. A complementary extension of the proposed framework would be to incorporate wavelength-dependent predictions of absorptance, reflectance, and transmittance (A, R, and T). These quantities are more readily accessible through conventional optical spectroscopy, enabling direct quantitative benchmarking against published experimental and numerical results[48,49]. Combining spatially resolved near-field predictions with spectral optical responses would further broaden the applicability of boundary-aware neural surrogates to experimentally driven metasurface design and optimization.

In conclusion, the present results establish convolutional padding as a physically meaningful design choice for neural surrogates of electromagnetic near fields. Matching the feature-map extension to the boundary topology of the reference simulation improves generalization to unseen geometrical configurations, reduces systematic spatial artifacts, and enables more data-efficient learning and faster attainment of reference accuracy in the investigated benchmarks. The comparison with deliberately mismatched padding operators and coordinate-based positional encoding further supports the interpretation that boundary compatibility provides a distinct architectural advantage. Rather than enforcing Maxwell's equations directly, the BA-CNN incorporates a selected physical property into the structure of the learned operator, offering a simple and computationally inexpensive strategy for improving electromagnetic surrogate models and a potential foundation for more general boundary-aware neural architectures.

# 4. Methods

## 4.1. Boundary-Aware Convolution and Translation Equivariance

### Convolution on finite domains

Convolutional neural networks (CNNs) process spatial information through local kernels whose learnable coefficients are shared across the computational domain. For a two-dimensional multichannel feature map $x$, defined on a finite discrete domain $\Omega$, the output of a convolutional layer at spatial position $(i,j)$ can be expressed as

$$y_{o,i,j} = b_o + \sum_{c=1}^{C_{\text{in}}} \sum_{(m,n)\in\mathcal{S}} W_{o,c,m,n} \, [E_B x]_{c,i+m,j+n} \tag{1}$$

Here, $y_o(i,j)$ denotes the output feature map at channel $o$, $C_{\text{in}}$ is the number of input channels, and $W_{o,c}(m,n)$ represents the learnable kernel coefficients connecting input channel $c$ to output channel $o$. The set $\mathcal{S}$ defines the spatial support of the kernel, while $b_o$ is the bias associated with output channel $o$. Equation (1) follows the cross-correlation convention adopted in standard deep-learning implementations, commonly referred to as convolution in CNN architectures. Since the following analysis concerns only the spatial properties of these extensions, channel indices are omitted hereafter without loss of generality.

The operator $E_B$ defines the extension of the input feature map beyond the finite computational domain, with $B$ identifying the padding strategy. For conventional zero padding, this extension is defined as

$$[E_0 x]_{i,j} = \begin{cases} x_{i,j}, & (i,j) \in \Omega \\ 0, & (i,j) \notin \Omega \end{cases} \tag{2}$$

This formulation makes the role of padding explicit: the operation performed at a given position depends not only on the learnable convolutional kernel but also on the values supplied outside the finite feature map. Therefore, different padding strategies define different effective convolutional operators, even when the kernel coefficients and network architecture remain unchanged.

For simplicity, the resulting convolutional operator is denoted by $C_{W,B}$, where the subscripts identify the kernel weights and the boundary-extension strategy, respectively.

## Translation equivariance and periodic boundary extension

A fundamental property of spatial convolution is translation equivariance. On an infinite discrete domain, consider a spatial translation operator $T_{\mathbf{s}}$, where $\mathbf{s} = (s_x, s_y)$ represents an integer-valued displacement. The translated feature map is defined as

$$[T_{\mathbf{s}} x]_{i,j} = x_{(i-s_x),(j-s_y)}$$

Because the same kernel coefficients are shared across spatial positions, convolution commutes with the translation operator:

$$C_W(T_{\mathbf{s}} x) = T_{\mathbf{s}}(C_W x). \tag{3}$$

This property ensures that translating the input produces a corresponding translation of the convolutional response.

On a finite domain, however, translation equivariance depends on the boundary extension adopted during convolution. In particular, standard zero padding does not generally preserve equivariance under translations that wrap across the boundaries of a periodic grid, since values translated beyond the computational domain are replaced by zeros rather than by their periodic counterparts.

Consider a periodic feature map defined on

$$\Omega = \{0, \ldots, N-1\} \times \{0, \ldots, M-1\},$$

where $N$ and $M$ denote the number of spatial samples along the two directions. Periodic padding extends the feature map according to

$$\left[E_{\mathrm{per}} x\right]_{i,j} = x_{(i \bmod N),(j \bmod M)} \tag{4}$$

This extension connects opposite boundaries of the finite grid, reproducing the spatial connectivity of a periodically repeated domain.

The corresponding cyclic translation operator is defined as

$$[T_{\mathbf{s}} x]_{i,j} = x_{(i-s_x) \bmod N,(j-s_y) \bmod M} \tag{5}$$

Unlike an ordinary translation on a finite rectangular array, this transformation wraps the translated values across opposite boundaries.

To examine the effect of periodic padding on translation equivariance, we consider a stride-one convolution on a periodic grid of dimensions $N \times M$. Let $(i,j)$ denote a spatial position, $(m,n) \in \mathcal{S}$ a kernel offset, and $\mathbf{s} = (s_x, s_y)$ an integer-valued spatial translation. Omitting channel indices for clarity, the periodic convolution applied to the cyclically translated input can be expressed as

$$
\begin{aligned}
\left[C_{W,\mathrm{per}}T_{\mathbf{s}}x\right]_{i,j} &= b + \sum_{(m,n)\in\mathcal{S}} W_{m,n}\, x_{(i+m-s_x) \bmod N,\,(j+n-s_y) \bmod M} \\
&= \left[T_{\mathbf{s}}C_{W,\mathrm{per}}x\right]_{i,j}
\end{aligned}
\tag{6}
$$

The modulo operations ensure that the spatial indices wrap around the periodic boundaries. Since the kernel coefficients are shared across spatial positions, applying the convolution before or after a cyclic translation produces the same result. Therefore, the periodic convolutional operator commutes with the cyclic translation operator:

$$
C_{W,\mathrm{per}}T_{\mathbf{s}} = T_{\mathbf{s}}C_{W,\mathrm{per}} \tag{7}
$$

Equation (7) establishes that a stride-one convolution with periodic padding is equivariant under cyclic translations of the finite periodic grid. The result follows from the spatial sharing of kernel coefficients and the preservation of periodic neighborhoods across opposite boundaries.

This property is particularly relevant for electromagnetic simulations of periodic metasurfaces, where periodic boundary conditions establish a corresponding spatial connection between opposite edges of the computational unit cell. Periodic padding introduces an analogous topology into the intermediate feature maps, avoiding the artificial neighborhoods generated by zero padding.

It should be noted that Equation (7) applies to the individual periodic convolutional operator. Although pointwise nonlinear activation functions preserve the corresponding spatial transformation, operations that change spatial resolution may not preserve exact equivariance under arbitrary pixel translations. Therefore, the complete BA-CNN architecture is not assumed to be exactly translation equivariant at every spatial scale. Instead, periodic padding provides a topology-compatible extension for the convolutional operations throughout the network.

## Relationship with local differential operators

The motivation for boundary-aware convolution can be further understood by considering the local mathematical structure of Maxwell's equations.

For time-harmonic electromagnetic fields with an $e^{-i\omega t}$ temporal dependence, the electric-field wave equation can be written as

$$
\nabla \times \left[\mu^{-1}(\mathbf{r})\nabla \times \mathbf{E}(\mathbf{r})\right] - \omega^2\varepsilon(\mathbf{r})\mathbf{E}(\mathbf{r}) = i\omega\mathbf{J}(\mathbf{r}). \tag{8}
$$

Here, $\mathbf{E}(\mathbf{r})$ is the complex electric-field phasor, $\varepsilon(\mathbf{r})$ and $\mu(\mathbf{r})$ denote the spatially dependent permittivity and permeability, $\omega$ is the angular frequency, and $\mathbf{J}(\mathbf{r})$ represents the impressed electric-current density. Equation (8) assumes scalar constitutive parameters and no impressed magnetic-current sources. In source-free regions, $\mathbf{J} = 0$.

The differential operators appearing in Maxwell's equations are local: their evaluation at a given spatial position depends on the electromagnetic field and its derivatives in the surrounding infinitesimal neighborhood. Upon spatial discretization, these derivatives can be approximated using local finite-difference stencils. For example, a first-order spatial derivative of a sufficiently smooth scalar function $f$ can be approximated as

$$\left.\frac{\partial f}{\partial x}\right|_{i,j} \approx \frac{f_{i+1,j} - f_{i-1,j}}{2\Delta x} \tag{9}$$

This central-difference operation evaluates a weighted combination of neighboring field values and can be represented through a discrete convolutional or cross-correlation kernel with prescribed coefficients. This correspondence has recently been exploited in physics-driven convolutional operators, where finite-difference kernels and boundary-compatible extensions are combined to evaluate differential operators and incorporate physical constraints into the learning framework[44].

A similar mathematical structure appears in CNNs, where local kernels aggregate information from neighboring feature-map values. However, an important distinction exists between these operations: numerical differential stencils are determined by the governing equations and discretization scheme, whereas CNN kernel coefficients are optimized from training data. In the present work, the differential operators of Maxwell's equations are not explicitly discretized within the network. Instead, we exploit the structural correspondence between numerical stencils and convolutional neighborhoods to motivate a boundary-compatible extension of the learned feature maps.

Furthermore, in heterogeneous electromagnetic media, the constitutive parameters vary spatially, and the resulting electromagnetic fields are not generally translation invariant. The analogy therefore concerns the locality and spatial sharing of computational operations rather than a direct equivalence between convolutional kernels and Maxwell's differential operators.

The treatment of domain boundaries provides an additional structural connection. In numerical discretizations, boundary conditions determine how a local differential stencil is evaluated when its support overlaps the computational boundary. Similarly, in a CNN, the padding operator determines how the neighborhood of a convolutional kernel is completed near the boundaries of a finite feature map.

Selecting a padding operator compatible with the boundary topology of the reference electromagnetic simulation therefore introduces a physically motivated architectural prior. This approach does not require the learned kernels to reproduce a particular differential operator, but instead constrains the spatial connectivity of the neighborhoods made available to them.

## Mirror padding and reflection symmetry

For electromagnetic simulations exploiting reflection symmetries through PEC and PMC boundary conditions, we employ mirror padding to extend the intermediate feature maps. For a feature map of spatial dimensions $N \times M$, the extension is defined by Equation (10),

$$[E_{\mathrm{mir}}x]_{i,j} = x_{\rho_N(i),\rho_M(j)} \tag{10}$$

Here, $\rho_L$ represents the one-dimensional reflection mapping for a domain of length $L$. In the implementation adopted in this work, the reflection includes the boundary samples. Specifically, the reflection index is given by

$$\rho_L(k) = \begin{cases} -k-1, & -p \leq k < 0 \\ k, & 0 \leq k < L \\ 2L-1-k, & L \leq k < L+p \end{cases}$$

The reflection is implemented by reversing the first and last $p$ samples along each spatial dimension, including the boundary samples themselves. This corresponds to symmetric mirror padding, in which the values adjacent to the computational boundaries are repeated in the extended feature map. Unlike periodic padding, which connects opposite edges of the feature map, mirror padding constructs a reflection-based extension of the local convolutional neighborhoods.

This extension corresponds to symmetric mirror padding, in which the boundary values are repeated during reflection. The same operation is applied independently along the two spatial dimensions of each feature map.

Unlike periodic padding, which connects opposite boundaries through cyclic translations, mirror padding extends feature maps through reflection. This provides a boundary extension compatible with the reflection-symmetry structure of the considered computational domain.

Nevertheless, the architectural extension should not be interpreted as an exact implementation of the electromagnetic PEC and PMC boundary conditions. These conditions impose component-dependent constraints on the electromagnetic vector fields, potentially involving different reflection parities. The present study considers the magnitudes of individual electric-field components, for which a symmetric mirror extension provides a suitable architectural prior in the investigated symmetry-reduced configuration.

Furthermore, padding is applied to intermediate learned feature maps rather than directly to the electromagnetic fields. The proposed Boundary-Aware Convolutional Neural Network (BA-CNN) therefore does not enforce Maxwell's equations or the complete electromagnetic boundary conditions at every network layer. Instead, it incorporates selected information about the topology and symmetry of the reference electromagnetic problem into the convolutional operations.

## 4.2. Electromagnetic Simulations and Dataset Generation

To investigate the influence of boundary-compatible padding on electromagnetic-field prediction, we considered two metasurface configurations characterized by different lateral boundary conditions. Full-wave electromagnetic simulations were performed using the finite-element method implemented in COMSOL Multiphysics.

The first system corresponds to the plasmonic gold nanohole metasurface previously investigated by Kazemzadeh et al.[38], whose electromagnetic simulation dataset is also employed in the present study. The structure consists of a square unit cell of lateral dimensions $280 \times 280$ $nm^2$ and thickness 35 nm, patterned with a $4 \times 4$ array of nanoholes on a glass substrate with refractive index ($n=1.5$). The nanohole diameters were randomly varied between 20 and 50 nm to generate different geometrical configurations. The center-center distance was 70 nm. Periodic boundary conditions were imposed along both lateral directions to represent an infinitely repeated metasurface.

For each configuration, the magnitudes of the three Cartesian electric-field components, $|E_x|$, $|E_y|$, and $|E_z|$, were extracted at two observation planes: the mid-plane of the gold layer, located 17.5 nm above the substrate, and a plane in air, located 17.5 nm above the upper surface of the gold layer. These two observation planes provide complementary prediction tasks, including strongly varying electromagnetic fields within the metallic layer and comparatively smoother field distributions above the metasurface.

The second configuration consists of a dielectric metasurface composed of a 4 × 4 array of $TiO_2$ nanopillars arranged within a square unit cell of lateral dimensions 250 × 250 $nm^2$ on a glass substrate (n=1.5). The nanopillars have a height of 200 nm, while their radii were randomly selected between 10 and 30 nm. The pillar-pillar pitch was 62.5 nm. Perfect Electric Conductor (PEC) and Perfect Magnetic Conductor (PMC) boundary conditions were applied along the $x$ and $y$ directions, respectively, exploiting the reflection symmetries of the electromagnetic problem. For this configuration, the electric-field magnitudes were extracted at the mid-plane of the $TiO_2$ layer, located 100 nm above the substrate.

Both configurations were illuminated from the substrate side by an x-polarized continuous-wave plane wave at a wavelength of 785 nm, with an electric-field amplitude of 1 V/m along the x-direction $E_x$ and propagating along the positive z-direction (+z). Perfectly matched layers (PMLs), each with a thickness of 300 nm along the z-direction, were employed above and below the metasurface structures to absorb outgoing radiation and minimize artificial reflections from the outer computational boundaries. These absorbing regions were included in the reference electromagnetic simulations and were not represented through the lateral padding operators of the CNN.

The simulated electric-field distributions were sampled on 128 × 128 spatial grids and subsequently downsampled to 32 × 32 matrices for neural-network training. Each field distribution was paired with a 4 × 4 matrix describing the corresponding geometrical configuration, containing either the nanohole diameters for the gold metasurface or the nanopillar radii for the dielectric metasurface.

For each prediction task, the data were divided into 1,900 training samples, 100 validation samples, and 200 additional samples reserved for independent testing. The test configurations were excluded from both network training and validation-based model selection. The target electric-field distributions were normalized using the mean electric-field magnitude calculated from the corresponding training dataset. The same normalization factor was subsequently applied to validation and test data, ensuring that no information from the independent test set entered the training procedure.

Separate surrogate models were developed for each electric-field component and observation plane, allowing the effect of the padding strategy to be evaluated independently across different electromagnetic responses.

## 4.3. Neural Network Architecture and Training

The BA-CNN architecture was designed to predict spatially resolved electromagnetic-field magnitudes directly from the geometrical parameters of a metasurface. The network maps a 4 × 4 input representation onto a 32 × 32 output distribution through four convolutional operation blocks. Each pixel of the 4 × 4 represents the radius of the meta-atom.

Each block contains two consecutive convolutional layers with 5 × 5 kernels, each followed by batch normalization and a rectified linear unit (ReLU) activation. Before the convolutional operations, the feature maps are extended with a four-pixel padding frame according to the selected padding strategy. The two convolutional layers then process the extended feature maps using shared learnable kernels.

Upsampling layers increase the spatial resolution by a factor of two between successive stages, while the final convolutional layer produces the predicted electric-field magnitude. The resulting architecture contains approximately 200,000 trainable parameters.

To isolate the influence of boundary extension, the same architecture was trained with different padding operators. A conventional CNN employing zero padding was adopted as the baseline, while the BA-CNN employed periodic padding for the gold metasurface and mirror padding for the $TiO_2$ configuration.

Additional models employing boundary-incompatible extensions were investigated as negative controls. Specifically, mirror padding was applied to the periodic gold and air datasets, whereas periodic padding was applied to the PEC/PMC symmetry-reduced $TiO_2$ dataset. These comparisons were designed to distinguish the effect of boundary-topology compatibility from the more general replacement of zero padding with a nonzero extension.

The mirror-padding operator was implemented through symmetric reflection of the intermediate feature maps along the two spatial directions. For a padding width $p$, the first $p$ rows of the feature map were reversed and concatenated above the input, while the last $p$ rows were reversed and concatenated below it. The same procedure was subsequently applied along the horizontal direction, resulting in a symmetric extension that includes repeated boundary values, as formally described by Equation (10).

The padding operator represents the only architectural difference between the compared models. The number of convolutional layers, kernel dimensions, trainable parameters, training datasets, and optimization settings were otherwise held costant.

Each network was trained independently to predict the magnitude of a single electric-field component at a specified observation plane. Training was performed using the Adam optimizer with a learning rate of $10^{-4}$, a batch size of 64, and mean absolute error (MAE) as the loss function. Each model was trained for 400 epochs in the main experiments.

To account for the variability associated with random weight initialization, the training procedure was repeated 25 times for each network configuration. Each realization employed an independent Glorot-uniform initialization while maintaining identical optimization settings.

During each training realization, the network checkpoint achieving the lowest validation loss was retained. The distributions of minimum training and validation losses across independent realizations were subsequently analyzed to evaluate the reproducibility and robustness of the training outcomes.

The two compared models were built in TensorFlow 3.10 and trained simultaneously on two NVIDIA L40S GPU clusters and an Intel Xeon Silver 4110y CPU. Total training time took 72 hours.

For test-set comparisons, the checkpoint achieving the lowest validation loss across the independent training realizations was selected for each prediction task and padding configuration. This model was then evaluated on the 200 held-out samples, which were not used for optimization or checkpoint selection.

## Training-set size experiment

To investigate the effect of boundary-compatible padding on data efficiency, an additional experiment was conducted using the air-plane dataset of the periodic gold metasurface.

This dataset was selected because the smoother electromagnetic-field distributions above the metallic layer reduce the influence of reconstruction errors associated with sharp material interfaces, allowing the effect of the boundary-extension strategy to be examined more directly.

The number of training samples was varied among 100, 250, 500, 750, 1000, 1,500, and 1,900, while keeping the validation set of 100 samples and the independent test set of 200 samples unchanged.

To maintain a comparable optimization budget across training-set sizes, the total number of optimizer-update steps was fixed at 12,000. Accordingly, the number of epochs was adjusted based on the training-set size and batch size, ranging from 400 epochs for the complete training dataset to 6,000 epochs for the smallest subset.

For each dataset size and padding configuration, the training procedure was independently repeated ten times using different random weight initializations. The checkpoint achieving the minimum validation loss was retained for each realization.

The predictive performance of each trained model was subsequently evaluated on the same independent test set of 200 previously unseen geometrical configurations. This procedure enables a comparison of zero and periodic padding under equivalent training-step budgets, while isolating the influence of the available training-data volume.

## 4.4. Evaluation Metrics and Statistical Analysis

The predictive accuracy of the investigated architectures was evaluated using three complementary metrics: mean absolute error (MAE), root mean square error (RMSE), and relative L1 error.

Let $y_{k,p}$ denote the reference electric-field magnitude at spatial position $p$ for test sample $k$, and let $\hat{y}_{k,p}$ represent the corresponding predicted value. Each predicted field distribution contains $P = 32 \times 32$ spatial samples.

For each test sample $k$, the mean absolute error is defined as

$$\mathrm{MAE}_k = \frac{1}{P} \sum_{p=1}^{P} \left| y_{k,p} - \hat{y}_{k,p} \right| \tag{11}$$

The root mean square error is defined as

$$\mathrm{RMSE}_k = \sqrt{\frac{1}{P} \sum_{p=1}^{P} \left( y_{k,p} - \hat{y}_{k,p} \right)^2} \tag{12}$$

The relative L1 error is calculated independently for each sample as

$$\mathrm{rel_L1}_k = \frac{\sum_{p=1}^{P} \left| y_{k,p} - \hat{y}_{k,p} \right|}{\sum_{p=1}^{P} \left| y_{k,p} \right|}. \tag{13}$$

Unlike the mean absolute percentage error (MAPE), the relative L1 metric does not involve division by individual reference values at each spatial position. It therefore reduces the numerical sensitivity associated with field magnitudes approaching zero.

Importantly, the relative L1 error was evaluated on a sample-by-sample basis before calculating summary statistics across the independent test set. Accordingly, the reported distributions and median errors represent the variability of the relative reconstruction error across individual test configurations.

For the main test-set comparisons, the three error metrics were averaged over the 200 independent samples, and the corresponding 95% confidence intervals were reported.

To investigate the spatial distribution of reconstruction errors, the absolute prediction error was averaged independently at each spatial location across the complete test set. For a given pixel $p$, this quantity is defined as

$$\overline{\mathrm{MAE}}(p) = \frac{1}{N_{\mathrm{test}}} \sum_{k=1}^{N_{\mathrm{test}}} \left| y_{k,p} - \hat{y}_{k,p} \right|, \tag{14}$$

where $N_{\mathrm{test}} = 200$ is the number of independent test samples.

The resulting spatial error maps identify regions in which the predictions differ most strongly from the full-wave reference simulations and allow the influence of the padding strategy near material interfaces and computational boundaries to be examined.

In addition to test-set prediction accuracy, the reproducibility of the training procedure was assessed through the distributions of the minimum training and validation losses obtained across independent training realizations. These distributions were summarized using measures of central tendency and dispersion, including the median and interquartile range.

The optimization dynamics were evaluated by comparing the mean validation-loss trajectories across independent realizations. To quantify the speed at which each architecture attained a common predictive accuracy, a reference loss was defined as the minimum of the mean validation-loss trajectory achieved by the zero-padded CNN over the prescribed training budget.

The epochs-to-baseline metric was then defined as the first epoch at which the mean validation loss of each architecture reached this reference value. This metric provides a comparative measure of the number of training epochs required to attain a common validation accuracy, rather than an estimate of asymptotic convergence.

The effects of random initialization on the attained minimum validation loss and its corresponding training epoch were additionally examined through scatter plots and statistical distributions. These analyses provide complementary information about the final prediction accuracy, training variability, and optimization behavior of the boundary-compatible and conventional architectures.

# Associated content

## Supporting Information

Supporting Information includes detailed test-set performance metrics, training-data efficiency analysis, spatial error distributions, optimization dynamics, statistical comparisons, intermediate feature-map activations, and coordinate-based positional encoding experiments.

## Data Availability Statement

All code is made freely available at https://gitlab.iit.it/cbn003-public/boundary_aware_cnn. This includes the code for the network architecture and training. The training dataset is available from the corresponding author upon reasonable request.

# Author Information

## Corresponding Authors

**Giulio Mastrototaro** - *Istituto Italiano di Tecnologia – Center for Biomolecular Nanotechnologies, Arnesano (LE), Italy; Università del Salento – Dipartimento di Ingegneria dell’Innovazione, Lecce (LE), Italy*; https://orcid.org/0009-0007-5499-5532 Email: giulio.mastrototaro@iit.it

**Ferruccio Pisanello** - *Istituto Italiano di Tecnologia – Center for Biomolecular Nanotechnologies, Arnesano (LE), Italy;* https://orcid.org/0000-0002-1489-7758 Email: ferruccio.pisanello@iit.it

## Authors

**Annabella la Grasta** - *Istituto Italiano di Tecnologia – Center for Biomolecular Nanotechnologies, Arnesano (LE), Italy*; https://orcid.org/0009-0004-1230-5853

**Mohammadrahim Kazemzadeh** - *Istituto Italiano di Tecnologia – Center for Biomolecular Nanotechnologies, Arnesano (LE), Italy*

**Massimo de Vittorio** - *Istituto Italiano di Tecnologia– Center for Biomolecular Nanotechnologies, Arnesano (LE), Italy, Università del Salento –Dipartimento di Ingegneria dell’Innovazione, Lecce (LE), Italy; IDUN section, Department of Health Technology, Technical University of Denmark, DK-2800 Kongens Lyngby, Denmark;* https://orcid.org/0000-0003-1601-6392

[⊥] M. K. and F. P. are co-last authors.

## Acknowledgments

G.M., M.D.V. and F. P. are funded by the European Union (ERC, MINING, 101125498).

Views and opinions expressed are however those of the author(s) only and do not necessarily reflect those of the European Union or the European Research Council. Neither the European Union nor the granting authority can be held responsible for them.

The authors declare no competing financial interest.

# References

(1) Fu, Z.; Chen, Y.; Shi, F.; Jin, R.; Guo, J.; Zhang, Y.; Yu, F.; Chen, J.; Huang, L.; Zhou, C.; Chen, X.; Lu, W.; Alù, A.; Li, G.; Qiu, C.-W. High-Order Photonic Degeneracy Enables Topological Reconfiguration in Bound States in the Continuum. *Nat Commun* **2026**, *17* (1), 9203. https://doi.org/10.1038/s41467-026-75967-w

(2) Ji, J.; Sánchez-Gil, J. A.; Peeters, D.; Holman, W.; Hoang, T. X.; Van Mechelen, D.; Gómez Rivas, J. Near-Field Probing of the Local Density of Optical States Enhanced by Bound States in the Continuum in Nonlocal Metasurfaces. *Nat Commun* **2025**, *16* (1), 11597. https://doi.org/10.1038/s41467-025-66653-4

(3) van Gorp, F.; Liu, W.; Coulais, C.; van de Groep, J. Nonlocal Mechano-Optical Metasurfaces. *ACS Photonics* **2025**, *12* (11), 5978–5984. https://doi.org/10.1021/acsphotonics.5c01385

(4) Malek, S. C.; Norden, T.; Doiron, C. F.; Santiago-Cruz, T.; Yu, J.; Cerjan, A.; Padmanabhan, P.; Brener, I. Giant Enhancement of Four-Wave Mixing by Doubly Zone-Folded Nonlocal Metasurfaces. *ACS Nano* **2025**, *19* (40), 35609–35617. https://doi.org/10.1021/acsnano.5c10747

(5) Sisler, J.; Thureja, P.; Grajower, M. Y.; Sokhoyan, R.; Huang, I.; Atwater, H. A. Electrically Tunable Space–Time Metasurfaces at Optical Frequencies. *Nat. Nanotechnol.* **2024**, *19* (10), 1491–1498. https://doi.org/10.1038/s41565-024-01728-9

(6) Bérenger, J.-P. *Perfectly Matched Layer (PML) for Computational Electromagnetics*; Synthesis Lectures on Computational Electromagnetics; Springer International Publishing: Cham, 2007. https://doi.org/10.1007/978-3-031-01696-7

(7) Tanriover, I.; Lee, D.; Chen, W.; Aydin, K. Deep Generative Modeling and Inverse Design of Manufacturable Free-Form Dielectric Metasurfaces. *ACS Photonics* **2023**, *10* (4), 875–883. https://doi.org/10.1021/acsphotonics.2c01006

(8) An, S.; Fowler, C.; Zheng, B.; Shalaginov, M. Y.; Tang, H.; Li, H.; Zhou, L.; Ding, J.; Agarwal, A. M.; Rivero-Baleine, C.; Richardson, K. A.; Gu, T.; Hu, J.; Zhang, H. A Deep Learning Approach for Objective-Driven All-Dielectric Metasurface Design. *ACS Photonics* **2019**, *6* (12), 3196–3207. https://doi.org/10.1021/acsphotonics.9b00966

(9) Dong, Y.; An, S.; Jiang, H.; Zheng, B.; Tang, H.; Huang, Y.; Zhao, H.; Zhang, H. Advanced Deep Learning Approaches in Metasurface Modeling and Design: A Review. *Progress in Quantum Electronics* **2025**, *99*, 100554. https://doi.org/10.1016/j.pquantelec.2025.100554

(10) Ma, W.; Cheng, F.; Liu, Y. Deep-Learning-Enabled On-Demand Design of Chiral Metamaterials. *ACS Nano* **2018**, *12* (6), 6326–6334. https://doi.org/10.1021/acsnano.8b03569

(11) Xu, B.; Shao, J.; Zhao, X.; Xu, H.; Tian, Y.; Chen, N.; Sun, J.; Lin, H.; Bao, Q.; Mai, Y.; Wu, C. Deep-Learning-Enabled Inverse Design of Large-Scale Metasurfaces With Full-Wave Accuracy. *Laser & Photonics Reviews* **2026**, *20* (5), e03115. https://doi.org/10.1002/lpor.202503115

(12) Malkiel, I.; Mrejen, M.; Nagler, A.; Arieli, U.; Wolf, L.; Suchowski, H. Plasmonic Nanostructure Design and Characterization via Deep Learning. *Light Sci Appl* **2018**, *7* (1), 60. https://doi.org/10.1038/s41377-018-0060-7

(13) Wu, N.; Jia, Y.; Qian, C.; Chen, H. Pushing the Limits of Metasurface Cloak Using Global Inverse Design. *Advanced Optical Materials* **2023**, *11* (7), 2202130. https://doi.org/10.1002/adom.202202130

(14) Abdelraouf, O. A. M. NanoPhotoNet-NL: AI-Assisted Design of Nonlinear Multilayer Metasurfaces for Broadband Tunable Deep Ultraviolet Emission. *Optics Communications* **2025**, *596*, 132526. https://doi.org/10.1016/j.optcom.2025.132526

(15) Sajedian, I.; Kim, J.; Rho, J. Finding the Optical Properties of Plasmonic Structures by Image Processing Using a Combination of Convolutional Neural Networks and Recurrent Neural Networks. *Microsyst Nanoeng* **2019**, *5* (1), 27. https://doi.org/10.1038/s41378-019-0069-y

(16) An, S.; Zheng, B.; Julian, M.; Williams, C.; Tang, H.; Gu, T.; Zhang, H.; Kim, H. J.; Hu, J. Deep Neural Network Enabled Active Metasurface Embedded Design. *Nanophotonics* **2022**, *11* (17), 4149–4158. https://doi.org/10.1515/nanoph-2022-0152

(17) An, S.; Zheng, B.; Shalaginov, M. Y.; Tang, H.; Li, H.; Zhou, L.; Ding, J.; Agarwal, A. M.; Rivero-Baleine, C.; Kang, M.; Richardson, K. A.; Gu, T.; Hu, J.; Fowler, C.; Zhang, H. Deep Learning Modeling Approach for Metasurfaces with High Degrees of Freedom. *Opt. Express, OE* **2020**, *28* (21), 31932–31942. https://doi.org/10.1364/OE.401960

(18) Wiecha, P. R.; Muskens, O. L. Deep Learning Meets Nanophotonics: A Generalized Accurate Predictor for Near Fields and Far Fields of Arbitrary 3D Nanostructures. *Nano Lett.* **2020**, *20* (1), 329–338. https://doi.org/10.1021/acs.nanolett.9b03971

(19) Jenkins, R. P.; Campbell, S. D.; Werner, D. H. Establishing Exhaustive Metasurface Robustness against Fabrication Uncertainties through Deep Learning. *Nanophotonics* **2021**, *10* (18), 4497–4509. https://doi.org/10.1515/nanoph-2021-0428

(20) Ma, W.; Cheng, F.; Xu, Y.; Wen, Q.; Liu, Y. Probabilistic Representation and Inverse Design of Metamaterials Based on a Deep Generative Model with Semi-Supervised Learning Strategy. *Advanced Materials* **2019**, *31* (35), 1901111. https://doi.org/10.1002/adma.201901111

(21) Chen, J.; Qian, C.; Zhang, J.; Jia, Y.; Chen, H. Correlating Metasurface Spectra with a Generation-Elimination Framework. *Nat Commun* **2023**, *14* (1), 4872. https://doi.org/10.1038/s41467-023-40619-w

(22) Yu, R.; Liu, Y.; Zhu, L. Inverse Design of High Degree of Freedom Meta-Atoms Based on Machine Learning and Genetic Algorithm Methods. *Opt. Express, OE* **2022**, *30* (20), 35776–35791. https://doi.org/10.1364/OE.472280

(23) Liu, Z.; Zhu, D.; Rodrigues, S. P.; Lee, K.-T.; Cai, W. Generative Model for the Inverse Design of Metasurfaces. *Nano Lett.* **2018**, *18* (10), 6570–6576. https://doi.org/10.1021/acs.nanolett.8b03171

(24) So, S.; Rho, J. Designing Nanophotonic Structures Using Conditional Deep Convolutional Generative Adversarial Networks. *Nanophotonics* **2018**, *8* (7), 1255–1261. https://doi.org/10.1515/nanoph-2019-0117

(25) An, S.; Zheng, B.; Tang, H.; Shalaginov, M. Y.; Zhou, L.; Li, H.; Kang, M.; Richardson, K. A.; Gu, T.; Hu, J.; Fowler, C.; Zhang, H. Multifunctional Metasurface Design with a Generative Adversarial Network. *Advanced Optical Materials* **2021**, *9* (5), 2001433. https://doi.org/10.1002/adom.202001433

(26) Dai, M.; Jiang, Y.; Yang, F.; Chattoraj, J.; Xia, Y.; Xu, X.; Zhao, W.; Dao, M. H.; Liu, Y. A Surrogate-Assisted Extended Generative Adversarial Network for Parameter Optimization in Free-Form Metasurface Design. arXiv October 18, 2023. https://doi.org/10.48550/arXiv.2401.02961

(27) Augenstein, Y.; Repän, T.; Rockstuhl, C. Neural Operator-Based Surrogate Solver for Free-Form Electromagnetic Inverse Design. *ACS Photonics* **2023**, *10* (5), 1547–1557. https://doi.org/10.1021/acsphotonics.3c00156

(28) Furat, O.; Gogineni, V. C.; Bindslev, H.; Nadimi, E. S. Physics-Informed Neural Operators for Predicting 3D Electromagnetic Fields Transformed by Metasurfaces. arXiv December 17, 2025. https://doi.org/10.48550/arXiv.2512.15694

(29) Zhang, B.; Rahmat-Samii, Y. A Data-Driven Neural Network Applied to Solving Maxwell’s Equations: A Novel Fourier Neural Operator Approach. *IEEE Antennas and Propagation Magazine* **2026**, *68* (2), 58–71. https://doi.org/10.1109/MAP.2025.3606370

(30) Kang, C.; Seo, J.; Jang, I.; Chung, H. Adjoint Method-Based Fourier Neural Operator Surrogate Solver for Wavefront Shaping in Tunable Metasurfaces. *iScience* **2025**, *28* (1). https://doi.org/10.1016/j.isci.2024.111545

(31) Wang, Y.; Zhang, S. Multi-Receptive-Field Physics-Informed Neural Network for Complex Electromagnetic Media. *Opt. Mater. Express* **2024**, *14* (11), 2740. https://doi.org/10.1364/OME.533643

(32) Liang, B.; Xu, D.; Yu, N.; Xu, Y.; Ma, X.; Liu, Q.; Asif, M. S.; Yan, R.; Liu, M. Physics-Guided Neural-Network-Based Inverse Design of a Photonic–Plasmonic Nanodevice for Superfocusing. *ACS Appl. Mater. Interfaces* **2022**, *14* (23), 27397–27404. https://doi.org/10.1021/acsami.2c05083

(33) Zhang, P.; Hu, Y.; Jin, Y.; Deng, S.; Wu, X.; Chen, J. A Maxwell’s Equations Based Deep Learning Method for Time Domain Electromagnetic Simulations. *IEEE Journal on Multiscale and Multiphysics Computational Techniques* **2021**, *6*, 35–40. https://doi.org/10.1109/JMMCT.2021.3057793

(34) Khan, A.; Lowther, D. A. Physics Informed Neural Networks for Electromagnetic Analysis. *IEEE Transactions on Magnetics* **2022**, *58* (9), 1–4. https://doi.org/10.1109/TMAG.2022.3161814

(35) Chen, Y.; Lu, L.; Karniadakis, G. E.; Negro, L. D. Physics-Informed Neural Networks for Inverse Problems in Nano-Optics and Metamaterials. *Opt. Express, OE* **2020**, *28* (8), 11618–11633. https://doi.org/10.1364/OE.384875

(36) Ren, P.; Rao, C.; Liu, Y.; Wang, J.-X.; Sun, H. PhyCRNet: Physics-Informed Convolutional-Recurrent Network for Solving Spatiotemporal PDEs. *Computer Methods in Applied Mechanics and Engineering* **2022**, *389*, 114399. https://doi.org/10.1016/j.cma.2021.114399

(37) Gao, H.; Sun, L.; Wang, J.-X. PhyGeoNet: Physics-Informed Geometry-Adaptive Convolutional Neural Networks for Solving Parameterized Steady-State PDEs on Irregular Domain. *Journal of Computational Physics* **2021**, *428*, 110079. https://doi.org/10.1016/j.jcp.2020.110079

(38) Kazemzadeh, M.; Mastrototaro, G.; De Vittorio, M.; Pisanello, F. Deep Learning-Enabled Gradient-Based Optimization of near-Field Enhancement in Nano-Plasmonic Structures. *Applied Physics Letters* **2025**, *126* (10), 101102. https://doi.org/10.1063/5.0252572

(39) Chen, M.; Lupoiu, R.; Mao, C.; Huang, D.-H.; Jiang, J.; Lalanne, P.; Fan, J. A. High Speed Simulation and Freeform Optimization of Nanophotonic Devices with Physics-Augmented Deep Learning. *ACS Photonics* **2022**, *9* (9), 3110–3123. https://doi.org/10.1021/acsphotonics.2c00876

(40) Alsallakh, B.; Kokhlikyan, N.; Miglani, V.; Yuan, J.; Reblitz-Richardson, O. Mind the Pad -- CNNs Can Develop Blind Spots. arXiv October 5, 2020. https://doi.org/10.48550/arXiv.2010.02178

(41) Islam, M. A.; Kowal, M.; Jia, S.; Derpanis, K. G.; Bruce, N. D. B. Position, Padding and Predictions: A Deeper Look at Position Information in CNNs. *Int J Comput Vis* **2024**, *132* (9), 3889–3910. https://doi.org/10.1007/s11263-024-02069-9

(42) Morimoto, M.; Fukami, K.; Zhang, K.; Nair, A. G.; Fukagata, K. Convolutional Neural Networks for Fluid Flow Analysis: Toward Effective Metamodeling and Low Dimensionalization. *Theor. Comput. Fluid Dyn.* **2021**, *35* (5), 633–658. https://doi.org/10.1007/s00162-021-00580-0

(43) Qu, J.; Cai, W.; Zhao, Y. Learning Time-Dependent PDEs with a Linear and Nonlinear Separate Convolutional Neural Network. *Journal of Computational Physics* **2022**, *453*, 110928. https://doi.org/10.1016/j.jcp.2021.110928

(44) Xiong, Z.; Zhao, P. Attaining Physics-Driven Convolutional Operators by Architecture Design. *Commun Phys* **2026**, *9* (1), 207. https://doi.org/10.1038/s42005-026-02613-8

(45) Liu, R.; Lehman, J.; Molino, P.; Petroski Such, F.; Frank, E.; Sergeev, A.; Yosinski, J. An Intriguing Failing of Convolutional Neural Networks and the CoordConv Solution. *Advances in Neural Information Processing Systems* **2018**, *31*.

(46) Ung, T. P. L.; Jazi, R.; Laverdant, J.; Fulcrand, R.; Colas des Francs, G.; Hermier, J.-P.; Quélin, X.; Buil, S. Scanning the Plasmonic Properties of a Nanohole Array with a Single Nanocrystal Near-Field Probe. *Nanophotonics* **2020**, *9* (4), 793–801. https://doi.org/10.1515/nanoph-2019-0409

(47) Kim, A. R.; Doiron, C. F.; Vega, F. J.; Yu, J.; Boehm, A. M.; Klesko, J. P.; Brener, I.; Sarma, R.; Cerjan, A.; Ohta, T. Imaging Photonic Resonances within an All-Dielectric Metasurface via Photoelectron Emission Microscopy. *Advanced Photonics Research* **2025**, *6* (6), 2400223. https://doi.org/10.1002/adpr.202400223

(48) Yim, S.; Jeon, S.; Kim, J. M.; Baek, K. M.; Lee, G. H.; Kim, H.; Shin, J.; Jung, Y. S. Transferrable Plasmonic Au Thin Film Containing Sub-20 Nm Nanohole Array Constructed via High-Resolution Polymer Self-Assembly and Nanotransfer Printing. *ACS Appl. Mater. Interfaces* **2018**, *10* (3), 2216–2223. https://doi.org/10.1021/acsami.7b16401

(49) Marangi, M.; Wang, Y.; Wu, M.; Tjiptoharsono, F.; Kuznetsov, A. I.; Adamo, G.; Soci, C. Enhancing Cooperativity of Molecular J-Aggregates by Resonantly Coupled Dielectric Metasurfaces. *Nanophotonics* **2024**, *13* (18), 3519–3526. https://doi.org/10.1515/nanoph-2024-0117

# Supplementary information

## S1. Generalization performance on independent test configurations

The generalization performance of the trained networks was evaluated on an independent test set comprising 200 geometrical configurations not used during training or model selection. For each electric-field component, observation plane, and padding strategy, the checkpoint yielding the lowest validation loss across 25 independently initialized training realizations was selected. All selected models were evaluated on the same test configurations to ensure a consistent comparison. Prediction accuracy was quantified using the mean absolute error (MAE), root mean square error (RMSE), and relative L1 error. The complete results for the air and gold observation planes are summarized in **Table S1** and **Table S2**, respectively. The results obtained for the $TiO_2$ metasurface are reported separately in **Table S3**.

Error bars represent 95% confidence intervals estimated using nonparametric bootstrapping, with 1,000 bootstrap resamples (Seaborn default). The confidence intervals were calculated from the 2.5th and 97.5th percentiles of the bootstrap distribution.

***Table S1: Test-set prediction errors (mean ± 95% CI) for the three electric-field components obtained with periodic, zero, and mirror padding for the air layer dataset.***

| Field | Model | MAE | RMSE | Relative L1 |
| --- | --- | --- | --- | --- |
| Ex | Periodic | 0.0046 (±0.0002) | 0.0058 (±0.0002) | 0.0049 (±0.0002) |
| | Zero | 0.0064 (±0.0005) | 0.0087 (±0.0009) | 0.0067 (±0.0005) |
| | Mirror | 0.0303 (±0.0014) | 0.0378 (±0.0018) | 0.0320 (±0.0014) |
| Ey | Periodic | 0.0098 (±0.0004) | 0.0126 (±0.0005) | 0.0647 (±0.0026) |
| | Zero | 0.0190 (±0.0011) | 0.0252 (±0.0016) | 0.1260 (±0.0065) |
| | Mirror | 0.0880 (±0.0038) | 0.1119 (±0.0048) | 0.5630 (±0.0132) |
| Ez | Periodic | 0.0254 (±0.0011) | 0.0317 (±0.0013) | 0.0411 (±0.0019) |
| | Zero | 0.0522 (±0.0024) | 0.0668 (±0.0029) | 0.0843 (±0.0038) |
| | Mirror | 0.2923 (±0.0147) | 0.3645 (±0.0176) | 0.4520 (±0.0143) |

***Table S2: Test-set prediction errors (mean ± 95% CI) for the three electric-field components obtained with periodic, zero, and mirror padding for the gold layer dataset.***

| Field | Model | MAE | RMSE | Relative L1 |
| --- | --- | --- | --- | --- |
| Ex | Periodic | 0.0324 (±0.0007) | 0.0734 (±0.0015) | 0.0325 (±0.0006) |
| | Zero | 0.0520 (±0.0017) | 0.1038 (±0.0034) | 0.0520 (±0.0014) |
| | Mirror | 0.1378 (±0.0027) | 0.2190 (±0.0045) | 0.1384 (±0.0024) |
| Ey | Periodic | 0.1801 (±0.0023) | 0.3035 (±0.0040) | 0.1154 (±0.0015) |
| | Zero | 0.2566 (±0.0071) | 0.3894 (±0.0106) | 0.1627 (±0.0029) |
| | Mirror | 0.5004 (±0.0080) | 0.7845 (±0.0133) | 0.3196 (±0.0035) |
| Ez | Periodic | 0.0261 (±0.0018) | 0.0360 (±0.0020) | 0.0906 (±0.0048) |
| | Zero | 0.0266 (±0.0009) | 0.0366 (±0.0013) | 0.0921 (±0.0022) |
| | Mirror | 0.0574 (±0.0009) | 0.0903 (±0.0012) | 0.2009 (±0.0024) |

***Table S3: Test-set prediction errors (mean ± 95% CI) for the three electric-field components obtained with mirror, zero, and periodic padding for the $TiO_2$ layer dataset.***

| Field | Model | MAE | RMSE | Relative L1 |
| --- | --- | --- | --- | --- |
| Ex | Mirror | 0.0460 (±0.0013) | 0.0938 (±0.0025) | 0.0467 (±0.0016) |
| | Zero | 0.0555 (±0.0020) | 0.1062 (±0.0031) | 0.0567 (±0.0026) |
| | Periodic | 0.1252 (±0.0047) | 0.1981 (±0.0067) | 0.1275 (±0.0056) |
| Ey | Mirror | 0.1331 (±0.0022) | 0.2356 (±0.0039) | 0.1324 (±0.0026) |
| | Zero | 0.2102 (±0.0040) | 0.3373 (±0.0061) | 0.2093 (±0.0047) |
| | Periodic | 0.3924 (±0.0100) | 0.5967 (±0.0153) | 0.3881 (±0.0085) |
| Ez | Mirror | 0.0982 (±0.0061) | 0.1276 (±0.0075) | 0.1041 (±0.0045) |
| | Zero | 0.1135 (±0.0059) | 0.1509 (±0.0072) | 0.1212 (±0.0044) |
| | Periodic | 0.5234 (±0.0389) | 0.6563 (±0.0453) | 0.5291 (±0.0209) |

# S2. Data efficiency of boundary-compatible padding in the air-plane dataset

## Experimental protocol

To further investigate the data efficiency of boundary-compatible padding, the training dataset was progressively reduced from 1,900 to 100 geometrical configurations, while maintaining a fixed validation set of 100 samples and an independent test set of 200 samples. To ensure a comparable optimization budget across different training-set sizes, the total number of training steps was fixed at 12,000, and the number of epochs was adjusted according to the number of batches per epoch, using a batch size of 64 (**Table S4**). For each training-set size and padding strategy, the training procedure was repeated ten times with independent random weight initializations. The checkpoint achieving the lowest validation loss in each realization was retained for evaluation on the independent test set.

***Table S4: Training-set sizes and corresponding numbers of epochs used in the data-efficiency experiment***

| Training set size | Number of epochs | Validation set size |
| --- | --- | --- |
| 1,900 | 400 | 100 |
| 1,500 | 500 | 100 |
| 1,000 | 750 | 100 |
| 750 | 1,000 | 100 |
| 500 | 1,500 | 100 |
| 250 | 3,000 | 100 |
| 100 | 6,000 | 100 |

$$N_{\text{epochs}} = \frac{N_{\text{steps}}}{\lceil N_{\text{train}}/B \rceil} \tag{15}$$

# Representative field reconstructions

To complement the statistical analysis presented in Figure 2**c** of the main text, **Figure S7-Figure S9** provide representative reconstructions of the electric-field component magnitudes in the air plane for different training-set sizes. The figures compare the reference electromagnetic distributions with predictions obtained using periodic and zero padding, together with their corresponding spatial residual maps, for the $|E_x|$, $|E_y|$, and $|E_z|$ components, respectively. Seven training-set sizes are illustrated, ranging from 100 to 1,900 samples. These comparisons visualize how the reconstructed spatial features and prediction residuals evolve with increasing training data, providing a qualitative counterpart to the test-set error distributions reported in the main text.

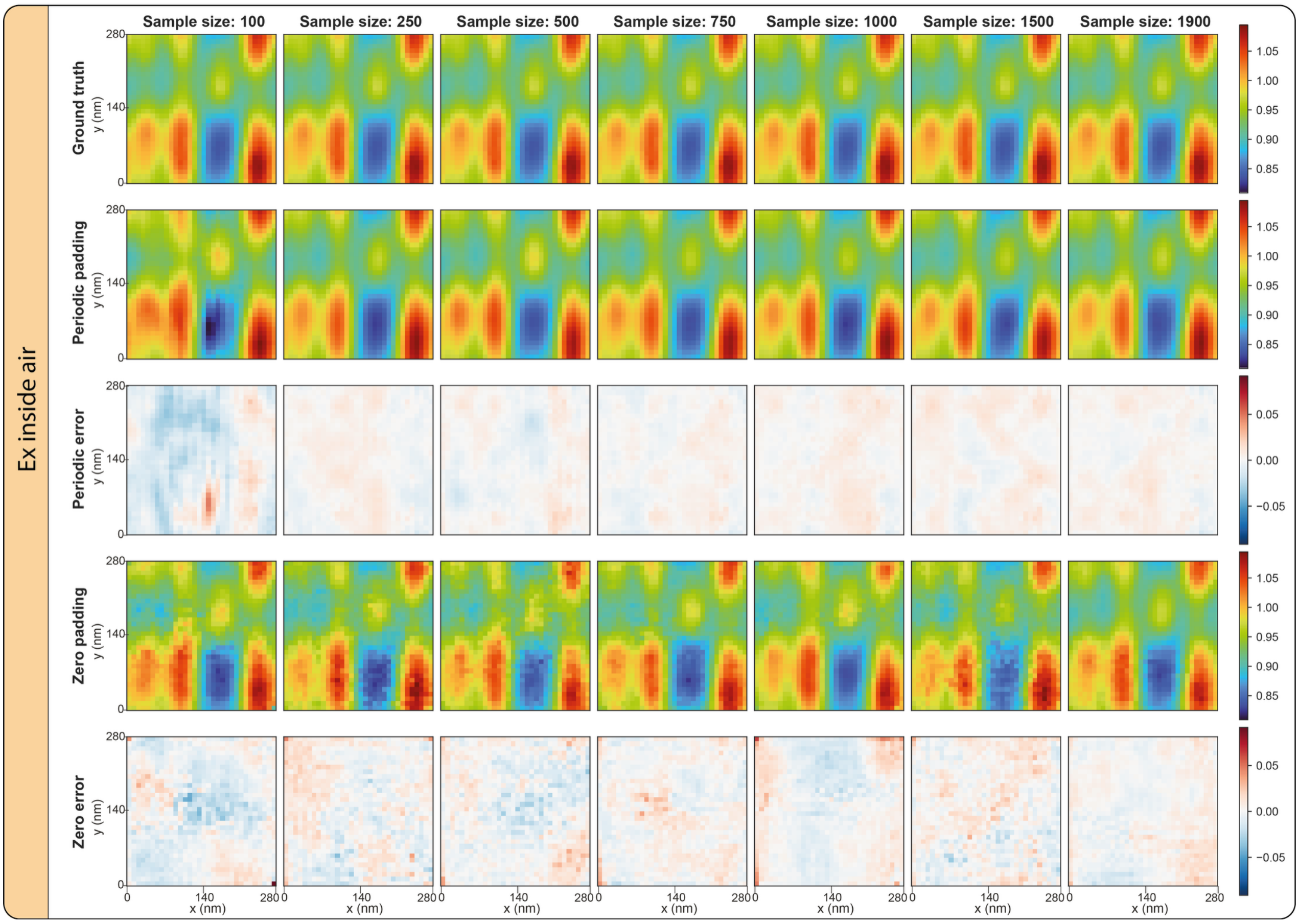

***Figure S7: Representative reconstructions of the $|E_x|$ field-component magnitude in the air plane for different training-set sizes.*** *Columns correspond to datasets containing 100, 250, 500, 750, 1,000, 1,500, and 1,900 training samples. Rows display the reference electromagnetic field, predictions obtained using periodic padding, the corresponding prediction residuals, predictions obtained using zero padding, and their residuals. The comparison illustrates the influence of training-set size on the spatial reconstruction accuracy of the two architectures.*

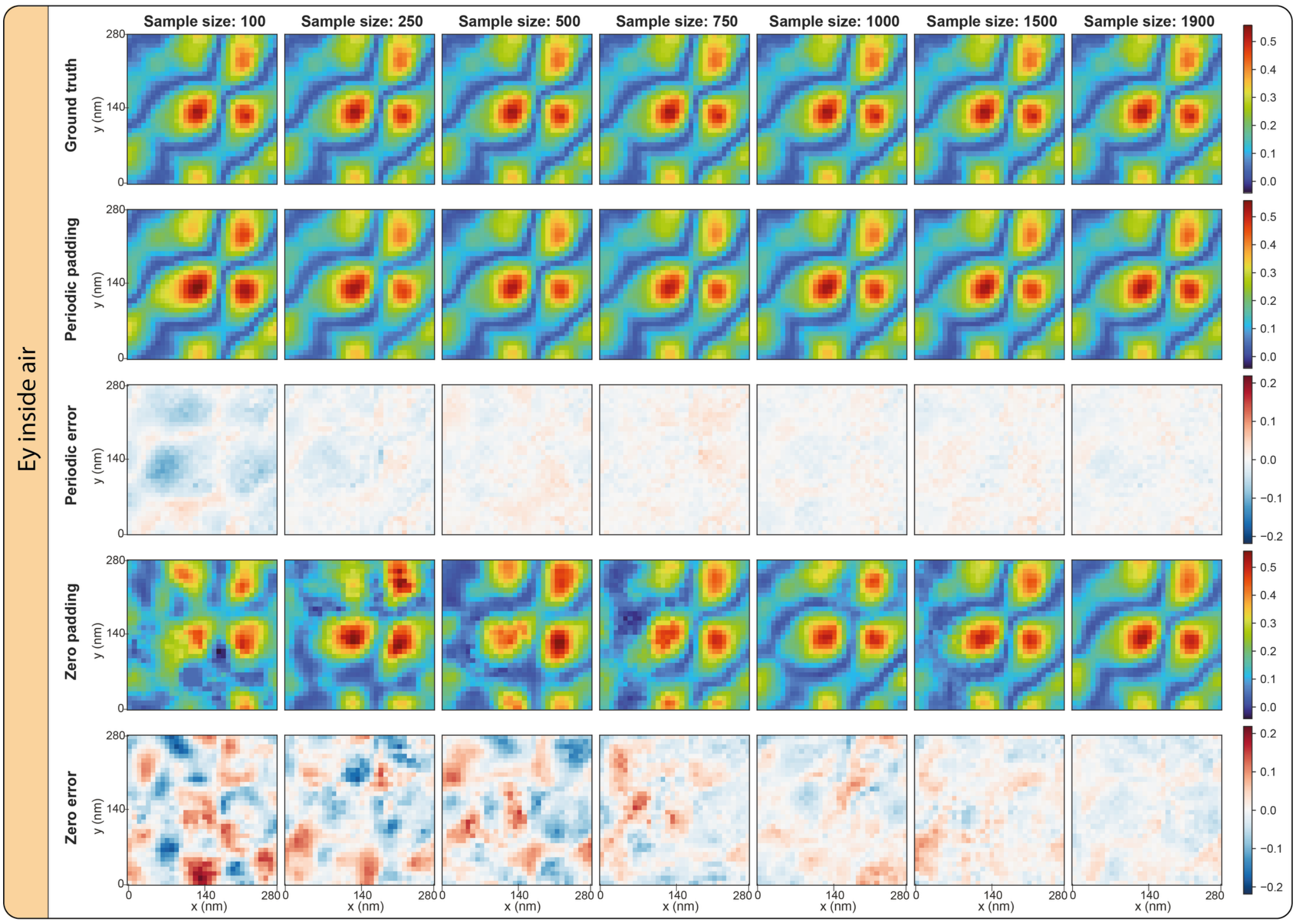

***Figure S8: Representative reconstructions of the $|E_y|$ field-component magnitude in the air plane for different training-set sizes.*** *Columns correspond to datasets containing 100, 250, 500, 750, 1,000, 1,500, and 1,900 training samples. Rows display the reference electromagnetic field, predictions obtained using periodic padding, the corresponding prediction residuals, predictions obtained using zero padding, and their residuals. The comparison illustrates the influence of training-set size on the spatial reconstruction accuracy of the two architectures.*

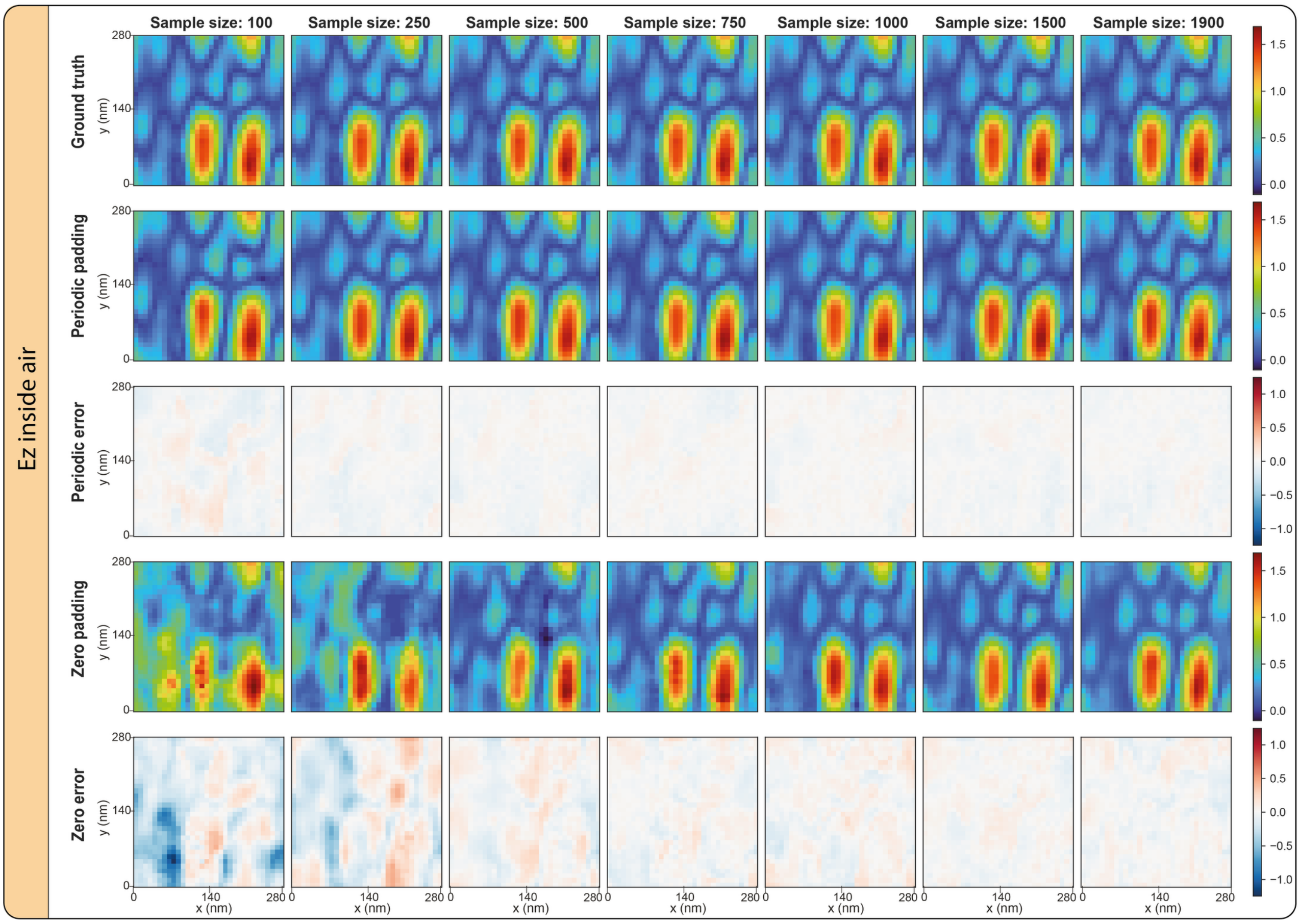

***Figure S9: Representative reconstructions of the $|E_z|$ field-component magnitude in the air plane for different training-set sizes**. Columns correspond to datasets containing 100, 250, 500, 750, 1,000, 1,500, and 1,900 training samples. Rows display the reference electromagnetic field, predictions obtained using periodic padding, the corresponding prediction residuals, predictions obtained using zero padding, and their residuals. The comparison illustrates the influence of training-set size on the spatial reconstruction accuracy of the two architectures.*

## Sample-level performance comparison

In addition to the distribution of prediction errors across different training-set sizes, the relative performance of the two architectures was examined at the level of individual test configurations. **Table S5** reports the percentage of test-set comparisons in which zero padding achieves a lower relative L1 error than periodic padding, separately for each electric-field component and training-set size. The comparison includes the independent training realizations and the common 200-sample test set. The percentages pooled across all training-set sizes provide a complementary quantitative summary of the scatter plots presented in **Figure 2d** of the main text, indicating how frequently the zero-padded baseline outperforms the boundary-compatible in addition to the median prediction errors.

***Table S5: Percentage of test-set comparisons in which zero padding outperforms periodic padding.***

| | Ex (%) | Ey (%) | Ez (%) |
|---|---|---|---|
| All sizes pooled | 15.53 | 0.71 | 0.26 |
| 100 | 25.55 | 0.8 | 0.20 |
| 250 | 13 | 0.1 | 0.05 |
| 500 | 11.9 | 0.25 | 0 |
| 750 | 14 | 0.35 | 0.15 |
| 1,000 | 13.7 | 0.4 | 0.45 |
| 1,500 | 12.3 | 1.7 | 0.7 |
| 1,900 | 18.25 | 1.35 | 0.3 |

# S3. Spatial error distributions and training reproducibility

## Consistency between validation and test-set errors

To assess the consistency of the spatial prediction errors between the validation and independent test datasets, **Figure S10** presents the mean absolute error (MAE) distributions averaged over the 100 validation samples for the three electric-field components in the air, gold, and $TiO_2$ observation planes. The spatial patterns are broadly consistent with those obtained on the independent test set (Figure 3 and **Figure S11** and **Figure S12**). In the air plane, zero padding produces spatially structured errors, including pronounced artifacts near the computational boundaries, whereas periodic padding substantially suppresses these features. Within the gold and $TiO_2$ layers, the prediction errors exhibit spatial patterns associated with the nanostructure geometries, with larger errors concentrated near material interfaces. Although boundary-compatible padding generally reduces their magnitude, these localized errors remain visible, reflecting the greater difficulty of reconstructing sharply varying electromagnetic fields. The similarity between validation and test-set error distributions provides additional evidence that the observed performance improvements are not restricted to the configurations used for model selection.

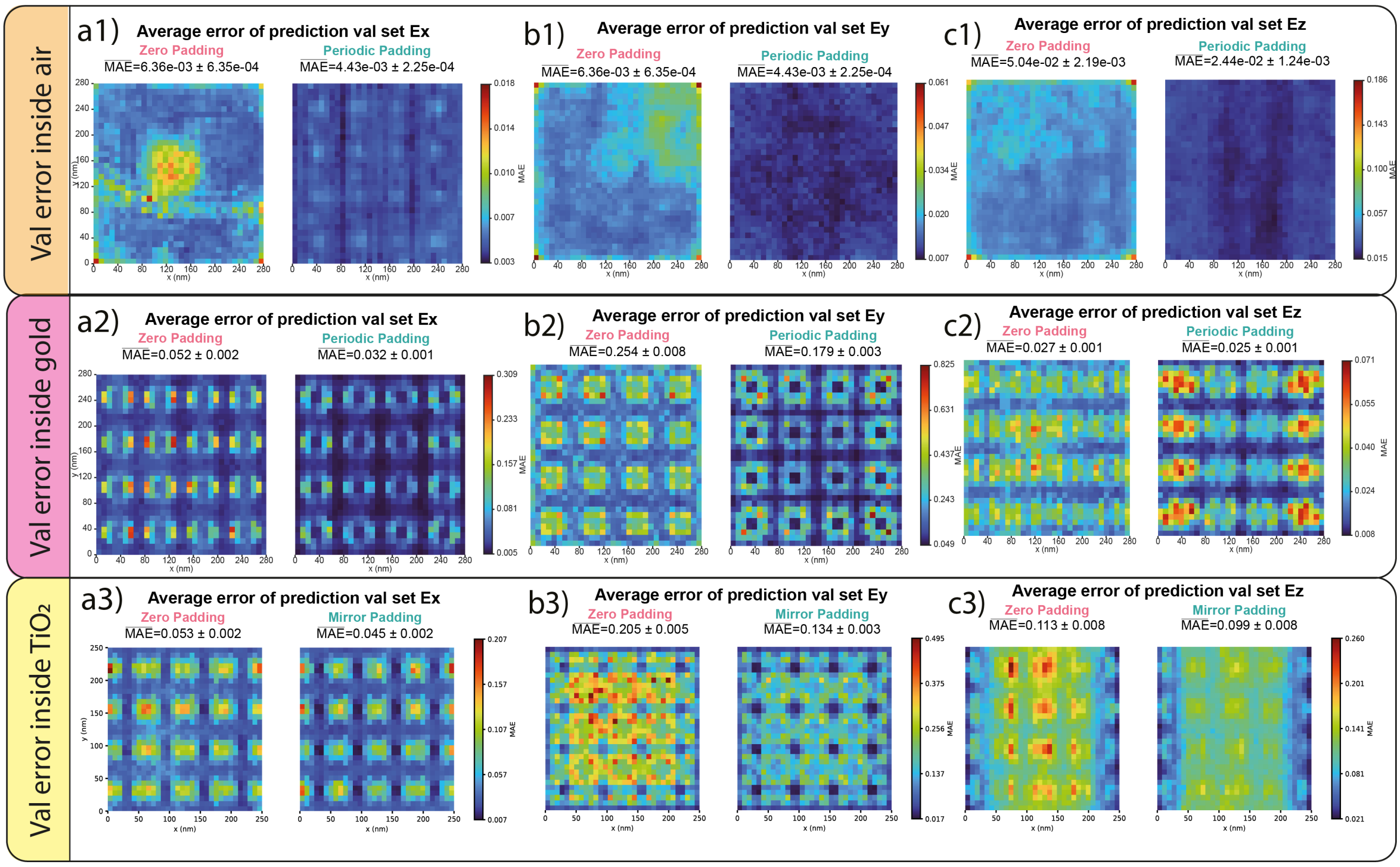

***Figure S10: Spatial distributions of the validation-set prediction error.*** *Mean absolute error (MAE) maps averaged over 100 validation samples for the $|E_x|$, $|E_y|$, and $|E_z|$ field components (columns), evaluated in the air, gold, and $TiO_2$ observation planes (rows). For each field component, the predictions obtained using conventional zero padding are compared with those obtained using the boundary-compatible padding strategy: periodic padding for the air and gold datasets and mirror padding for the $TiO_2$ dataset. The values above the maps indicate the mean MAE and corresponding 95% confidence intervals.*

## Spatial prediction errors for the Ex and Ez components

**Figure S11** and **Figure S12** extend the spatial error analysis presented in **Figure 3** of the main text to the $|E_x|$ and $|E_z|$ field components, respectively. For $|E_x|$, boundary-compatible padding reduces the average prediction error across all three observation planes, with particularly evident improvements in the spatial reconstruction within the gold layer. A similar trend is observed for $|E_z|$ in the air and $TiO_2$ planes. However, the improvement is considerably smaller for $|E_z|$ inside gold, where periodic and zero padding yield comparable average test-set errors (MAE of 0.0261 and 0.0266, respectively). The corresponding spatial maps reveal that localized reconstruction errors remain present for both padding strategies. These results indicate that the effectiveness of boundary-compatible padding depends on the field component and spatial region under consideration, with other sources of reconstruction error potentially limiting the achievable improvement.

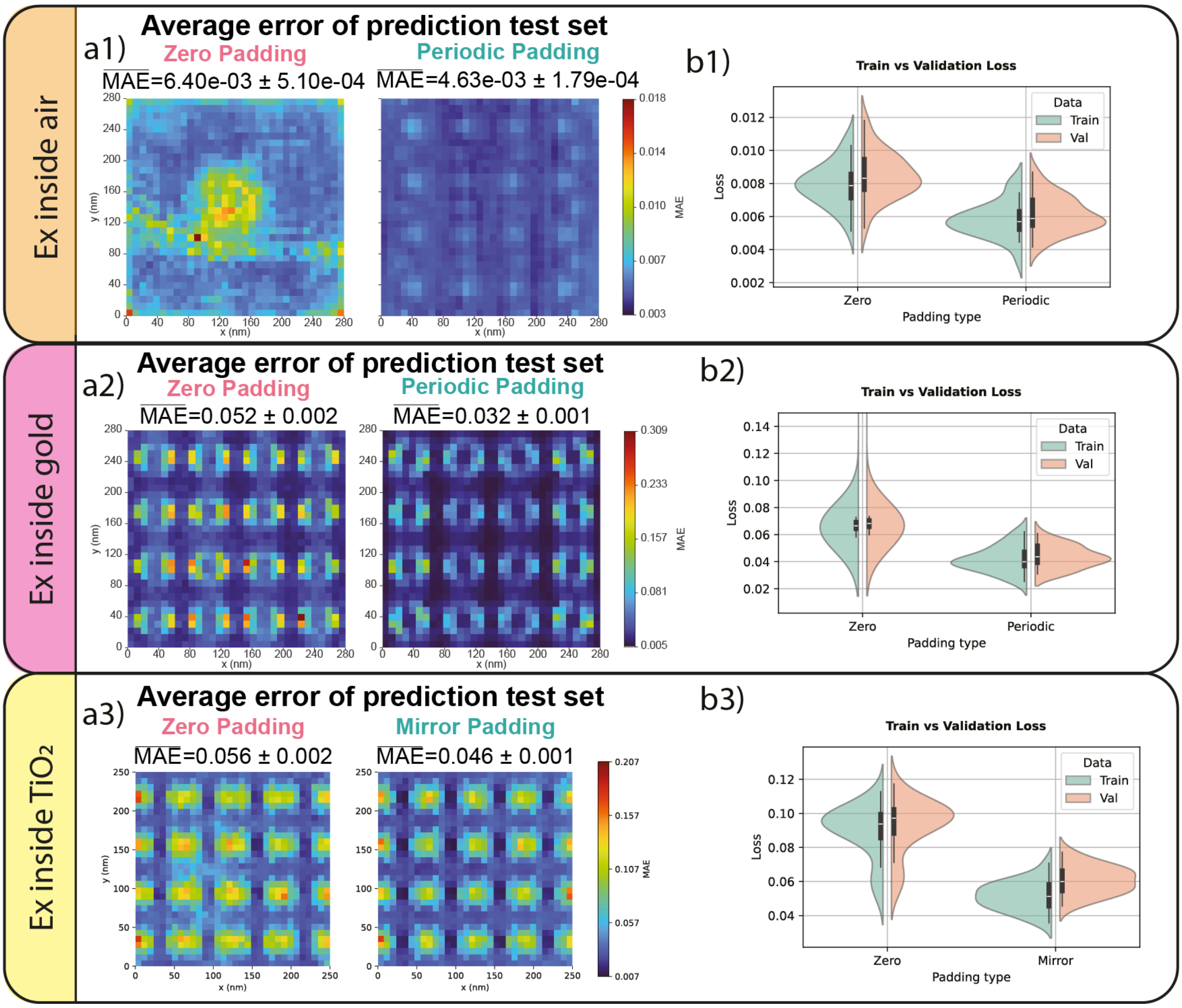

***Figure S11: Spatial prediction errors and training reproducibility for the |Ex| component**. (a) Spatial distributions of the mean absolute error (MAE) averaged over the independent 200-sample test set for the air, gold, and $TiO_2$ observation planes, comparing zero padding with the corresponding boundary-compatible padding strategy. The values indicate the mean MAE and 95% confidence intervals. (b) Violin plots showing the distributions of the training and validation losses across 25 independent training realizations for each observation plane and padding strategy.*

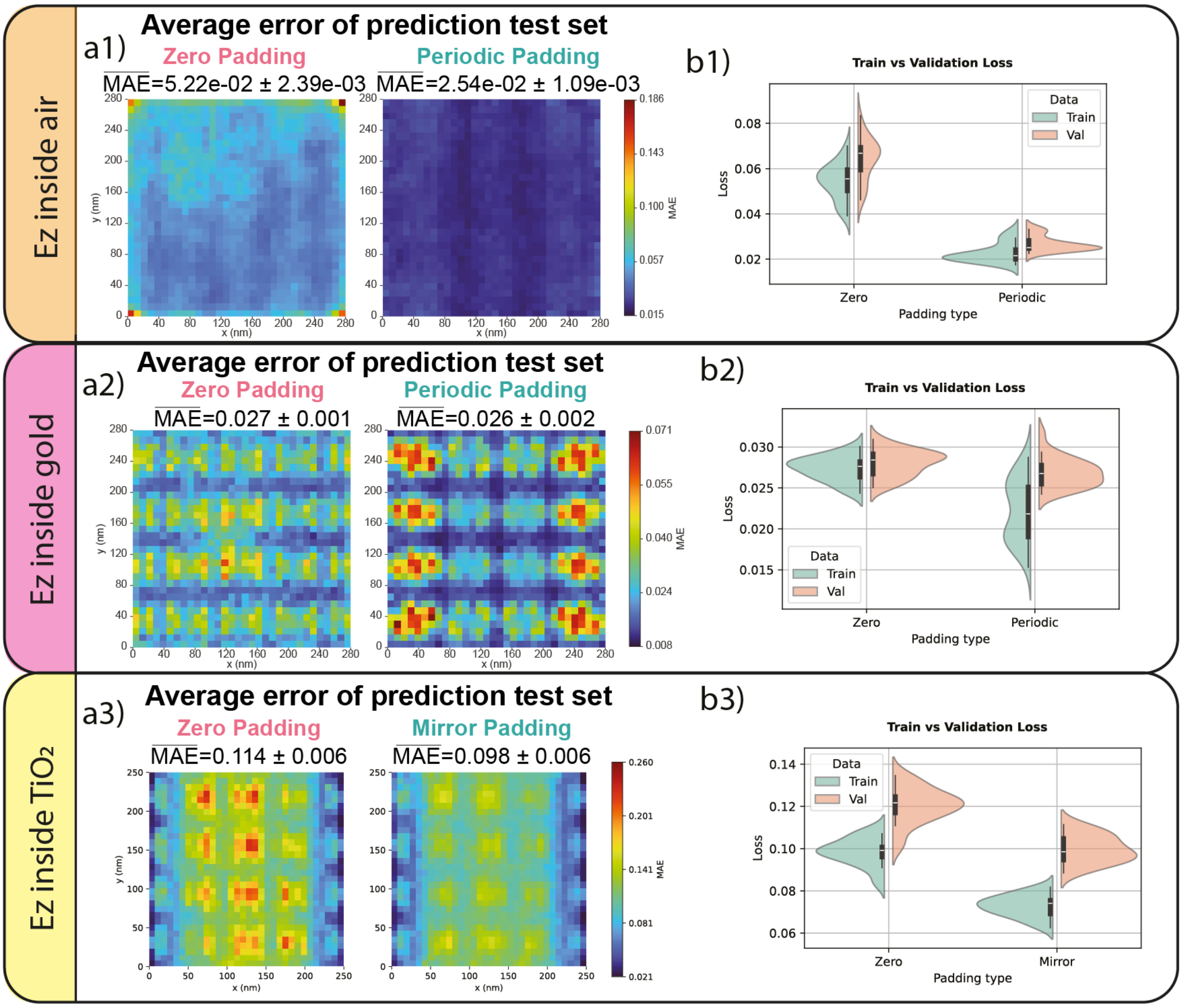

***Figure S12: Spatial prediction errors and training reproducibility for the |Ez| component.*** *(a) Spatial distributions of the mean absolute error (MAE) averaged over the independent 200-sample test set for the air, gold, and $TiO_2$ observation planes, comparing zero padding with the corresponding boundary-compatible padding strategy. The values indicate the mean MAE and 95% confidence intervals. (b) Violin plots showing the distributions of the training and validation losses across 25 independent training realizations for each observation plane and padding strategy.*

## Training reproducibility

The distributions of the training and validation losses across 25 independent training realizations are also reported in **Figure S11** and **Figure S12** for the $|E_x|$ and $|E_z|$ components, complementing the $|E_y|$ results presented in Figure 3**b** of the main text. Across the investigated observation planes, boundary-compatible padding generally shifts the validation-loss distributions toward lower values, indicating improved predictive performance under different random weight initializations. However, the dispersion of the attained losses is not uniformly reduced. This distinction is particularly relevant inside the gold layer, where the variability of the results depends on the predicted field component and the padding strategy. Overall, these distributions show that boundary-compatible padding improves the attained validation accuracy across independent training realizations, although its effect on run-to-run variability is component-dependent.

# S4. Optimization dynamics and minimum validation loss

## Consistency between validation and test-set errors

To complement the optimization analysis presented for the $|E_y|$ component in Figure 4 and Figure 5 of the main text, **Figure S13** and **Figure S14** report the corresponding training dynamics for the $|E_{\mathrm{x}}|$ and $|E_z|$ components, respectively. For each observation plane and padding strategy, the mean validation loss and its standard deviation were evaluated across 25 independent training realizations over 400 epochs. To quantify the rate at which the networks attain a prescribed accuracy, the minimum of the mean validation-loss trajectory obtained with zero padding was used as a reference threshold. The epochs-to-baseline metric was then defined as the first epoch at which the mean validation loss reached this threshold. This comparison provides a common performance criterion for evaluating the optimization trajectories of the two architectures.

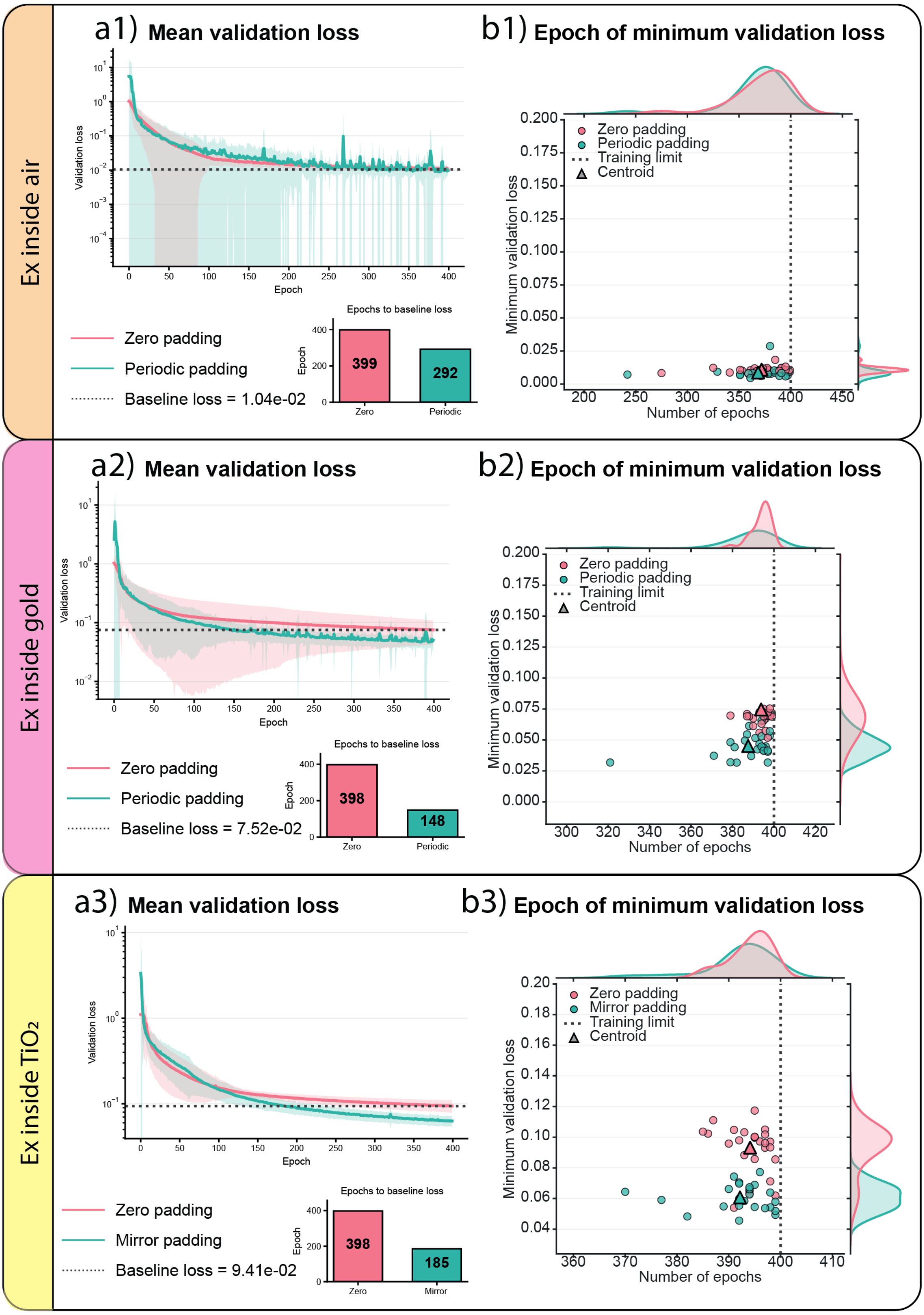

***Figure S13: Optimization dynamics and minimum validation loss for the $|E_x|$ component.*** *(a) Mean validation loss (solid lines) and standard deviation (shaded regions) across 25 independent training realizations over 400 epochs, comparing zero padding with periodic padding in the air and gold planes and mirror padding in the $TiO_2$ plane. Horizontal dotted lines indicate the minimum mean validation losses attained by zero padding, used as reference thresholds. Insets report the number of epochs required by each model to reach the corresponding threshold. (b) Minimum validation loss attained in each training realization as a function of the epoch at which it occurs. Marginal kernel density estimates illustrate the distributions of both quantities, triangular markers indicate their centroids, and vertical dotted lines mark the final training epoch.*

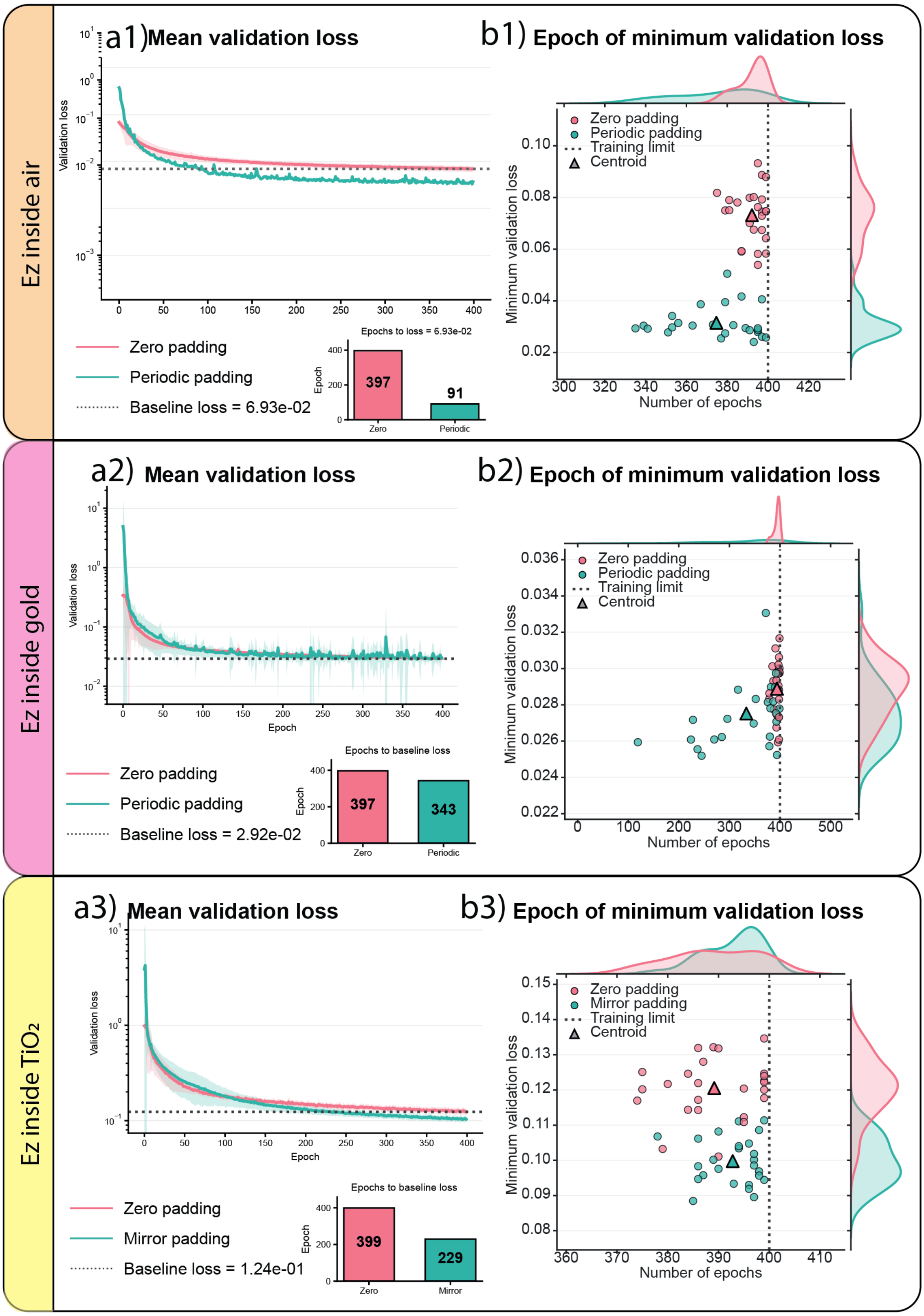

***Figure S14: Optimization dynamics and minimum validation loss for the $|E_z|$ component.*** *(a) Mean validation loss (solid lines) and standard deviation (shaded regions) across 25 independent training realizations over 400 epochs, comparing zero padding with periodic padding in the air and gold planes and mirror padding in the $TiO_2$ plane. Horizontal dotted lines indicate the minimum mean validation losses attained by zero padding, used as reference thresholds. Insets report the number of epochs required by each model to reach the corresponding threshold. (b) Minimum validation loss attained in each training realization as a function of the epoch at which it occurs. Marginal kernel density estimates illustrate the distributions of both quantities, triangular markers indicate their centroids, and vertical dotted lines mark the final training epoch.*

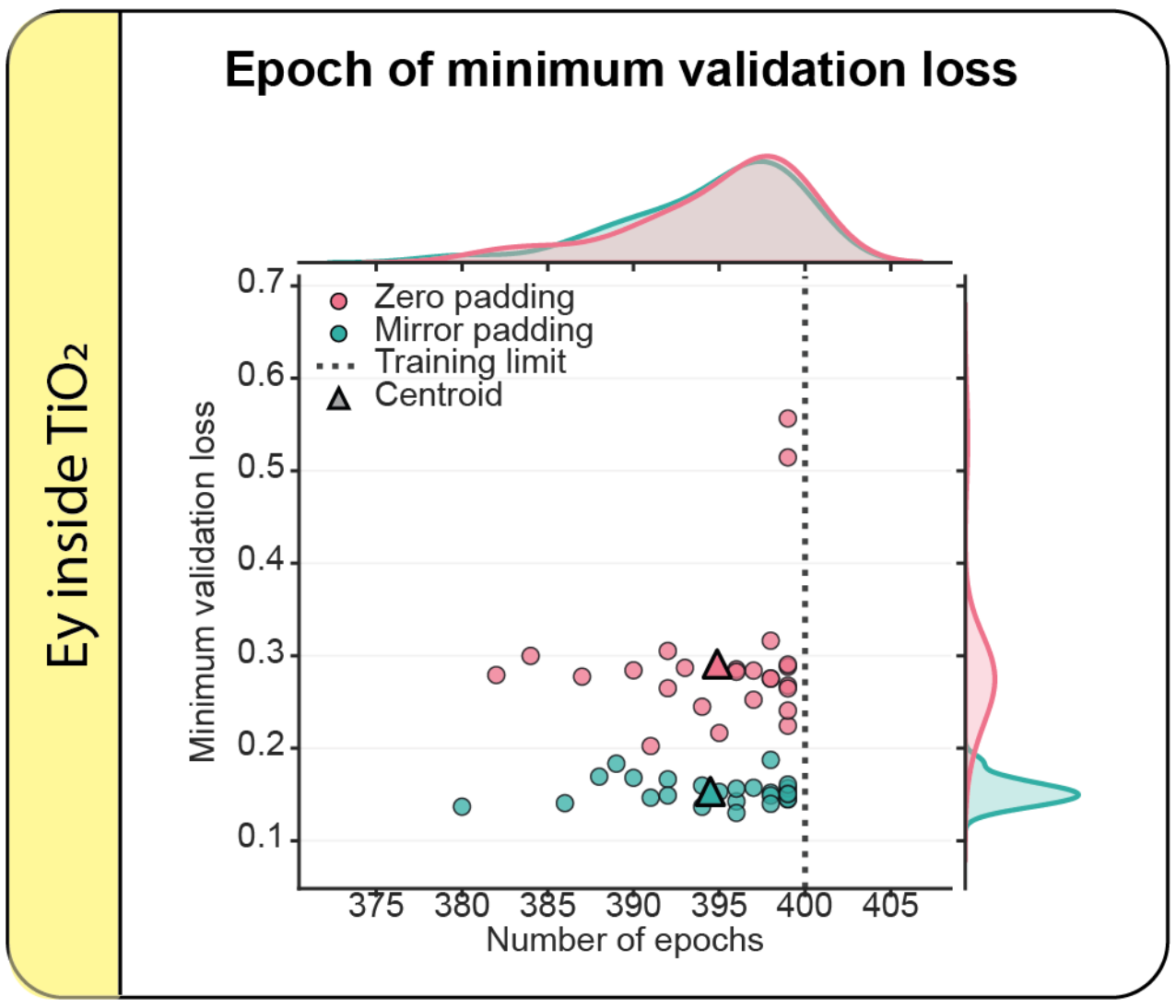

***Figure S15: Minimum validation loss and corresponding epoch for the $|E_y|$ component inside $TiO_2$.*** *Scatter plot showing the minimum validation loss achieved across 25 independent training realizations as a function of the corresponding epoch, comparing zero and mirror padding. Marginal kernel density estimates illustrate the distributions of both quantities, triangular markers indicate their centroids, and the vertical dotted line marks the final training epoch.*

## Optimization dynamics of Ex and Ez

As shown in **Figure S13a** and **Figure S14a**, boundary-compatible padding generally enables the networks to attain the zero-padding reference loss in fewer training epochs, although the magnitude of this improvement depends on the field component and observation plane. For $|E_{\mathrm{x}}|$, the reduction is most pronounced inside gold, where periodic padding reaches the reference loss after 148 epochs, compared with 398 epochs for zero padding. For $|E_z|$, the largest improvement occurs in air, where periodic padding reaches the same reference accuracy after 91 epochs, compared with 397 epochs for the conventional CNN. Conversely, the improvement is considerably smaller for $|E_z|$ inside gold, where the corresponding values are 343 and 397 epochs. These results extend the findings presented for $|E_y|$ in the main text, demonstrating that boundary-compatible padding can accelerate the attainment of a prescribed validation accuracy, with a component-dependent benefit.

## Minimum validation loss and its epoch

Beyond the average optimization trajectories, **Figure S13b-Figure S15b** examine the minimum validation loss attained in each independent training realization and the corresponding epoch. The descriptive statistics of these distributions are summarized in **Table S*6*** and **Table S***7*.

Boundary-compatible padding yields lower mean and median minimum validation losses across all investigated field components and observation planes, although the distributions of the epochs at which these minima occur exhibit a more heterogeneous behavior. For example, for $|E_{\mathrm{x}}|$ in air, the median epoch of minimum validation loss is 383 with periodic padding and 374 with zero padding, despite the lower loss achieved by the former. In contrast, for $|E_z|$ inside gold, periodic padding shifts the median epoch from 397 to 376, while also reducing the attained minimum validation loss. These observations indicate that improvements in the final predictive accuracy and changes in the timing of the minimum validation loss are distinct effects of the padding strategy.

**Table S6: Statistical parameters of the Epoch distribution**

| Ex | Inside air | | Inside gold | | Inside $TiO_2$ | |
|---|---|---|---|---|---|---|
| Padding | Zero | Periodic | Zero | Periodic | Zero | Mirror |
| Mean | 379.120 | 375.480 | 393.80 | 387.56 | 394.12 | 392.16 |
| Median | 374.000 | 383.000 | 395.00 | 393.00 | 395.00 | 394.00 |
| Std dev | 15.379 | 20.121 | 4.71 | 15.60 | 3.96 | 6.82 |
| Q1 | 368.000 | 357.000 | 393.00 | 386.00 | 392.00 | 392.00 |
| Q3 | 395.000 | 393.000 | 397.00 | 395.00 | 397.00 | 396.00 |
| IQR | 27.000 | 36.000 | 4.00 | 9.00 | 5.00 | 4.00 |
| Mode | 399.000 | 383.000 | 394.00 | 394.00 | 395.00 | 392.00 |
| Skewness | -0.031 | -0.556 | -1.44 | -3.29 | -0.88 | -1.86 |
| Kurtosis | -1.402 | -1.082 | 2.00 | 11.51 | -0.10 | 3.30 |

| Ey | Inside air | | Inside gold | | Inside $TiO_2$ | |
|---|---|---|---|---|---|---|
| Padding | Zero | Periodic | Zero | Periodic | Zero | Mirror |
| Mean | 392.240 | 373.560 | 396.44 | 362.56 | 394.88 | 394.48 |
| Median | 393.000 | 374.000 | 398.00 | 384.00 | 397.00 | 396.00 |
| Std dev | 6.085 | 18.242 | 2.99 | 52.41 | 4.93 | 4.93 |
| Q1 | 389.000 | 365.000 | 395.00 | 363.00 | 392.00 | 392.00 |
| Q3 | 397.000 | 388.000 | 399.00 | 395.00 | 399.00 | 398.00 |
| IQR | 8.000 | 23.000 | 4.00 | 32.00 | 7.00 | 6.00 |
| Mode | 399.000 | 365.000 | 399.00 | 383.00 | 399.00 | 399.00 |
| Skewness | -0.808 | -0.473 | -1.08 | -1.63 | -1.23 | -1.24 |
| Kurtosis | -0.264 | -0.540 | 0.16 | 1.33 | 0.61 | 1.07 |

| Ez | Inside air | | Inside gold | | Inside $TiO_2$ | |
|---|---|---|---|---|---|---|
| Padding | Zero | Periodic | Zero | Periodic | Zero | Mirror |
| Mean | 391.080 | 372.520 | 394.04 | 333.44 | 389.16 | 392.80 |
| Median | 393.000 | 378.000 | 397.00 | 376.00 | 389.00 | 394.00 |
| Std dev | 7.692 | 29.641 | 5.98 | 75.16 | 8.41 | 5.58 |
| Q1 | 388.000 | 369.000 | 393.00 | 285.00 | 384.00 | 389.00 |
| Q3 | 398.000 | 391.000 | 398.00 | 390.00 | 399.00 | 397.00 |
| IQR | 10.000 | 22.000 | 5.00 | 105.00 | 15.00 | 8.00 |
| Mode | 399.000 | 372.000 | 398.00 | 392.00 | 399.00 | 397.00 |
| Skewness | -0.896 | -2.439 | -1.43 | -1.21 | -0.29 | -0.90 |
| Kurtosis | -0.158 | 6.762 | 0.97 | 0.65 | -1.07 | -0.02 |

**Table S7: Statistical parameters of the Minimum Loss distribution**

| Ex | Inside air | | Inside gold | | Inside TiO2 | |
|---|---|---|---|---|---|---|
| Padding | Zero | Periodic | Zero | Periodic | Zero | Mirror |
| Mean | 9.014E-03 | 6.394E-03 | 7.467E-02 | 4.508E-02 | 9.318E-02 | 6.076E-02 |
| Median | 8.318E-03 | 5.954E-03 | 6.938E-02 | 4.416E-02 | 9.720E-02 | 5.989E-02 |
| Std dev | 1.440E-03 | 1.017E-03 | 3.487E-02 | 9.176E-03 | 1.552E-02 | 8.298E-03 |
| Q1 | 8.029E-03 | 5.882E-03 | 6.728E-02 | 4.048E-02 | 8.829E-02 | 5.449E-02 |
| Q3 | 1.005E-02 | 7.026E-03 | 7.215E-02 | 5.160E-02 | 1.023E-01 | 6.622E-02 |
| IQR | 2.022E-03 | 1.144E-03 | 4.868E-03 | 1.111E-02 | 1.401E-02 | 1.173E-02 |
| Mode | 6.238E-03 | 3.812E-03 | 5.183E-02 | 3.172E-02 | 5.400E-02 | 4.558E-02 |
| Skewness | 3.710E-01 | -2.645E-01 | 4.476E+00 | 3.468E-01 | -1.153E+00 | 7.248E-02 |
| Kurtosis | -2.701E-03 | 1.700E-01 | 1.879E+01 | -4.322E-01 | 6.464E-01 | -8.028E-01 |

| Ey | Inside air | | Inside gold | | Inside $TiO_2$ | |
|---|---|---|---|---|---|---|
| Padding | Zero | Periodic | Zero | Periodic | Zero | Mirror |
| Mean | 3.068E-02 | 1.165E-02 | 3.515E-01 | 2.087E-01 | 2.912E-01 | 1.533E-01 |
| Median | 2.967E-02 | 1.077E-02 | 3.340E-01 | 2.036E-01 | 2.791E-01 | 1.514E-01 |
| Std dev | 5.283E-03 | 1.584E-03 | 1.117E-01 | 2.396E-02 | 7.861E-02 | 1.389E-02 |
| Q1 | 2.943E-02 | 1.068E-02 | 3.246E-01 | 1.897E-01 | 2.647E-01 | 1.446E-01 |
| Q3 | 3.324E-02 | 1.227E-02 | 3.413E-01 | 2.190E-01 | 2.881E-01 | 1.596E-01 |
| IQR | 3.813E-03 | 1.587E-03 | 1.670E-02 | 2.933E-02 | 2.347E-02 | 1.494E-02 |
| Mode | 1.862E-02 | 9.251E-03 | 2.541E-01 | 1.787E-01 | 2.023E-01 | 1.300E-01 |
| Skewness | 2.831E-01 | 2.828E-01 | 4.464E+00 | 7.237E-01 | 2.457E+00 | 7.604E-01 |
| Kurtosis | 2.179E+00 | -7.940E-01 | 1.876E+01 | -5.710E-01 | 5.605E+00 | 3.078E-01 |

| Ez | Inside air | | Inside gold | | Inside TiO2 | |
|---|---|---|---|---|---|---|
| Padding | Zero | Periodic | Zero | Periodic | Zero | Mirror |
| Mean | 6.824E-02 | 2.950E-02 | 2.888E-02 | 2.752E-02 | 1.206E-01 | 9.978E-02 |
| Median | 6.679E-02 | 2.653E-02 | 2.905E-02 | 2.723E-02 | 1.217E-01 | 9.854E-02 |
| Std dev | 1.014E-02 | 4.447E-03 | 1.498E-03 | 1.795E-03 | 8.343E-03 | 6.608E-03 |
| Q1 | 6.250E-02 | 2.709E-02 | 2.774E-02 | 2.609E-02 | 1.170E-01 | 9.468E-02 |
| Q3 | 7.348E-02 | 2.979E-02 | 2.982E-02 | 2.832E-02 | 1.246E-01 | 1.048E-01 |
| IQR | 1.098E-02 | 2.703E-03 | 2.075E-03 | 2.235E-03 | 7.645E-03 | 1.009E-02 |
| Mode | 5.034E-02 | 2.384E-02 | 2.594E-02 | 2.519E-02 | 1.011E-01 | 8.846E-02 |
| Skewness | -7.792E-02 | 1.306E+00 | -2.904E-01 | 1.117E+00 | -4.916E-01 | 1.584E-01 |
| Kurtosis | -4.595E-01 | 5.813E-01 | -5.941E-01 | 1.666E+00 | 8.885E-02 | -1.002E+00 |

## Statistical comparison and reproducibility

The statistical differences between the two padding strategies were further evaluated using two-sided Mann–Whitney U tests, as summarized in **Figure S16-Figure S18** for the $|E_{\mathrm{x}}|$, $|E_y|$, and $|E_z|$ components, respectively. The distributions of the minimum validation losses exhibit statistically significant differences for all investigated field components and observation planes, consistently favoring boundary-compatible padding. In contrast, differences in the epoch of minimum validation loss are less systematic and are not statistically significant for several configurations. Moreover, the dispersion of the attained minimum losses, quantified through the interquartile range and standard deviation (

**Table S7**), is not uniformly reduced by boundary-compatible padding. Overall, these results demonstrate that matching the padding topology improves the attained validation accuracy across independent training realizations, whereas its effect on the timing and variability of the minima depends on the electromagnetic-field component and observation region.

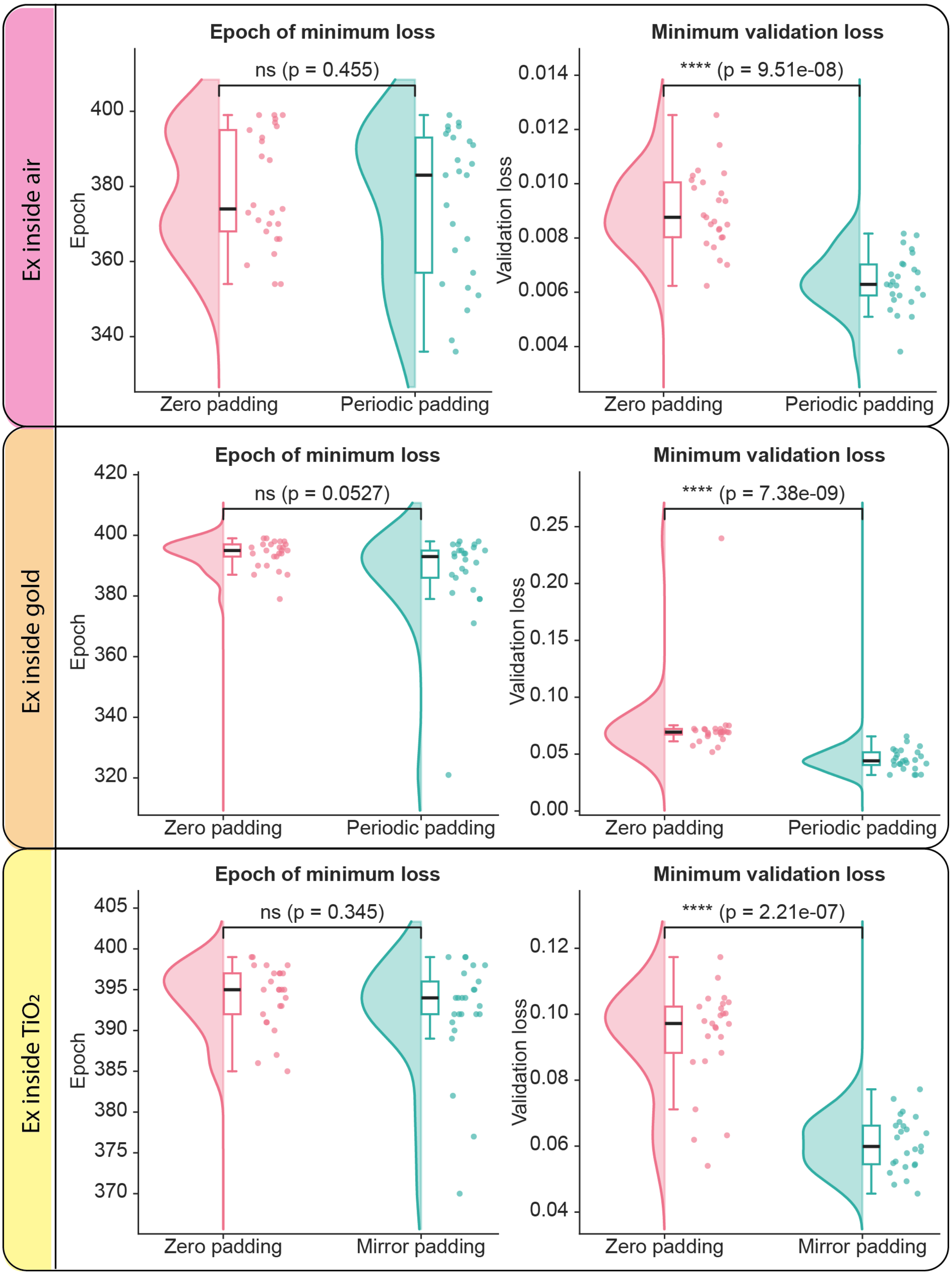

***Figure S16: Statistical comparison of minimum validation loss and corresponding epoch for the $|E_x|$ component.*** *Distributions of the epoch at which the minimum validation loss is attained (left) and the corresponding minimum validation loss (right) across 25 independent training realizations for the air (top), gold (middle), and $TiO_2$ (bottom) observation planes. Zero padding is compared with periodic padding for the air and gold datasets and mirror padding for the $TiO_2$ dataset. Violin plots represent kernel density estimates, overlaid with boxplots indicating the median and interquartile range (IQR) and individual data points. Statistical significance was assessed separately for the epoch and minimum-loss distributions using a two-sided Mann–Whitney U test ($n = 25$ per padding strategy)[1]. Significance levels are indicated as* **** ($p < 0.0001$), *** ($p < 0.001$), ** ($p < 0.01$), * ($p < 0.05$), *and ns* ($p \geq 0.05$).

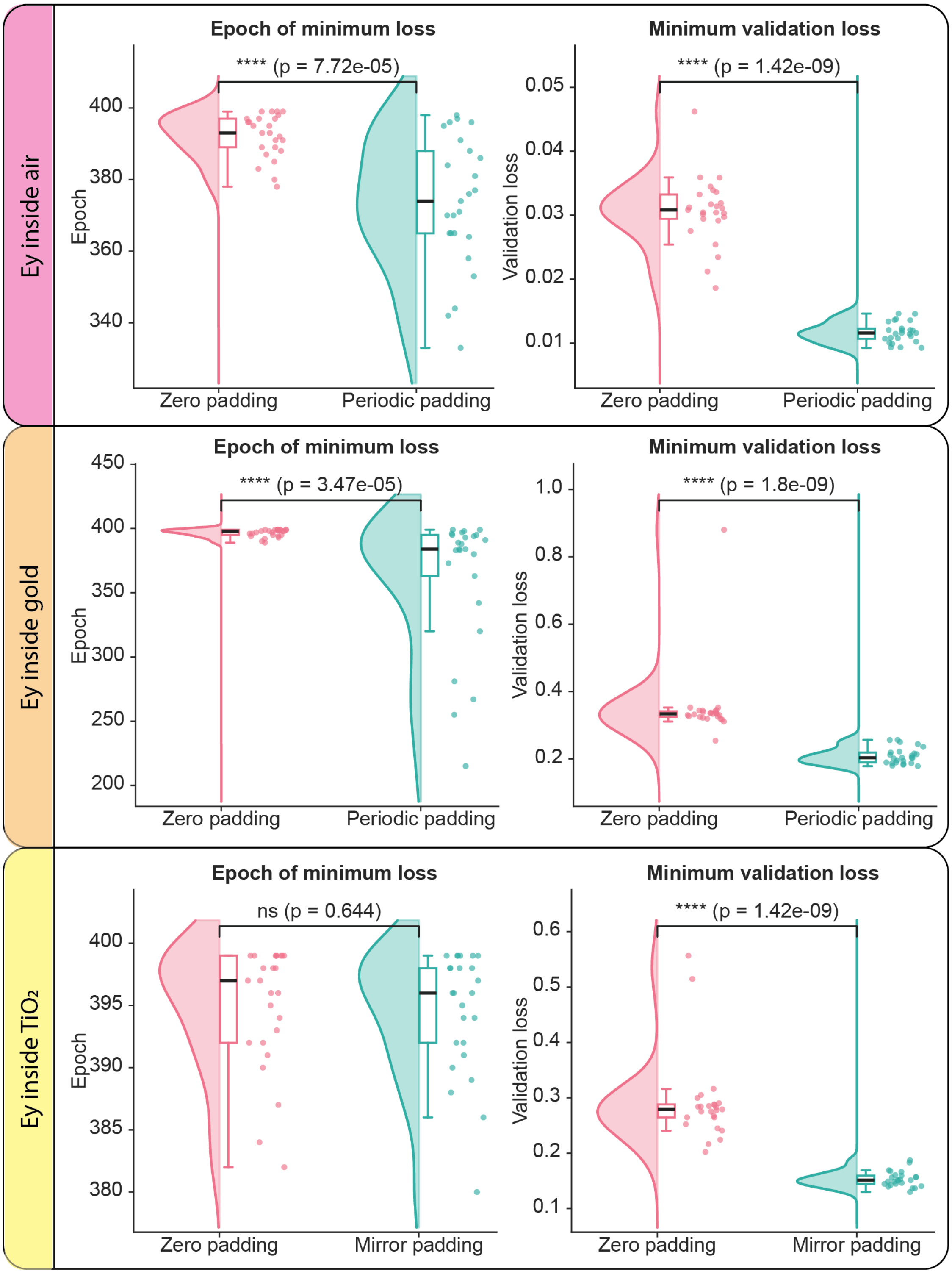

***Figure S17: Statistical comparison of minimum validation loss and corresponding epoch for the $|E_y|$ component.*** *Distributions of the epoch at which the minimum validation loss is attained (left) and the corresponding minimum validation loss (right) across 25 independent training realizations for the air (top), gold (middle), and $TiO_2$ (bottom) observation planes. Zero padding is compared with periodic padding for the air and gold datasets and mirror padding for the $TiO_2$ dataset. Violin plots represent kernel density estimates, overlaid with boxplots indicating the median and interquartile range (IQR) and individual data points. Statistical significance was assessed separately for the epoch and minimum-loss distributions using a two-sided Mann–Whitney U test ($n = 25$ per padding strategy)[1]. Significance levels are indicated as **** ($p < 0.0001$), *** ($p < 0.001$), ** ($p < 0.01$), * ($p < 0.05$), and ns ($p \geq 0.05$).*

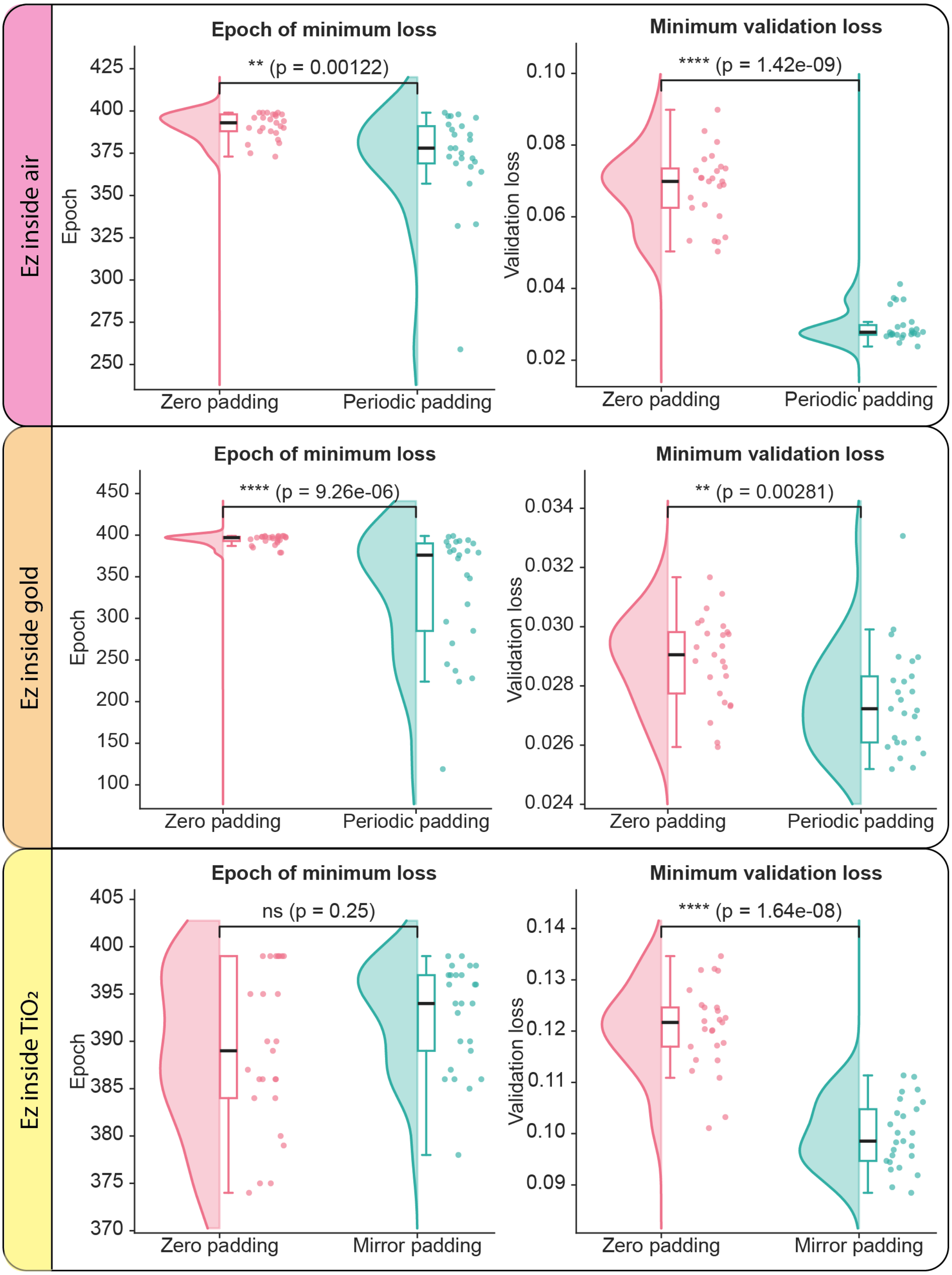

***Figure S18: Statistical comparison of minimum validation loss and corresponding epoch for the $|E_z|$ component.*** *Distributions of the epoch at which the minimum validation loss is attained (left) and the corresponding minimum validation loss (right) across 25 independent training realizations for the air (top), gold (middle), and $TiO_2$ (bottom) observation planes. Zero padding is compared with periodic padding for the air and gold datasets and mirror padding for the $TiO_2$ dataset. Violin plots represent kernel density estimates, overlaid with boxplots indicating the median and interquartile range (IQR) and individual data points. Statistical significance was assessed separately for the epoch and minimum-loss distributions using a two-sided Mann–Whitney U test ($n = 25$ per padding strategy) [1]. Significance levels are indicated as **** ($p < 0.0001$), *** ($p < 0.001$), ** ($p < 0.01$), * ($p < 0.05$), and ns ($p \geq 0.05$).*

# S5. Analysis of intermediate representations and coordinate-based positional encoding

## S5.1. Boundary selectivity of intermediate convolutional representations

To further investigate the influence of convolutional padding on the internal representations learned by the CNN, we analyzed the activation maps generated by zero-padded and periodic-padded networks. The analysis was performed for the $|E_x|$ component in the air-plane dataset, using, for each padding strategy, the model achieving the lowest validation loss among the 25 independent training realizations. The corresponding activation maps were extracted from the ReLU layers of the trained networks, allowing the evolution of spatial representations to be examined at successive stages of the architecture.

**Figure S20** and **Figure S21** show the complete sets of activation maps for one representative sample (sample 30) from the independent test set, for periodic and zero padding, respectively. Both networks exhibit heterogeneous activation patterns in the initial convolutional layers. However, their representations become progressively different as the spatial resolution increases. In the periodic-padding network, the deeper activation maps exhibit spatially extended patterns, frequently spanning the computational domain. In contrast, several filters in the zero-padded network develop pronounced responses near the feature-map boundaries, while others become weakly activated over large portions of the domain. These qualitative differences suggest that the padding operator influences the spatial organization of the learned representations.

***Table S8: Percentage of spatially constant activation maps across intermediate CNN layers.*** *Fraction of sample–filter activation maps for which Pearson's correlation with the binary boundary mask is undefined, reported as a percentage for periodic- and zero-padded CNNs. Results are calculated over 200 independent test samples for the* $|E_x|$ *field component in the air-plane dataset. Undefined correlations arise from spatially constant activation maps and do not necessarily indicate permanently inactive filters.*

| Layer | Size | Zero | Periodic |
| --- | --- | --- | --- |
| 0 | 4×4×64 | 0.00 | 1.87 |
| 1 | 4×4×64 | 0.31 | 12.75 |
| 2 | 8×8×32 | 0.00 | 23.00 |
| 3 | 8×8×32 | 0.00 | 29.81 |
| 4 | 16×16×16 | 0.00 | 30.19 |
| 5 | 16×16×16 | 0.00 | 48.94 |
| 6 | 32×32×8 | 0.00 | 46.19 |
| 7 | 32×32×8 | 23.56 | 20.44 |

To quantitatively assess the spatial organization of the learned representations, we calculated Pearson's correlation coefficient between the intermediate activation maps and a binary boundary mask over the 200 independent test samples. For each activation map of dimensions $H \times W$, the mask was defined by assigning a value of one to pixels within a rectangular frame along the four edges and zero elsewhere. The frame thickness was set to 12.5% of the smaller spatial dimension, rounded to the nearest integer, with a minimum width of one pixel. Pearson's correlation was computed separately for each filter and test sample using the flattened activation maps and their corresponding boundary masks. Positive correlation values indicate preferential activation near the computational boundaries, whereas negative values indicate preferential activation in the interior.

To obtain a representative correlation for each layer, individual coefficients were transformed using Fisher's z-transformation, averaged across filters within each sample, and subsequently averaged across the 200 test samples. The resulting values were transformed back into Pearson correlation coefficients. Approximate 95% confidence intervals were calculated from the standard error of the sample-level Fisher-transformed correlations. Spatially constant activation maps, for which Pearson's coefficient is undefined, were excluded from the analysis. The proportion of excluded sample–filter maps was evaluated for each layer and padding strategy and is reported in **Table S8**. For periodic padding, this proportion increases from 1.87% in the first activation layer to 48.94% in the second $16 \times 16 \times 16$ layer, before decreasing to 20.44% in the final layer. In contrast, zero padding produces almost exclusively nonconstant activations throughout the intermediate layers, with 23.56% of the maps excluded in the final layer. These percentages refer to individual sample–filter maps and do not necessarily indicate permanently inactive filters.

The resulting correlations, presented in **Figure S19**, reveal distinct behaviors for the two padding strategies. The periodic-padding network maintains mean correlations close to zero across all eight ReLU layers, whereas the zero-padded network exhibits pronounced positive correlations at several intermediate and deeper layers, reaching a maximum of approximately 0.27 in the second $16 \times 16 \times 16$ activation layer. The correlation subsequently decreases toward zero in the final layer, indicating that boundary selectivity does not increase monotonically with network depth. These findings are consistent with the qualitative differences observed in the complete activation maps (**Figure S20** and **Figure S21**), suggesting that zero padding promotes the development of representations preferentially associated with the computational boundaries. However, because spatially constant maps are excluded and positive and negative correlations may compensate during averaging, near-zero mean correlations should not be interpreted as evidence of uniformly distributed activations or exact translation equivariance. Rather, the analysis indicates that the nonconstant representations learned with zero padding exhibit a stronger average association with the computational boundaries, supporting the interpretation that the padding operator influences the spatial organization of learned features without establishing a direct causal relationship with prediction accuracy.

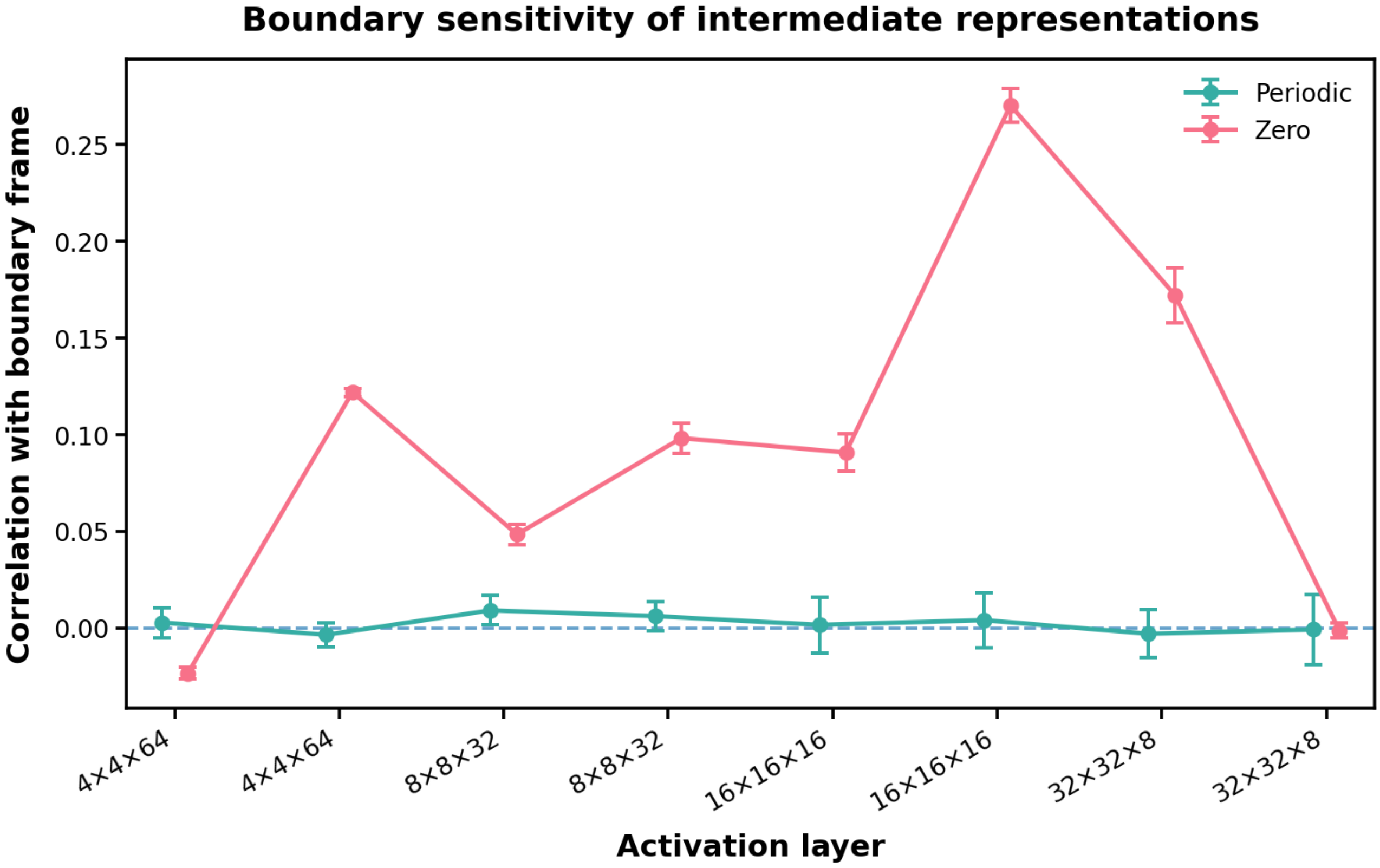

***Figure S19: Boundary selectivity of intermediate CNN representations.*** *Pearson correlation between the absolute activation maps and a binary boundary mask for periodic- and zero-padded CNNs trained to predict the* $|E_x|$ *field-component magnitude in air. For each feature-map resolution, the binary mask identifies a rectangular boundary frame with a thickness equal to 12.5% of the smaller spatial dimension, rounded to the nearest integer and with a minimum of one pixel. Correlations were computed separately for each filter and test sample, transformed using Fisher's z-transformation, and averaged across filters within each sample and subsequently across the independent test samples. Markers indicate the inverse-transformed mean correlations, and error bars represent approximate 95% confidence intervals computed in Fisher-z space. The analysis uses the models with the lowest validation loss and the independent test set of 200 geometrical configurations. Positive values indicate preferential activation near the computational boundary.*

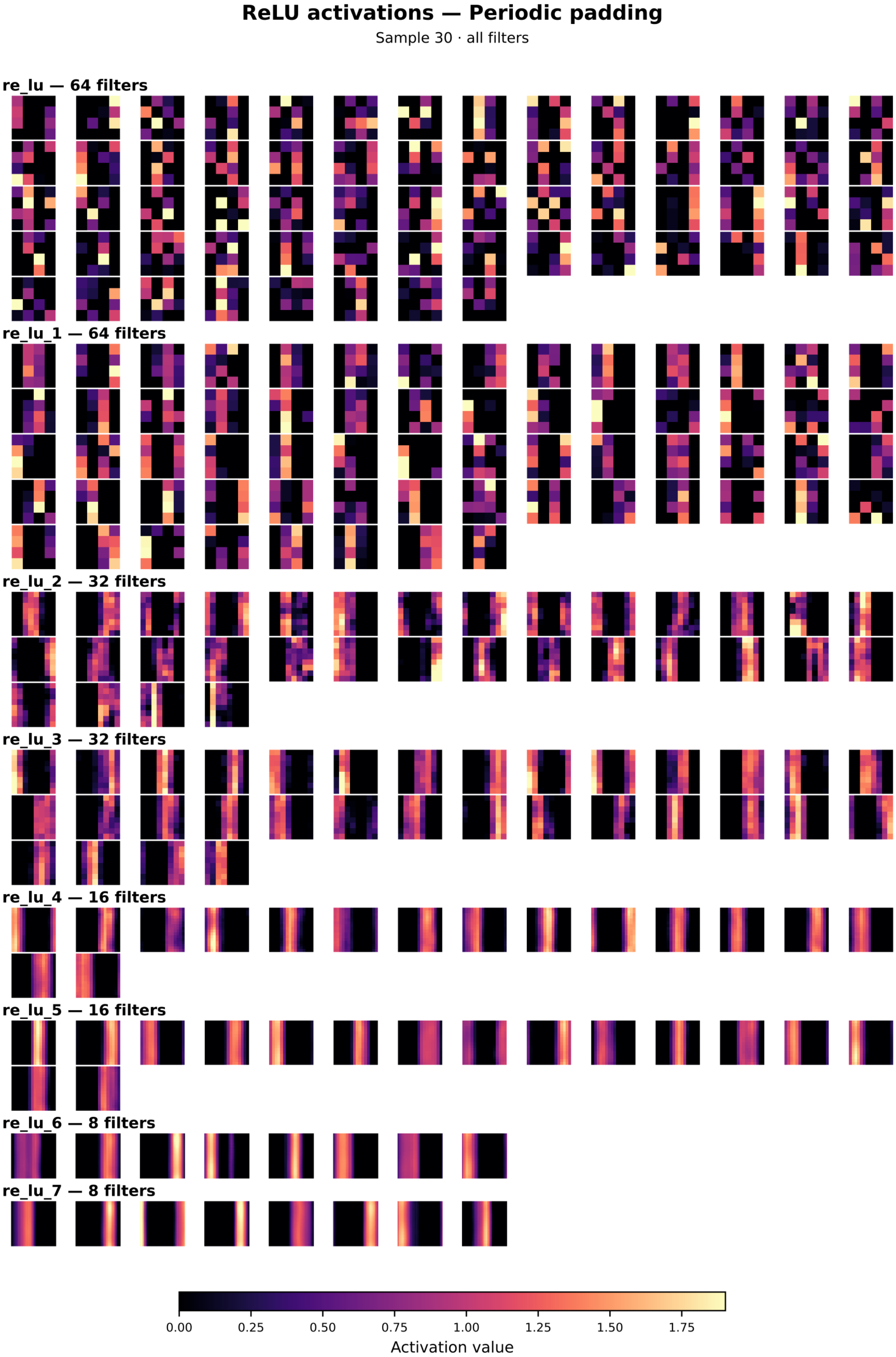

***Figure S20: Intermediate feature-map activations of the periodic-padding CNN**. ReLU activation maps for all filters in the eight convolutional activation layers of the periodic-padding network trained to predict the $|E_x|$ component in the air plane. The maps correspond to sample 30 of the independent test set, using the model achieving the lowest validation loss across 25 independent training realizations. Successive layers are displayed at their corresponding feature-map resolutions, illustrating the evolution of the learned spatial representations. The color scale represents the nonnegative ReLU activation values.*

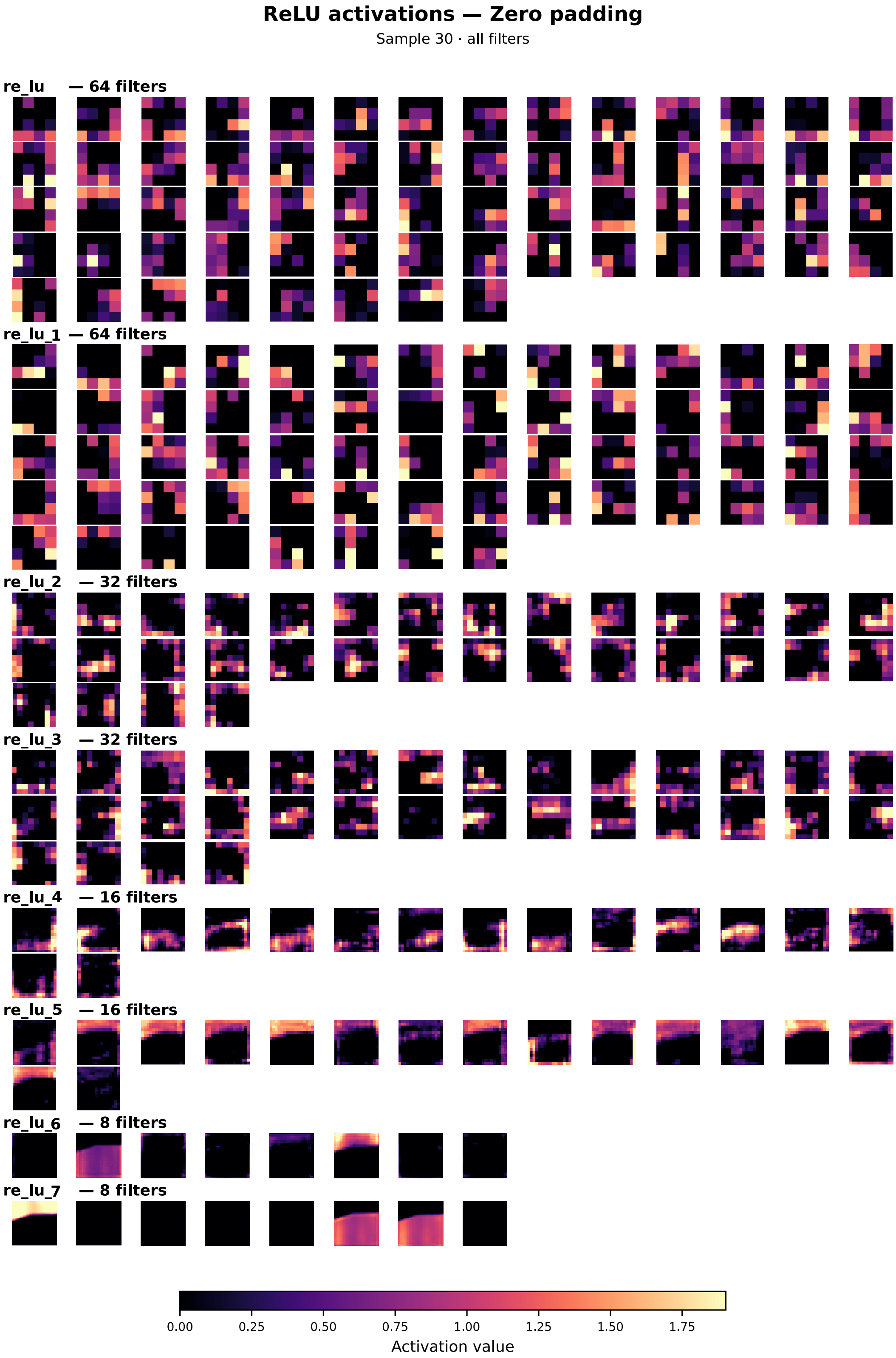

***Figure S21: Intermediate feature-map activations of the zero-padded CNN**. Complete sets of ReLU activation maps obtained from the corresponding layers of the conventional zero-padded CNN for the same test sample and prediction task shown in Figure S20. The same activation-value scale is used to facilitate comparison between architectures. Several deeper filters exhibit enhanced responses near the computational boundaries, in contrast to the more spatially extended patterns observed with periodic padding.*

## S5.2. Coordinate-based positional encoding as an alternative architectural control

To investigate whether explicitly providing spatial-position information could compensate for the artifacts associated with zero padding, we implemented an additional CNN architecture incorporating coordinate-based positional encoding, following the principle of CoordConv[2].

As illustrated in **Figure S22**, two coordinate channels were introduced into the decoder after each spatial upsampling operation and before the subsequent convolutional block. The channels encode the horizontal and vertical positions as linearly spaced values normalized between 0 and 1. They are concatenated with the existing feature maps along the channel dimension, allowing the following convolutional layers to access explicit absolute-position information.

The coordinate-encoding operation itself contains no trainable parameters. However, the additional input channels increase the number of weights in the subsequent convolutional layers. The resulting architecture contains 208,809 parameters, of which 208,329 are trainable, compared with 206,009 total and 205,529 trainable parameters in the conventional zero-padded CNN. This corresponds to an increase of approximately 1.36% in the total parameter count. Importantly, the coordinate-augmented model retains zero padding, so the artificial extension of the feature maps remains unchanged.

The three architectures (periodic padding, conventional zero padding, and zero padding with coordinate-based positional encoding) were compared on the air-plane dataset for all three electric-field components.

To determine whether the improvements obtained with positional encoding extend to previously unseen geometrical configurations, we additionally evaluated the selected models on the independent test set of 200 samples. The results, summarized in **Table S9**, show that the coordinate-augmented CNN does not improve test-set accuracy relative to conventional zero padding. Instead, it exhibits slightly higher mean prediction errors for all three field components and all three evaluation metrics.

For the MAE, positional encoding increases the error relative to zero padding by approximately 7.3%, 9.5%, and 3.3% for $|E_x|$, $|E_y|$, and $|E_z|$, respectively. Periodic padding, by contrast, achieves substantially lower test errors than either zero-padded configuration.

The discrepancy between the modest validation-loss improvements and the absence of a corresponding test-set benefit indicates that the additional coordinate information does not provide a consistent generalization advantage under the investigated conditions. This observation does not establish that positional encoding is ineffective in general, as alternative coordinate representations and network architectures may behave differently.

Rather, the comparison illustrates an important distinction between the two architectural strategies. Coordinate encoding provides the network with explicit information about absolute spatial position, potentially allowing it to learn position-dependent corrections, but does not alter the artificial extension generated by zero padding. Boundary-aware padding instead modifies the convolutional neighborhoods to reflect the topology of the underlying electromagnetic problem. The results therefore support the interpretation that matching the boundary extension offers an architectural advantage that cannot be reproduced merely by adding the Cartesian coordinate channels considered here.

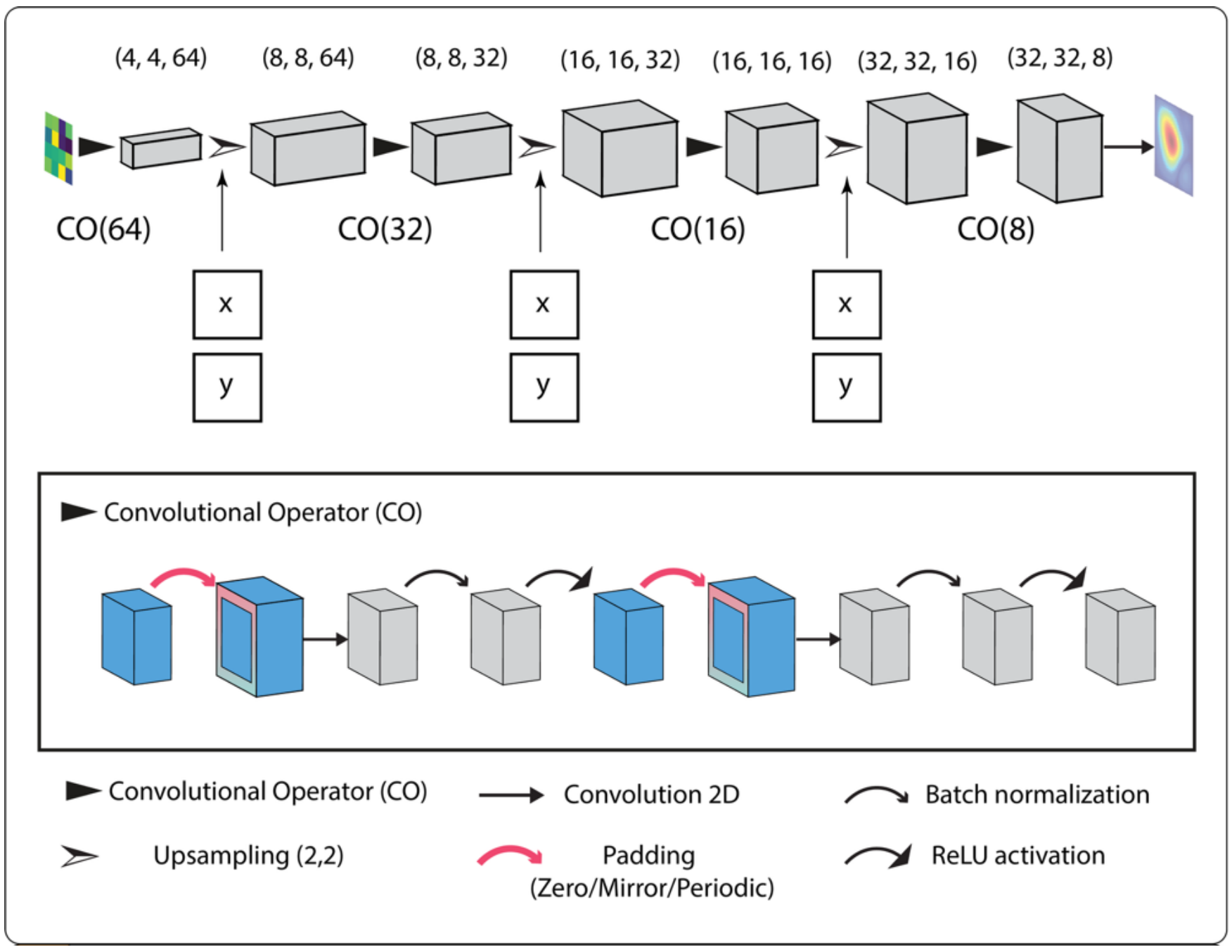

***Figure S22: Coordinate-based positional encoding and validation-loss distributions.*** *Schematic of the coordinate-augmented CNN architecture. Two normalized Cartesian coordinate channels, x and y, are concatenated with the intermediate feature maps after spatial upsampling and before the subsequent zero-padded convolutional blocks. The resulting network contains 208,809 parameters, compared with 206,009 in the conventional zero-padded CNN.*

***Table S9: Prediction errors on the independent 200-sample test set for the $|E_x|$, $|E_y|$, and $|E_z|$ electric-field-component magnitudes in the air-plane dataset, comparing periodic padding, conventional zero padding, and zero padding with coordinate-based positional encoding.*** *The reported metrics are mean absolute error (MAE), root mean square error (RMSE), and relative L1 error. Results are expressed as mean ± 95% confidence-interval half-width for the validation-selected models.*

| Field | Model | MAE | RMSE | Relative L1 |
| --- | --- | --- | --- | --- |
| Ex | Periodic | 4.63e-3 (1.80e-4) | 5.84e-3 (2.31e-4) | 4.92e-3 (1.84e-4) |
| | Positional encoding | 6.87e-3 (2.49e-4) | 8.74e-3 (3.40e-4) | 7.28e-3 (2.33e-4) |
| | Zero | 6.40e-3 (5.13e-4) | 8.66e-3 (9.03e-4) | 6.72e-3 (4.74e-4) |
| Ey | Periodic | 9.75e-3 (3.83e-4) | 1.26e-2 (5.04e-4) | 6.47e-2 (2.63e-3) |
| | Positional encoding | 2.08e-2 (8.25e-4) | 2.72e-2 (1.16e-3) | 1.39e-1 (6.01e-3) |
| | Zero | 1.90e-2 (1.08e-3) | 2.52e-2 (1.64e-3) | 1.26e-1 (6.55e-3) |
| Ez | Periodic | 2.54e-2 (1.10e-3) | 3.17e-2 (1.28e-3) | 4.11e-2 (1.94e-3) |
| | Positional encoding | 5.39e-2 (2.43e-3) | 6.94e-2 (3.14e-3) | 8.70e-2 (4.16e-3) |
| | Zero | 5.22e-2 (2.41e-3) | 6.68e-2 (2.92e-3) | 8.43e-2 (3.77e-3) |

(1) SciPy 1.0: fundamental algorithms for scientific computing in Python | Nature Methods. https://www.nature.com/articles/s41592-019-0686-2 (accessed 2026-11-17)

(2) Liu, R.; Lehman, J.; Molino, P.; Petroski Such, F.; Frank, E.; Sergeev, A.; Yosinski, J. An Intriguing Failing of Convolutional Neural Networks and the CoordConv Solution. Advances in Neural Information Processing Systems 2018, 31.